\documentclass[twoside,11pt]{article}

\usepackage{jmlr2e}

\usepackage{amsmath}
\usepackage{enumerate}
\usepackage{url}
\usepackage{algorithm}
\usepackage{algorithmicx}
\usepackage{color,xcolor}
\usepackage{mathrsfs}
\usepackage{soul}
\usepackage{graphicx}
\usepackage{subcaption}
\usepackage{mathrsfs}
\usepackage{float}
\usepackage{multirow}
\usepackage{lscape}
\usepackage{appendix}
\usepackage{natbib}
\usepackage{hyperref}
\usepackage{stmaryrd}
\usepackage{bm}
\usepackage{array} 
\usepackage{enumitem}
\usepackage{booktabs}
\usepackage{CJKutf8}
\usepackage{makecell}
\usepackage{xr-hyper}
\makeatletter
\newcommand*{\addFileDependency}[1]{
	\typeout{(#1)}
	\@addtofilelist{#1}
	\IfFileExists{#1}{}{\typeout{No file #1.}}
}
\makeatother

\graphicspath{{figures/}}

\def\wo{\bm{w}}
\def\W{\bm W}
\def\V{\bm V}

\allowdisplaybreaks

	\usepackage{lastpage}
\jmlrheading{27}{2026}{1-\pageref{LastPage}}{3/26; Revised
9/26}{11/26}{26-1011}{Jialei Yu, Junhao Shan and Lei Wang}
\ShortHeadings{Optimal MPPI for CQR}{Yu, Shan and Wang}

\begin{document}

	\title{Optimal {multiple-prediction-powered} inference for {convolution-smoothed} quantile regression}
	
	\author{\name Jialei Yu \email 18845765430@163.com\\
    \name Junhao Shan \email shan\_junhao@126.com\\
		\name Lei Wang \thanks{
   {The first two authors contribute equally to this work. The corresponding author is Lei Wang.}}
   \email lwangstat@nankai.edu.cn\\
		\addr School of Statistics and Data Science,\\
		KLMDASR, LEBPS and LPMC,\\
		Nankai University, China.}

\editor{Zhaoran Wang}

\maketitle

\begin{abstract}
	{This paper develops a prediction-powered inference (PPI) framework for quantile regression by integrating convolution smoothing techniques and post-prediction inference. Within this framework, we propose
		a principled,  data-adaptive weighting  hierarchy (general-weighting,
		diagonal-weighting and scalar-weighting)  to leverage single or multiple machine learning (ML) predictions of unknown quality for valid statistical inference. Under mild regularity conditions, the proposed PPI estimators are asymptotically normal without assumptions on the quality of the predictions.
		A unified
		minimization criterion based on the trace of the asymptotic covariance matrix is proposed to derive the optimal weighting schemes.
		By plugging in consistently estimated optimal
		weights,
		the resulting PPI estimators enjoy both safety and adaptivity.
		To address 
		the finite-sample instability of weighting matrix estimation,
		we further propose ridge-regularization and sparsity-regularization methods.
		Extensive numerical experiments under both synthetic and highly realistic ML prediction settings, together with a real-data application, demonstrate the favorable performance of the proposed PPI estimators in terms of finite-sample efficiency and computational stability.}
\end{abstract}


\section{Introduction} \label{sec1}

Quantile regression (QR; \citeauthor{1978Regression}, \citeyear{1978Regression}) provides a flexible framework for modeling conditional quantiles of a response variable given covariates. 
Unlike linear regression that only focuses on the conditional mean,
QR can provide a more complete picture for the effects of the covariates on the response. Moreover,  QR is robust to outliers and particularly well suited to skewed or heavy-tailed response distributions. These advantages have made QR an important and widely used tool in statistics and econometrics.
However, in many modern applications, obtaining gold-standard responses can be substantially more costly or time-consuming than collecting covariates. 
Consequently, we
often encounter datasets with only a limited number of labeled observations but a large
number of unlabeled covariates,  which complicates efficient QR estimation and inference. Semi-supervised learning (SSL) offers a natural framework for addressing this challenge by leveraging abundant unlabeled covariates to improve estimation based on a relatively small labeled sample.

\subsection{Related work}

Over the past two decades, SSL has emerged as a prominent paradigm in machine learning (ML) and statistics for leveraging abundant unlabeled data to enhance learning from a limited number of labeled observations \citep{Grandvalet2004,zhu05survey,van2020survey}. While existing studies have developed SSL methods for a variety of statistical problems, including mean estimation \citep{Zhang2019,zhang2022high}, linear regression \citep{tony2020semisupervised,Azriel02102022,deng2024optimal}, quantile estimation \citep{chakrabortty2022semi}, and general M-estimation \citep{Song02042024}, these approaches differ substantially in their strategies for extracting and integrating
information from unlabeled covariates.

Alternatively, a growing body of research has focused on enhancing statistical inference
by incorporating predictions via ML models, including GPT, Gemini, DeepSeek, XGBoost,
Random Forests (RF) and many others, to serve as an additional source of information.
However, these predictions are rarely perfect, and treating potentially biased predictions as surrogates for the true responses can  lead to biased estimation and invalid statistical inference.
Recently, \cite{angelopoulos2023prediction} proposed prediction-powered inference (PPI) by {combining gold-standard labeled outcomes with ML predictions through a rectified estimating procedure} to provide valid confidence
intervals. Unfortunately, when the predictions are inaccurate or the unlabeled sample size is limited, standard PPI may suffer from variance inflation and perform even worse than estimators based solely on labeled data. This motivates the safety property, which requires a prediction-powered estimator to be asymptotically at least as efficient as its supervised counterpart based solely on labeled data under some specific criterion \citep{chen2000unified,gronsbell2024another}. A natural way to achieve safety is to adaptively weight the contributions of the responses and the auxiliary predictions. Along this line, \cite{angelopoulos2024ppi} proposed PPI++ to improve PPI by introducing
scalar-weighting
to minimize the trace of the asymptotic covariance matrix, thereby guaranteeing the safety property.
Subsequently, \citet{miao2025assumption} developed adaptive diagonal-weighting through component-wise variance minimization.
In contrast to the majority of PPI methods only focusing on one ML prediction model, multiple predictions with unknown quality are quite common in practice. {To leverage these multiple predictions},  
\cite{Gan_2024} proposed prediction de-correlated inference;
\citet{shan2025sada} further developed adaptive 
general-weighting aggregation by minimizing the mean squared error
loss, while maintaining the validity of statistical inference and achieving safety.
Beyond these representative developments, the pursuit of safety has also motivated a broader range of recent work, including 
\cite{xu2025unified},
\cite{li2025}, \cite{ji2025} and many others. Taken together, these developments establish safety as an increasingly important principle for PPI, particularly when the quality of auxiliary predictions cannot be guaranteed.

\subsection{Our contributions}
Despite these advances, extending PPI to QR is far from straightforward. {Naively augmenting the check loss leads to a nonconvex and nondifferentiable objective, whereas augmenting its subgradient results in a discontinuous estimating equation. Obtaining a computationally reliable solution with guaranteed accuracy is therefore highly nontrivial, especially when multiple distinct predictions must be incorporated simultaneously.} More broadly, existing PPI methods face two further challenges. First, their weighting strategies are based on different optimality criteria and remain somewhat fragmented, with no unified framework for systematically deriving and comparing them \citep{angelopoulos2024ppi,miao2025assumption,shan2025sada}. Second, although safety is guaranteed asymptotically, the corresponding weighting estimates can be unstable in finite samples, particularly in moderate- or high-dimensional settings. This issue is especially acute for the general-weighting approach, which employs the most flexible weighting matrix  with 
the largest number of free parameters 
among the existing schemes, 
making it particularly susceptible to finite-sample estimation instability
that may undermine the efficiency gains. Motivated by these challenges, we make the following contributions.

\begin{itemize}
	\item[(i)]
	To systematically circumvent the computational bottleneck of QR, we employ convolution smoothing to approximate the subgradients of the check loss and propose the PPI estimator for convolution-smoothed QR (CQR), defined as the solution to the augmented smoothed QR estimating equations,  thereby alleviating the computational challenges associated with directly applying PPI to traditional QR. {The bandwidth in the augmented estimating equation varies with the sample size, which introduces additional challenges in establishing the asymptotic properties of the proposed estimator. Moreover, the proposed estimator is defined as a solution to the augmented estimating equation rather than as a minimizer of the original convex CQR objective. Together, these features imply that existing theoretical arguments for PPI and CQR require further adaptation.} To address this issue, we introduce the population CQR target as an intermediate quantity, first establish the asymptotic normality of our estimators around this target, and then further derive their asymptotic properties around the true parameter under certain conditions.

	\item [(ii)]  
{We organize the existing weighting schemes into a natural hierarchy (general-weighting, diagonal-weighting and 
    scalar-weighting) 
    and derive their respective optimal forms based on 
    a unified  trace-minimization criterion.  Specifically, the weighting matrix can be restricted to the class of scaled identity matrices as in \cite{angelopoulos2024ppi}, diagonal matrices as in \cite{miao2025assumption}, or unrestricted matrices as in \cite{shan2025sada}. The unified criterion allows us to characterize the theoretical connections among different optimal weighting schemes and conduct systematic numerical comparisons, providing guidance on their relative advantages and revealing a fundamental trade-off among asymptotic efficiency, finite-sample stability and computational cost.} In particular, while the optimal general-weighting method attains the smallest trace of the asymptotic covariance matrix, the more restricted optimal diagonal-weighting and scalar-weighting methods can offer greater numerical stability in finite samples.

	\item [(iii)] 
		We develop the proposed PPI framework in a progressive manner, starting from the core idea of single-prediction-powered inference (SPPI) when only one ML prediction model is available and then extending it to multiple-prediction-powered inference (MPPI), which simultaneously incorporates predictions from multiple ML models with potentially heterogeneous prediction quality. Both SPPI and MPPI yield valid statistical inference without requiring the predictions to be accurate or correctly specified. {Moreover, under the stated regularity conditions, the proposed PPI procedures satisfy the safety guarantee: the trace of the asymptotic covariance matrix of each optimally weighted estimator is no larger than that of the corresponding supervised estimator based solely on labeled data.}  Unlike SPPI, where the auxiliary information comes from a single prediction source, MPPI estimators are adaptive to the accuracy of the ML predictions by utilizing more information from the accurate ML predictions while avoiding information from the inaccurate ones  to reduce variance, ensuring component-wise prediction model selection rather than an all-in-or-all-out decision for each prediction model. {To address the finite-sample instability of weight estimation, which can become severe in the presence of multiple predictions due to strong multicollinearity and the increased number of weight parameters, we further propose ridge-regularization and sparsity-regularization methods. The advantages of diagonal-weighting and scalar-weighting methods also become more pronounced under these challenging conditions, as they substantially reduce the number of parameters to be estimated and thereby improve finite-sample stability.}

	\item[(iv)] 
	{We validate
	our proposed estimators through extensive simulation studies under {synthetically generated predictions} and highly realistic ML predictions, including correctly
	specified and misspecified linear prediction models, biased and heteroskedastic
	prediction errors, nonlinear prediction models, highly correlated prediction
	sources, and weak predictions.
	These experiments confirm that the proposed methods achieve coverage probabilities close to the nominal level, efficiently  combine heterogeneous predictive signals, 
	yield substantial efficiency gains when predictions are informative, and 
	avoid unnecessary efficiency loss when predictions deviate significantly from ideal conditions.}
	We further illustrate the practical utility of the proposed methods through an application to a real air-quality dataset.

\end{itemize}

\subsection{Organization}
The rest of this paper is organized as follows. In Section \ref{sec2}, we introduce the CQR framework and propose the SPPI estimators. Section \ref{sec3} extends the methodology to the multiple-prediction setting and presents the MPPI estimators. Section \ref{sec4} reports simulation results, and Section \ref{sec5} presents the real-data application. Technical proofs and additional numerical results are collected in the Appendix.

\section{Optimal SPPI for CQR}\label{sec2}
Consider a standard SSL setting that consists of a set of $n$  independent and identically distributed (i.i.d.) labeled samples $\mathcal{L} = \{(y_i, \bm x_i, \bm z_i)\}_{i=1}^n$ with $y_i \in \mathbb{R}$, $\bm{x}_i \in \mathbb{R}^p$ and $\bm z_i
\in \mathbb{R}^q$ 
from some underlying distribution of $(y,\bm x, \bm z)$, and a set of $N$ i.i.d.~unlabeled samples $\mathcal{U} = \{(\bm x_i, \bm z_i)\}_{i=n+1}^{n+N}$ from the distribution of $(\bm x, \bm z)$.
Here, ${y}$ is the univariate response,
$\boldsymbol{x}$ is the $p$-dimensional covariates, and
$\bm z$ is the auxiliary variable  predictive of the response $y$, which
could be a subset of $\bm x$ and vice versa.
Meanwhile, we assume that $\mathcal{L}$ and $\mathcal{U}$ are independent and share the same marginal distributions of $(\bm x, \bm z)$. In addition, assume {that $p$ is fixed and}  $n / N \to \rho$ for some constant $\rho \in (0,1)$ as $n \to \infty$ and $N \to \infty$.

Given a fixed quantile level $0 < \tau < 1$, we consider $y=\bm{x}^{\top} \bm{\beta}_0 + \varepsilon$, where $\bm{\beta}_0\in \mathbb{R}^p$ is the true parameter vector and $\varepsilon$ is the random error satisfying $P(\varepsilon \leq 0|\bm x)=\tau$. In the supervised setting with $n$ labeled observations, we replace the non-smooth check loss by a twice differentiable and convexity-preserving surrogate function, and then obtain the CQR estimator of $\bm{\beta}_0$ as follows:
\begin{equation}\label{eq:smooth_estimator}
	\hat{\bm{\beta}}_h =\arg\min_{\bm{\beta}\in \mathbb{R}^p} { \frac{1}{n} \sum_{i=1}^n} \hat{Q}_h(y_{i},{\bm x}_{i};\bm{\beta}) := \arg\min_{\bm{\beta}\in \mathbb{R}^p} \frac{1}{n} \sum_{i=1}^n \rho_{\tau,h}(y_i - \bm{x}_i^\top \bm{\beta}),
\end{equation}
where $\rho_{\tau,h}(u) = (\rho_\tau * K_h)(u) = \int_{-\infty}^\infty \rho_\tau(u - t) K_h(t) dt = \int_{-\infty}^\infty \rho_\tau(u - hv) K(v) dv$, $\rho_\tau(u)=u ( \tau-I(u<0 ) )$ with $I(\cdot)$ being the indicator function and
$K_h(u) = h^{-1}K(u/h)$ is the kernel function with bandwidth $h > 0$. To avoid notational clutter, we suppress the dependence $\hat{\bm{\beta}}=\hat{\bm{\beta}}_h$ on $h$ and omit the subscript $h$ for some symbols when no confusion can arise.

\subsection{Optimal general-weighted SPPI (GW-SPPI)}\label{sec2.1}
Although $\hat{\bm{\beta}}$ in \eqref{eq:smooth_estimator} can be shown to be consistent for  $\bm{\beta}_0$ and asymptotically normal under regularity conditions \citep{he2023smoothed}, it fails to fully exploit the information contained in the unlabeled data. To improve estimation efficiency by leveraging the large collection of unlabeled $(\bm{x}, \bm{z})$, as in \cite{angelopoulos2023prediction}, we assume the availability of an ML prediction model $\tilde{y}=\tilde{f}(\bm{x}, \bm{z})$ chosen from XGBoost, gradient boosting machines (GBM), LightGBM, neural networks (NN) or  others. {The prediction model is pretrained using external data independent of both $\mathcal{L}$ and $\mathcal{U}$.} We then obtain predictions
$\tilde{y}_i = \tilde{f}(\bm{x}_i, \bm{z}_i)$ of the true response $y_i$
for $i = 1,\ldots,n+N$ across the entire dataset $\mathcal{L} \cup \mathcal{U}$.

Given $\mathcal{L}$, $\mathcal{U}$ and the predictions $\{\tilde{y}_i\}_{i=1}^{n+N}$ generated by an ML prediction model, our goal is to develop a valid inferential procedure that fully exploits the information in both $\mathcal{L}$ and $\mathcal{U}$ while safely and adaptively leveraging the predictions. For a given weighting matrix $ \W \in \mathbb{R}^{p \times p} $, we propose the GW-SPPI estimator $\hat{\bm{\beta}}_{\W}$ that solves the following estimating equation:
\begin{equation}\label{eq:PPI_W}
	\begin{split}
		\bm \Psi_{\W}^{(1)}(\bm \beta) =& \frac{1}{n}\sum_{i=1}^{n}\nabla\hat{Q}_{h}(y_{i},\bm{x}_{i};\bm{\beta})
		-\W^\top\big\{\frac{1}{n}\sum_{i=1}^{n}\nabla\hat{Q}_{h}(\tilde{y}_i,\bm{x}_{i};\bm{\beta})-\frac{1}{N}\sum_{i=n+1}^{n+N}\nabla\hat{Q}_{h}(\tilde{y}_i,\bm{x}_{i};\bm{\beta})\big\}=\mathbf{0},
	\end{split}
\end{equation}   
where $\nabla \hat{Q}_h(y_{i},\bm{x}_{i};\bm{\beta}) =  - \rho_{\tau,h}'(y_i - \bm{x}_i^\top \bm{\beta}) \bm{x}_i = \{(1 - \tau)- \bar{K}((y_i - \bm{x}_i^\top \bm{\beta})/h)  \}  \bm{x}_i$ and  $\bar{K}(u) = \int_{-\infty}^u K(v) dv$. The weighting  matrix $\W $  controls the contribution of labeled responses and the ML predictions  in a data-adaptive way. Moreover, note that the second term of $\bm \Psi_{\W}^{(1)}(\bm \beta)$  has zero expectation regardless of the choice of $\W$ or the prediction quality of  $\{\tilde{y}_i\}_{i=1}^{n+N}$,
{since both $n^{-1}\sum_{i=1}^n\nabla \hat{Q}_h(\tilde{y}_i, \bm x_i; \bm\beta)$ and $N^{-1} \sum_{i=n+1}^{n+N}\nabla \hat{Q}_h(\tilde{y}_i, \bm x_i; \bm\beta)$ have identical expectation $\mathbb{E}\{\nabla \hat{Q}_h(\tilde{y}, \bm x; \bm\beta)\}$ for any $\bm\beta \in \mathbb{R}^p$}.
Therefore, equation \eqref{eq:PPI_W} is always a feasible estimating equation for $\bm{\beta}_0$ and the classical supervised estimator $ \hat{\bm \beta}$ is a special case derived from \eqref{eq:PPI_W} with $ \W = \mathbf{0}_{p \times p}$. 
{From another perspective, it should also be pointed out that $\bm \Psi_{\W}^{(1)}(\bm \beta)$ takes exactly the control-variate form with control variate $\nabla\hat{Q}_{h}(\tilde{y}_i,\bm{x}_{i};\bm{\beta})-N^{-1}\sum_{i=n+1}^{n+N}\nabla\hat{Q}_{h}(\tilde{y}_i,\bm{x}_{i};\bm{\beta})$ to estimate $\mathbb{E}\{\nabla\hat{Q}_{h}(y,\bm{x};\bm{\beta})\}$ and control-variate parameter $\bm W$.}

Next, we study the asymptotic behavior of $\hat{\bm{\beta}}_{\W}$. To facilitate the statement of the regularity conditions and subsequent asymptotic results, we introduce the following notations: $\V_1=\operatorname{Var}(\{I(y< \bm x^\top\bm\beta_0)-\tau\}\bm x)=\tau(1 - \tau)\mathbb{E}[\bm x\bm x^\top]$, $\V_2=\operatorname{Var}(\{
I(\tilde y< \bm x^\top\bm\beta_0)-\tau\}\bm x)=  \mathbb{E}[ \bm{xx}^\top p_{\tilde{y}}(\bm{x}) (1-p_{\tilde{y}}(\bm{x}))]+\operatorname{Var} [\bm x(\tau-p_{\tilde{y}}(\bm x))]$ and $\V_3=\operatorname{Cov}(\{I(\tilde y< \bm x^\top\bm\beta_0)-\tau\}\bm x,\{I(y< \bm x^\top\bm\beta_0)-\tau\}\bm x)=\mathbb{E}[ \bm{xx}^\top  (p_{\tilde{y},y}(\bm{x})-\tau p_{\tilde{y}}(\bm{x}))]$, where $p_{\tilde{y}}(\bm{x}) = P(\tilde{y}< \bm{x}^\top \bm{\beta}_0 | \bm{x})$ and  $p_{\tilde{y},y}(\bm{x}) = P(\tilde{y} < \bm{x}^\top \bm{\beta}_0,y < \bm{x}^\top \bm{\beta}_0 | \bm{x})$. We need the following assumptions.

\begin{itemize}
	\item [(A1)]
	{$\mathbb{E} (\|\bm x\|^4)<\infty$ and the matrix $\mathbb{E}(\bm x\bm x^\top)$ is positive definite.}
	\item [(A2)]
	{There exist constants $\underline{f}>0$ and $L_f>0$ such that,
		almost surely with respect to $\bm{x}$, $ f_{\varepsilon|\bm{x}}(0|\bm{x}) \geq \underline{f}$ and $\big|f_{\varepsilon|\bm{x}}(u|\bm{x})-f_{\varepsilon|\bm{x}}(v|\bm{x})\big| \leq L_f |u-v|$ for all $u,v\in\mathbb{R}$,  where $f_{\varepsilon|\bm{x}}(\cdot|\bm{x})$ denotes the conditional probability density function of $\varepsilon = y-\bm{x}^{\top}\bm{\beta}_0$ given $\bm{x}$.
	}
	\item [(A3)]
	{
		The kernel function $K$ is nonnegative, symmetric, bounded, and continuous, satisfying $\int_{\mathbb{R}} K(u)\,du = 1$ and $\int_{\mathbb{R}} |u|^j K(u)\,du < \infty$ for $j=1,2$.
	}
	\item [(A4)]
	{The bandwidth $h$ satisfies $h\to 0$, $\sqrt{n}\,h\to\infty$ and $h=o(n^{-1/4})$.}
	\item [(A5)]
	{
		The distribution function of $\tilde{\varepsilon}=\tilde y-\bm{x}^{\top}\bm{\beta}_0$ is continuous at zero.
	}
	\item [(A6)]
	{The matrix $\bm V_2$ is positive definite.}
\end{itemize}

{Assumption (A1) provides the moment condition required to control the local stochastic expansions of the smoothed estimating equations. {Assumption (A2) imposes standard regularity conditions on the conditional density of the regression error commonly used in the analysis of CQR \citep{Fernandes02012021,he2023smoothed}. Specifically, the density is bounded away from zero at the target quantile and is Lipschitz continuous, which ensures sufficient local curvature and controls the smoothing bias induced by convolution smoothing. Assumptions (A1) and (A2) jointly guarantee the positive definiteness of the population Hessian matrix $\bm S=\mathbb{E}[\bm x\bm x^\top f_{\varepsilon|\bm x}(0|\bm x)]$.} Assumption (A3) imposes standard regularity conditions on the kernel to ensure sufficient smoothness of the CQR loss function.  (A4) specifies the rate conditions on the bandwidth, i.e.,  the smoothing bias is negligible at the root-$n$ scale while the bandwidth does not shrink too rapidly. Assumption (A5) rules out a point mass of the prediction residual at zero. This condition ensures that $\bar K(\tilde{\varepsilon}/h)$ converges almost surely to the
	corresponding indicator function as $h\to0$, thereby justifying the limiting prediction-based variance and covariance matrices.} 
Finally, Assumption (A6) ensures the existence of the optimal weighting matrix.
{
Although 
Assumptions (A1)-(A6) 
impose some regularity conditions,
including the regularity of the relevant densities, appropriate
	bandwidth rates, well-behaved covariates and nonsingularity of the relevant covariance
	matrices, they 
do not require the 
	predictive accuracy or prediction quality of $\tilde{y}$,
	i.e., we allow the prediction model to be misspecified or inaccurate without invalidating the resulting inference. 
	 Theorem \ref{th1} demonstrates that the proposed estimator $\hat{\bm{\beta}}_{\W}$ is asymptotically normal given any weighting matrix $\W$.}


\begin{theorem}\label{th1}
	Under Assumptions (A1)-(A6), as $n \to \infty$ and $N \to \infty$, we have
	$
	\sqrt{n}(\hat{\bm{\beta}}_{\W} - \bm \beta_0) \stackrel{d}{\to} N(\mathbf{0}, \bm \Sigma_{\W}),
	$
	where $\bm \Sigma_{\W} = \bm S^{-1}\V_{\W}\bm S^{-1}$ with $\V_{\W} = \V_{1} + (1+\rho)\W^\top\V_{2}\W - \W^\top\V_{3} - \V_{3}^\top\W$.
	Further, if $\W$ is chosen as 
	\begin{equation}
		\label{opt1}
		\W^{*} = (1+\rho)^{-1}\V_{2}^{-1}\V_{3},
	\end{equation}
	then $\text{tr}\{\bm \Sigma_{\W}\}$ attains its minimum.
	
\end{theorem}

{\remark  
It should be pointed out that $\W^{*}$ is simultaneously optimal in terms of mean squared error, i.e.,
	$
	\mathbb{E}[\{\hat{\bm{\beta}}_{\W^{*}}-\bm{\beta}_0\}^{\otimes 2}] \preceq \mathbb{E}[\{\hat{\bm{\beta}}_{\W}-\bm{\beta}_0\}^{\otimes 2}]
	$ holds for any $\W \in \mathbb{R}^{p \times p}$.
Here, \(\bm v^{\otimes 2} = \bm v \bm v^\top\) for any vector \(\bm v\) and 
	${\bm A} \preceq  {\bm B}$ denotes that ${\bm B}-{\bm A}$ is positive semi-definite for two symmetric matrices ${\bm A}$ and ${\bm B}$.
	 {By our Theorem 1, the optimal $\bm W^*$ coincides with the matrix analogue of the 
     classical 
     control-variate optimal coefficient. Therefore, our proposed method shares a fundamental connection with control variates for variance reduction \citep{angelopoulos2024ppi}}.}

In practical applications, the optimal weighting matrix  $\W^{*}$  needs to be estimated from the observed data.
Since $\V_{2}$ and $\V_{3}$ are typically unknown, we employ empirical estimates as substitutes:
\begin{equation}\label{eq:W_opt}
	\hat{\W}^{*} =  \frac{N}{n+N}\hat{\V}_2^{-1}\hat{\V}_3, 
\end{equation}
{where $\hat{\V}_2=\frac{N}{(n+N)n}\sum_{i=1}^{n}\big[\{I(\tilde y_i<\bm x_i^\top\hat{\bm\beta})-\tau\}\bm x_i-n^{-1}\sum_{j=1}^{n}
	\{I(\tilde y_j<\bm x_j^\top\hat{\bm\beta})-\tau
	\}\bm x_j\big]^{\otimes 2}
	+\frac{n}{(n+N)N}\sum_{i=n+1}^{n+N}
	\big[\{I(\tilde y_i<\bm x_i^\top\hat{\bm\beta})-\tau\}\bm x_i-N^{-1}\sum_{j=n+1}^{n+N}\{I(\tilde y_j<\bm x_j^\top\hat{\bm\beta})-\tau\}\bm x_j\big]^{\otimes 2}$
    and
	$
	\hat{\V}_3
	=n^{-1}\sum_{i=1}^{n}$ $\big[\{I(\tilde y_i<\bm x_i^\top\hat{\bm\beta})-\tau\}\bm x_i-n^{-1}\sum_{j=1}^{n}\{I(\tilde y_j<\bm x_j^\top\hat{\bm\beta})-\tau\}\bm x_j\big]\times\big[\{I(y_i<\bm x_i^\top\hat{\bm\beta})-\tau\}\bm x_i-n^{-1}\sum_{j=1}^{n}\{I(y_j<\bm x_j^\top\hat{\bm\beta})-\tau\}\bm x_j\big]^\top .
	$
}
Plugging the estimated $\hat{\W}^*$ into \eqref{eq:PPI_W}, we obtain the optimal GW-SPPI estimator $\hat{\bm{\beta}}_{\hat{\W}^*}$ by solving  
$
\bm \Psi_{\hat{\W}^{*}}^{(1)}(\bm \beta) =\bm{0}$. The associated asymptotic properties are established in the following theorem. 


\begin{theorem} \label{th2}
	(i) (Safety). Under the assumptions of Theorem \ref{th1},  as $n \to \infty$ and $N \to \infty$, we have
	\[
	\sqrt{n}(\hat{\bm{\beta}}_{\hat{\W}^*} -  {\bm{\beta}}_{0} )
	\xrightarrow{d} N(\bm0,\, \bm{\Sigma}_{\W^*}),
	\]
	where $\bm{\Sigma}_{\W^*}={\bm S}^{-1} \V_{\W^*} {\bm S}^{-1}$ with $\V_{\W^*} =  \V_{1}- (1+\rho)^{-1}
	\V_{3}^\top \V_{2}^{-1} \V_{3}$, which implies that  $\bm{\Sigma}_{\W^*}\preceq {\bm S}^{-1} \V_{1} {\bm S}^{-1}$.
	(ii)  (Adaptivity). Suppose that $\tilde{y}_i \equiv y_i$ for all $i$
	and   the assumptions of Theorem \ref{th1} hold, then we have
	$\V_{1}= \V_{2}=\V_{3}$
	and $\V_{\W^*}= \rho/(1+\rho)\V_{1}$. This leads to
	\[
	\sqrt{N+n}(\hat{\bm{\beta}}_{\hat{\W}^*} -  {\bm{\beta}}_{0} )
	\xrightarrow{d} N(\bm{0},\, {\bm S}^{-1} \V_{1} {\bm S}^{-1}).
	\]
\end{theorem}

{Under the stated assumptions,	
Theorem \ref{th2} establishes two key guarantees for the optimal GW-SPPI estimator $\hat{\bm{\beta}}_{\hat{\W}^*}$.
The safety result in (i) shows that the resulting optimal GW-SPPI estimator $\hat{\bm{\beta}}_{\hat{\W}^*}$ {with  
the estimated optimal weighting matrix is asymptotically no less efficient than the classical supervised estimator $\hat{\bm{\beta}}$ in the Loewner order of their asymptotic covariance matrices, 
thereby also implying an ordering in terms of their traces.} The adaptivity result in (ii) shows that, when the predicted values coincide with the true responses, $\hat{\bm{\beta}}_{\hat{\W}^*}$ automatically exploits this perfect prediction and {attains the same asymptotic distribution as the corresponding oracle estimator with access to the true responses for all unlabeled observations}.

\subsection{Optimal diagonal-weighted SPPI (DW-SPPI) and scalar-weighted SPPI (SW-SPPI)}\label{sec2.2}

Note that estimating $\hat{\bm{\beta}}_{\hat{\W}^*}$ needs to determine $p^2$ free parameters, which can lead to substantial parameter complexity and computational instability when $p$ is moderate or large. In this subsection  we introduce two parsimonious variants of GW-SPPI, which substantially reduce the number of free parameters in $\hat{\bm{\beta}}_{\hat{\W}^*}$ from $p^2$ to $p$  \citep{miao2025assumption} or to 1 \citep{angelopoulos2024ppi}. This is achieved by restricting the weighting matrix to be diagonal or a scaled identity matrix, respectively, striking a balance between numerical stability and estimation efficiency.

Specifically, define another two estimating functions 
$
\bm \Psi_{\wo}^{(2)}(\bm \beta)
$ and 
$
\bm \Psi_{w}^{(3)}(\bm \beta)
$ by setting $\W = \operatorname{diag}(\wo)$ with $\wo = (w_1, \ldots,  w_p )^\top\in \mathbb{R}^p$ and 
$\W =w \bm{I}_p$ in \eqref{eq:PPI_W},  and then obtain 
the DW-SPPI and SW-SPPI estimators, denoted as  $\hat{\bm{\beta}}_{\wo}$  and $\hat{\bm{\beta}}_{w}$, 
by solving $\bm \Psi_{\wo}^{(2)}(\bm \beta)=\mathbf{0}$ and $\bm \Psi_{\wo}^{(3)}(\bm \beta)=\mathbf{0}$, respectively.
Apparently,
the DW-SPPI and SW-SPPI estimators are special cases of the GW-SPPI estimator. 
It follows directly from  Theorem \ref{th1}
that
$
\sqrt{n}(\hat{\bm{\beta}}_{\wo} - \bm \beta_0) \stackrel{d}{\to} N(\mathbf{0}, \bm \Sigma_{\wo})$ and $\sqrt{n}(\hat{\bm{\beta}}_{w} - \bm \beta_0) \stackrel{d}{\to} N(\mathbf{0}, \bm \Sigma_{w})
$ under the required assumptions,
where $\bm \Sigma_{\wo}={\bm S}^{-1} \V_{\wo} {\bm S}^{-1}$ with
$\V_{\wo}=\V_{1}
+ (1+\rho)
\operatorname{diag}({\wo})\V_{2}  \operatorname{diag}({\wo})
-  \operatorname{diag}({\wo}) \V_{3}
- \V_{3}^\top \operatorname{diag}({\wo})$ and 
$\bm \Sigma_{w}={\bm S}^{-1} \V_{w} {\bm S}^{-1}$ with
$\V_{w}=\V_{1}+ (1+\rho)w^2\V_{2}  -  2w \V_{3}$ .
The following {proposition} presents the  optimal choices of $\wo$ and $w$ that minimize the traces of the asymptotic covariance matrices, respectively.

\begin{proposition} \label{pro1}
	
	If the weights $\wo$  and   $w$ are chosen as 
	\begin{equation}
		\label{opt2}
		{\wo^{*}} = 
		(1+\rho)^{-1}( \bm S^{-2}\odot \V_{2} )^{-1}
		\operatorname{diag}( \bm S^{-2}\V^\top_{3}), ~~{w^{*}} = (1+\rho)^{-1}\operatorname{tr}({\bm S}^{-2}\V_{2})^{-1}\operatorname{tr}({\bm S}^{-2}\V_{3}^\top),
	\end{equation}
	respectively, 
	then $\operatorname{tr} \{\bm \Sigma_{\wo}\}$ 
	and $\operatorname{tr}\{\bm \Sigma_ w\}$ attain their respective minimum, 
	where $\odot$ represents the Hadamard product.
\end{proposition}

In practice,  we can estimate the optimal weights $\wo^{*}$ and $w^{*}$ by
\begin{equation} \label{eq:omega_opt}
	\hat{\wo}^{*}=\frac{N}{N+n} 
	\{   \hat{\bm S}^{-2}\odot \hat{\V}_{2}  \}^{-1} \operatorname{diag}\{   \hat{\bm S}^{-2}\hat{\V}^\top_{3} \},~    \hat{w}^{*} = \frac{N}{N+n}\operatorname{tr}(\hat{\bm S}^{-2}\hat{\V_{2}})^{-1}\operatorname{tr}(\hat{\bm S}^{-2}\hat{\V}_{3}^\top),
\end{equation}
where 
$\hat{\bm S} = n^{-1}\sum_{i=1}^{n}\nabla^2\hat{Q}_{h}(y_{i},{\bm x}_{i};\hat{\bm{\beta}})=(nh)^{-1} \sum_{i=1}^n K((y_i-\bm{x}_i^\top\hat{\bm\beta})/h) \bm{x}_i \bm{x}_i^\top$, $\V_{2}$ and $\V_{3}$ are estimated by $\hat{\V}_2$ and  $\hat{\V}_3$  in Subsection 2.1, respectively.
After obtaining the estimated $\hat{\wo}^{*}$ and $\hat{w}^{*}$, we formulate the optimal DW-SPPI and SW-SPPI estimators as $\hat{\bm{\beta}}_{\hat{\wo}^{*}}$ and $\hat{\bm{\beta}}_{\hat{w}^{*}}$ 
by solving $\bm \Psi_{\hat{\wo}^{*}}^{(2)}(\bm \beta)=\mathbf{0}$ and $\bm \Psi_{\hat{w}^{*}}^{(3)}(\bm \beta)=\mathbf{0}$, respectively. 

\begin{proposition}\label{pro2}
	(i)  Under the assumptions of Theorem \ref{th1},
	as $n \to \infty$ and $N \to \infty$,
	we have
	$$
	\sqrt{n}(\hat{\bm{\beta}}_{\hat{\wo}^{*}} - \bm{\beta}_0)
	\xrightarrow{d} N(\bm{0}, \bm \Sigma_{\wo^*}
	),~\sqrt{n}(\hat{\bm{\beta}}_{\hat{w}^{*}} - \bm{\beta}_0)
	\xrightarrow{d} N(\bm{0}, \bm \Sigma_{w^*}
	),
	$$
	where $\bm \Sigma_{\wo^*}={\bm S}^{-1} \V_{\wo^{*}} {\bm S}^{-1}$ with  $\V_{\wo^{*}}=  \V_{1}+ (1+\rho)\operatorname{diag}(\wo^{*})\V_{2}  \operatorname{diag}(\wo^{*})-  \operatorname{diag}(\wo^{*}) \V_{3}- \V_{3}^\top \operatorname{diag}(\wo^{*})$
	and
	$\bm \Sigma_{w^*}={\bm S}^{-1} \V_{w^{*}} {\bm S}^{-1}$ with $\V_{w^{*}}=  \V_{1}+ (1+\rho)(w^{*})^2\V_{2}  -  2w^{*} \V_{3}.$ 
	(ii) $\operatorname{tr}\{\bm{\Sigma}_{{\W}^{*}}\}  \le \operatorname{tr}\{\bm{\Sigma}_{\bm{w}^{*}}\} \leq \operatorname{tr}\{\bm{\Sigma}_{w^*}\} \leq \operatorname{tr}\{\bm{\Sigma}_{w}\}$. 
\end{proposition}

Proposition \ref{pro2}(i) first shows that replacing the oracle optimal weights $\wo^*$ and $w^*$ by their consistently estimated counterparts $\hat{\wo}^*$ and $\hat{w}^*$ does not affect the asymptotic distributions of the DW-SPPI and SW-SPPI estimators, respectively. Next, Proposition \ref{pro2}(ii) {reveals that under the stated regularity conditions and the trace criterion, the optimal GW-SPPI estimator with the estimated $\hat{\W}^*$ 
is asymptotically the most efficient among the three schemes, as it optimizes over the most general class of weighting matrices.} Restricting the weighting matrix to the diagonal class yields the optimal DW-SPPI estimator, which may incur some loss in asymptotic efficiency, while the further restriction to a common scalar weight gives the optimal SW-SPPI estimator with potentially additional efficiency loss. This asymptotic  efficiency ordering follows directly from the nested structure of the weighting classes: enlarging the feasible class cannot increase the minimum value of the trace criterion. On the other hand, the greater flexibility of {general-weighting} comes at the cost of estimating substantially more weight parameters, making it more susceptible to finite-sample estimation instability and increasing its computational burden. The more restricted {diagonal-weighting} and {scalar-weighting} schemes therefore provide simpler and potentially more stable alternatives, at the expense of asymptotic efficiency. Thus, the three schemes represent different points along a trade-off between asymptotic efficiency and practical stability:  optimal  general-weighting offers the greatest asymptotic efficiency but requires estimating the most flexible weighting matrix, whereas optimal diagonal-weighting and scalar-weighting sacrifice some asymptotic efficiency in exchange for simpler computation and greater finite-sample stability. This hierarchy provides a principled way to select the weighting scheme according to the relative importance of efficiency, stability and computational cost.

Finally, we summarize the three proposed estimators in Algorithm \ref{alg1}.
For ease of presentation, denote by $\hat{\W}^{opt}$ the generic optimal weighting matrix obtained from GW-SPPI, DW-SPPI or SW-SPPI, and let $\hat{\bm{\beta}}_{\hat{\W}^{opt}}$ be the solution to the estimating equation \eqref{eq:PPI_W} with $\W=\hat{\W}^{opt}$.
\begin{algorithm}[h]
	\caption{Optimal SPPI for CQR}
	\label{alg1}
	\textbf{Input:} Data $\mathcal{L} \cup \mathcal{U}$, ML prediction model {$\tilde{f}$}, quantile level $\tau$, bandwidth $h$,  confidence level  $1-\alpha$.
	\begin{algorithmic}
		\State \textbf{step 1}: Obtain the classical estimator $\hat{\bm{\beta}}$ by solving $\frac{1}{n}\sum_{i=1}^{n}\nabla\hat{Q}_{h}(y_{i},{\bm x}_{i};\bm{\beta})=\bm{0}$.
		\State \textbf{step 2}: Obtain the optimal weighting matrix $\hat{\W}^{opt}$ by \eqref{eq:W_opt} or \eqref{eq:omega_opt}.
		\State \textbf{step 3}: Obtain the optimal SPPI estimator $\hat{\bm{\beta}}_{\hat{\W}^{opt}}$ by solving \eqref{eq:PPI_W} with $\W=\hat{\W}^{opt}$.
		\State \textbf{step 4}: Obtain the estimated asymptotic variance of $\hat{\bm{\beta}}_{\hat{\W}^{opt}}$: $\hat{\bm \Sigma}_{\hat{\W}^{opt}} = \hat{\bm S}^{-1} \hat{\V}_{\hat{\W}^{opt}}\hat{\bm S}^{-1}$, where {$\hat{\V}_{\hat{\W}^{opt}} =  
			\hat{\V}_{1} + \frac{n+N}{N}(\hat{\W}^{opt})^\top\hat{\V}_{2}\hat{\W}^{opt} - (\hat{\W}^{opt})^\top\hat{\V}_{3} - \hat{\V}_{3}^\top\hat{\W}^{opt}$} with $\hat{\V}_1=n^{-1}\sum_{i=1}^{n}[\{I(y_i<\bm x_i^\top\hat{\bm\beta})-\tau\}\bm x_i]^{\otimes 2}$, and $\hat{\V}_2$, $\hat{\V}_3$ and $\hat{\bm{S}}$ are presented  following \eqref{eq:W_opt} and \eqref{eq:omega_opt}.
	\end{algorithmic}
	\textbf{Output:} Optimal SPPI estimator $\hat{\bm{\beta}}_{\hat{\W}^{opt}}$; standard error $\sqrt{(\hat{\bm \Sigma}_{\hat{\W}^{opt}})_{jj}/n}$; $(1-\alpha)$-level confidence interval $\mathcal{C}_{\alpha,j}^{\hat{\W}^{opt}} =  ( \hat{\bm{\beta}}_{\hat{\W}^{opt},j} \pm z_{1-\alpha/2}\sqrt{(\hat{\bm \Sigma}_{\hat{\W}^{opt}})_{jj}/n}   )$.
\end{algorithm}

\section{Optimal MPPI for CQR}\label{sec3}
In Section \ref{sec2}, we consider the availability of a single ML prediction model. In practice, however, multiple ML prediction models are often available simultaneously. Compared with the proposed SPPI estimators in Section \ref{sec2}, the challenge lies in how to effectively integrate and leverage the diverse predictive information from these different models to construct a valid inference framework that utilizes richer information. Specifically, as illustrated in Table \ref{tab:data_structure}, we assume that $K$ distinct {prediction models $\{ \tilde{y}^{(k)}=\tilde{f}_k(\bm x, \bm z)\}_{k=1}^{K}$} are accessible without assumptions on their qualities, and denote the $K$ predictions of the $i$-th response as the vector $\tilde{\bm y}_i = (\tilde{y}_{i1}, \dots, \tilde{y}_{iK})^\top$ for $i=1,\ldots,n+N$. {Throughout this section, we assume that both $p$ and $K$ are fixed.}

\begin{table}[htbp]
	\centering
	\caption{Data structure with multiple sets of predicted labels.}
	\label{tab:data_structure}
	\begin{tabular}{c c c c c c}
		\toprule
		Data & Unit & Covariate & \makecell{Auxiliary\\variable} & Response & \makecell{Multiple predicted\\response} \\
		\midrule
		\multirow{3}{*}{$\mathcal{L}$}
		& 1 & $\bm{x}_{1}$ & $\bm z_1$ & ${y}_{1}$ &
		$\tilde{\bm y}_1 = (\tilde{y}_{11}, \dots, \tilde{y}_{1K})^\top$ \\
		& $\vdots$ & $\vdots$ & $\vdots$ & $\vdots$ & $\vdots$ \\
		& $n$ & $\bm{x}_{n}$ & $\bm z_n$ & ${y}_{n}$ &
		$\tilde{\bm y}_n = (\tilde{y}_{n1}, \dots, \tilde{y}_{nK})^{\top}$ \\  
		\midrule
		\multirow{3}{*}{$\mathcal{U}$}
		& $n+1$ & $\bm{x}_{n+1}$ & $\bm z_{n+1}$ & ? &
		$\tilde{\bm y}_{n+1} = (\tilde{y}_{(n+1)1}, \dots, \tilde{y}_{(n+1)K})^{\top}$\\
		& $\vdots$ & $\vdots$ & $\vdots$ & $\vdots$ & $\vdots$ \\
		& $n+N$ & $\bm{x}_{n+N}$ & $\bm z_{n+N}$ & ? &
		$\tilde{\bm y}_{n+N} = (\tilde{y}_{(n+N)1}, \dots, \tilde{y}_{(n+N)K})^{\top}$ \\
		\bottomrule
	\end{tabular}
\end{table}

\subsection{Optimal general-weighted MPPI (GW-MPPI)}
Given  $\mathcal{L}$, $\mathcal{U}$ and the predictions $\{\tilde{\bm y}_i\}_{i=1}^{n+N}$ from $K$ distinct ML prediction models, we utilize $K$ general weighting matrices $\{\W_k\}_{k=1}^K$ to leverage these $K$ predictions, respectively. To be specific, we define the GW-MPPI estimator  $\hat{\bm{\beta}}_{\bar{\W}}$ with $\bar{\W} = (\W_1^\top, \W_2^\top, \dots, \W_K^\top)^\top \in \mathbb{R}^{(Kp) \times p}$, by solving the following estimating equation:
\begin{equation}\label{eq:PPI_K_W}
	\begin{split}
		\bm\Phi_{\bar{\W}}^{(1)}(\bm{\beta})=&\frac{1}{n}\sum_{i=1}^{n}\nabla\hat{Q}_{h}(y_{i},\bm{x}_{i};\bm{\beta})\\
		-&\sum_{k=1}^{K}\W_k^\top\big\{\frac{1}{n}\sum_{i=1}^{n}\nabla\hat{Q}_{h}(\tilde{y}_{ik},\bm{x}_{i};\bm{\beta})-\frac{1}{N}\sum_{i=n+1}^{n+N}\nabla\hat{Q}_{h}(\tilde{y}_{ik},\bm{x}_{i};\bm{\beta})\big \}=\mathbf{0}.    
	\end{split}
\end{equation}
Similar to $\bm \Psi_{\W}^{(1)}(\bm \beta)$ in Section \ref{sec2},  it can be verified that the second term of  $\bm\Phi_{\bar{\W}}^{(1)}(\bm{\beta})$ has zero expectation regardless of the choice of $\W_k$ or the quality of $\{\tilde{\bm y}_i\}_{i=1}^{n+N}$. Therefore,  equation \eqref{eq:PPI_K_W} is always a feasible estimating equation for $\bm\beta_{0}$ in the presence of $K$ predictions. When $K = 1$, \eqref{eq:PPI_K_W} reduces to the estimating equation of GW-SPPI defined in \eqref{eq:PPI_W}. 

For the asymptotic analysis of the MPPI estimator, we define $\bar{\V}_2 \in \mathbb{R}^{(Kp) \times (Kp)}$ as a block matrix with the $(k,l)$-th block being $\bar{\V}_2^{(k,l)} = \operatorname{Cov}(\{I(\tilde y^{(k)}< \bm x^\top\bm\beta_0)-\tau\}\bm x,\{I(\tilde y^{(l)}< \bm x^\top\bm\beta_0)-\tau\}\bm x)=\mathbb{E}[ \bm{x x}^\top ( p_{\tilde{y}}^{(k,l)}(\bm{x}) - p_{\tilde{y}}^{(k)}(\bm{x}) p_{\tilde{y}}^{(l)}(\bm{x}) ) ] + \operatorname{Cov}( \bm{x}(\tau - p_{\tilde{y}}^{(k)}(\bm{x})), \bm{x}(\tau - p_{\tilde{y}}^{(l)}(\bm{x})))$
and $\bar{\V}_3 \in \mathbb{R}^{(Kp) \times p}$ is a block matrix with the $k$-th block being $\bar{\V}_3^{(k)} =\operatorname{Cov}(\{I(\tilde y^{(k)}<\bm x^\top\bm\beta_0)-\tau\}\bm x,\{I(y< \bm x^\top\bm\beta_0)-\tau\}\bm x)= \mathbb{E}[ \bm{x x}^\top ( p_{\tilde{y},y}^{(k)}(\bm{x}) - \tau p_{\tilde{y}}^{(k)}(\bm{x}) ) ]$ for $1 \leq k,l \leq K$, where $p_{\tilde{y}}^{(k)}(\bm{x}) = P(\tilde{y}^{(k)}<\bm{x}^\top \bm{\beta}_0 | \bm{x})$, $p_{\tilde{y},y}^{(k)}(\bm{x}) = P( \tilde{y}^{(k)} < \bm{x}^\top \bm{\beta}_0,y < \bm{x}^\top \bm{\beta}_0 | \bm{x})$ and $p_{\tilde{y}}^{(k,l)}(\bm{x}) = P(\tilde{y}^{(k)} < \bm{x}^\top \bm{\beta}_0, \tilde{y}^{(l)} < \bm{x}^\top \bm{\beta}_0 | \bm{x})$. {Subsequently, we reformulate Assumptions (A5) and (A6) to accommodate multiple prediction sources as follows.}

	\begin{itemize}
		\item [(A5$'$)] For each prediction source $k=1,\ldots,K$, the distribution function of $\tilde{\varepsilon}^{(k)}=\tilde{y}^{(k)}-\bm{x}^{\top}\bm{\beta}_0$ is continuous at zero.
		
		\item [(A6$'$)] The matrix $\bar \V_2$ corresponding to the $K$ prediction sources is positive definite.
	\end{itemize}

For any given weighting matrix $\bar{\W}$, Theorem \ref{th3} demonstrates that the proposed estimator $\hat{\bm{\beta}}_{\bar\W}$ follows an asymptotic normal distribution.

\begin{theorem} \label{th3}
	Under Assumptions (A1)-(A4), (A5$'$) and (A6$'$), as $n \to \infty$ and $N \to \infty$,  we have $ \sqrt{n}\big( \hat{\bm \beta}_{\bar{\W}}-\bm \beta_0 \big) \xrightarrow{d}
	{N} \big(\mathbf{0}, \bm \Sigma_{\bar{\W}} \big)$, where $\bm \Sigma_{\bar{\W}}={\bm S}^{-1} \V_{\bar{\W}}{\bm S}^{-1}$ with $\V_{\bar{\W}}=\V_{1}
	+  (1+\rho ) \bar{\W}^\top \bar{\V}_{2}  \bar{\W}
	-   \bar{\W}^\top \bar{\V}_{3} - \bar{\V}_{3}^\top \bar{\W} $. Further, if $\bar{\W}$ is chosen as
	\begin{equation}\label{opt4}
		{\bar{\W}^{*}} = (1+\rho)^{-1}\bar{\V}^{-1}_{2} \bar{\V}_{3},
	\end{equation}
	then $\operatorname{tr}\{\bm \Sigma_{\bar{\W}}\}$ attains its minimum.
\end{theorem}

{Similar to Remark 1, 
$\bar\W^{*}$ is simultaneously the optimal choice in terms of mean squared error.
Rather than making an all-in-or-all-out decision for each prediction model, the proposed weighting scheme adaptively allocates more weight to informative predictions and downweights less informative ones. As a result, MPPI can simultaneously harvest efficiency gains from accurate predictions while protecting against variance inflation caused by inaccurate predictions, enabling component-wise and adaptive aggregation of multiple prediction sources.}
In practical applications, we can estimate the optimal ${\bar{\W}}^{*}$
by the plug-in substitutes:
\begin{equation}\label{eq:W_opt_K}
	\hat{\bar{\W}}^{*} = \frac{N}{n+N}\hat{\bar{\V}}_2^{-1}\hat{\bar{\V}}_3,
\end{equation}
{where $\hat{\bar{\V}}_2=\frac{N}{(n+N)n}\sum_{i=1}^{n}\big[\{I(\tilde{\bm y}_i<\bm x_i^\top\hat{\bm\beta})-\tau\}\bm x_i-\frac{1}{n}\sum_{j=1}^{n} $ $\{I(\tilde{\bm y}_j<\bm x_j^\top\hat{\bm\beta})-\tau
	\}\bm x_j\big]^{\otimes 2}
	+\frac{n}{(n+N)N}\sum_{i=n+1}^{n+N}
	\big[\{I(\tilde{\bm y}_i<\bm x_i^\top\hat{\bm\beta})-\tau\}\bm x_i-\frac{1}{N}\sum_{j=n+1}^{n+N}\{I(\tilde{\bm y}_j<\bm x_j^\top\hat{\bm\beta})-\tau\}\bm x_j\big]^{\otimes 2}$ and 
	$
	\hat{\bar{\V}}_3
	=\frac{1}{n}\sum_{i=1}^{n}\big[\{I(\tilde{\bm y}_i<\bm x_i^\top\hat{\bm\beta})-\tau\}\bm x_i-\frac{1}{n}\sum_{j=1}^{n}\{I(\tilde{\bm y}_j<\bm x_j^\top\hat{\bm\beta})-\tau\}\bm x_j\big]\times\big[\{I(y_i-\bm x_i^\top\hat{\bm\beta}<0)-\tau\}\bm x_i-\frac{1}{n}\sum_{j=1}^{n}\{I(y_j-\bm x_j^\top\hat{\bm\beta}<0)-\tau\}\bm x_j\big]^\top $ with  $I(\tilde{\bm y}_i<\bm x_i^\top\hat{\bm\beta})=(I(\tilde{ y}_{i1}<\bm x_i^\top\hat{\bm\beta}),\cdots,I(\tilde{ y}_{iK}<\bm x_i^\top\hat{\bm\beta}))^\top$.
}

\begin{theorem} \label{th4}
	(i) (Safety). Under the assumptions of Theorem \ref{th3},  as $n \to \infty$ and $N \to \infty$, we have
	\[
	\sqrt{n}(\hat{\bm{\beta}}_{\hat{\bar{\W}}^{*}} -  {\bm{\beta}}_{0})
	\xrightarrow{d} N(\bm 0,\, \bm{\Sigma}_{\bar{\W}^{*}}),
	\]
	where $\bm{\Sigma}_{\bar{\W}^{*}}={\bm S}^{-1} \V_{\bar{\W}^{*}}  {\bm S}^{-1}$ with 
	$\V_{\bar{\W}^{*}}  =
	\V_{1}- (1+\rho)^{-1}
	\bar{\V}_{3}^\top \bar{\V}_{2}^{-1} \bar{\V}_{3}$,
	which implies that {$\bm{\Sigma}_{\bar{\W}^{*}}\preceq {\bm S}^{-1} \V_{1}  {\bm S}^{-1}$.}
	(ii)  (Adaptivity). Suppose $\tilde{y}^{(k)} \equiv y$ for some $k$ and the assumptions of Theorem \ref{th3} hold, then we have {$\bar{\V}_{3}^\top\bar{\V}_{2}^{-1}\bar{\V}_{3}=\V_1$}
	and $\bar{\V}_{\bar{\W}^{*}}  = \rho/(1+\rho)\V_{1}$. This leads to
	\[
	\sqrt{N+n}(\hat{\bm{\beta}}_{\hat{\bar{\W}}^{*}} -  {\bm{\beta}}_{0})
	\xrightarrow{d} N(\bm{0},\, {\bm S}^{-1} \V_{1} {\bm S}^{-1}).
	\]
\end{theorem}

Theorem \ref{th4} extends the safety and adaptivity guarantees to the multiple-prediction setting. {Under some regularity conditions and the plug-in consistently estimated optimal weights},
the safety result in (i) shows that optimally aggregating information from multiple prediction models ensures {that the proposed estimator is asymptotically no less efficient than the classical estimator with respect to the Loewner order of their
asymptotic covariance matrices or their traces, regardless of the quality of the individual prediction models}. Result (ii) establishes an adaptivity property: {when at least one of the prediction models is perfectly accurate, the proposed estimator attains the same asymptotic distribution as the corresponding oracle estimator with access to the true responses for all unlabeled observations.}

{\remark
		The estimation of $\hat{\bar{\V}}_{2}^{-1}$ in \eqref{eq:W_opt_K}
	may become numerically unstable in finite samples when $n$ is not sufficiently large relative to $p$ or $Kp$, or when the multiple predictions exhibit strong multicollinearity. 
	In this case, 
	$\hat{\bar{\V}}_{2}^{-1}$
	can be replaced by a ridge-shrinkage 
	inverse $(\hat{\bar{\V}}_{2}+\lambda \bm I_{Kp})^{-1}$ to improve numerical stability, where $\lambda>0$ is a 
	tuning parameter selected 
	via cross-validation or set based on the magnitude of the diagonal elements of $\hat{\bar{\V}}_{2}$,
	and $\bm I_{Kp}$ denotes the $Kp\times Kp$ identity matrix. We then substitute $\bar{\W}$ in \eqref{eq:PPI_K_W} with 
	$
	\hat{\bar{\W}}_r^{*} = \frac{N}{n+N}(\hat{\bar{\V}}_{2}+\lambda \bm I_{Kp})^{-1}\hat{\bar{\V}}_3
	$ and define
	the ridge-regularization GW-MPPI (RGW-MPPI) estimator $\hat{\bm\beta}_{\hat{\bar{\W}}_{r}^{*}}$ as the solution. This measure can effectively prevent extreme weights caused by near-singular matrices and shrink $\hat{\bar{\V}}_2$ towards a more stable solution.
	Moreover, 
	when $Kp$ is comparable to or exceeds the sample size $n$, the unstable problem becomes more severe.  In this case, $\bar \W^*$ can be estimated via penalized  multi-response regression. To be specific, recall that $\bar \W^*$ in Theorem 3 is given by
		\begin{align*}
			\bar \W^*&=(1+\rho)^{-1} \{\operatorname{Var}[\bm\eta]\}^{-1} \operatorname{Cov}[\bm\eta, \bm\phi]\\
			&=(1+\rho)^{-1} \{\mathbb{E}[(\bm\eta-\mathbb{E}[\bm\eta])(\bm\eta-\mathbb{E}[\bm\eta])^\top]\}^{-1} \mathbb{E}[(\bm\eta-\mathbb{E}[\bm\eta]) \bm\phi^\top],
		\end{align*}
		where $\bm\eta=(\{I(\tilde y^{(1)}< \bm x^\top\bm\beta_0)-\tau\}\bm x^\top,\ldots, \{I(\tilde y^{(K)}< \bm x^\top\bm\beta_0)-\tau\}\bm x^\top)^\top$ and $\bm\phi=\{I(y< \bm x^\top\bm\beta_0)-\tau\}\bm x$. Therefore, $\bar \W^*$ can be viewed as the solution to a multi-response linear regression problem (omitting the scale factor $(1+\rho)^{-1}$), where $\bm\phi$ can be treated as the $p$-dimensional response and $\bm\eta-\mathbb{E}[\bm\eta]$ is the $Kp$-dimensional covariates. Consequently, the dimension reduction problem in estimating $\bar \W^*$ is formulated as the following regularized multi-response regression with $Kp \times p$ parameters:
		\begin{equation*}
			\hat{\bar\W}_s^{*} \in \frac{N}{n+N} \arg\min_{\bar \W \in \mathbb{R}^{Kp \times p}}
			\big\{
			\frac{1}{2n} \sum_{i=1}^n
			\big\| \hat{\bm \phi}_i - \bar \W^\top (\hat{\bm\eta}_i-\frac{1}{n}{\sum_{j=1}^{n}}\hat{\bm\eta}_j)\big\|^2
			+ \lambda_{\bar\W} \Omega(\bar \W)
			\big\},
		\end{equation*}
		where $\hat{\bm \phi}_i=\{I(y_i< \bm x_i^\top\hat{\bm\beta})-\tau\}\bm x_i$ and $\hat{\bm\eta}_{i}=(\{I(\tilde y_i^{(1)}< \bm x_i^\top\hat{\bm\beta})-\tau\}\bm x_i^\top, \ldots, \{I(\tilde y_i^{(K)}< \bm x_i^\top\hat{\bm\beta})-\tau\}\bm x_i^\top )^\top$ are proper estimators of ${\bm \phi}_i$ and ${\bm\eta}_i$, $\lambda_{\bar \W} >0$ is the tuning parameter, and $\Omega(\cdot)$ is a penalty function determined by the 
		sparsity assumption on $\bar \W^*$. For example, if $\bar \W^*$ is element-wise sparse, then $\Omega(\bar \W^*)=\sum_{i=1}^{Kp}\sum_{j=1}^p |w_{ij}|$, where $w_{ij}$ is the $(i,j)$-th element of $\bar \W^*$; if $\bar \W^*$ is row-wise sparse, then $\Omega(\bar \W^*)=\sum_{i=1}^{Kp} \|\bm w_{i}\|$, where $\bm w_{i}$ is the $i$-th row of $\bar \W^*$.  The resulting estimator 
		$\hat{\bm{\beta}}_{\hat{\bar{\W}}_s^{*}}$ is then called  sparsity-regularization GW-MPPI (SGW-MPPI) estimator. {Both RGW-MPPI and SGW-MPPI estimators may improve the finite-sample stability of the estimated weighting matrix} (see our numerical experiments in Section \ref{sec4.3}).  However, these extensions require careful investigation of the modified inverse or additional sparsity assumptions on $\bar \W^{*}$, and are thus  beyond the scope of the current paper and left for future research.}

\subsection{Optimal diagonal-weighted MPPI (DW-MPPI) and scalar-weighted MPPI
(SW-MPPI)}
Similar to Section \ref{sec2.2}, we 
consider two restricted forms of the weighting matrices $\bm W_k$ for $k=1,\ldots,K$ by constraining them to be diagonal matrices or scaled identity matrices, thereby reducing the total number of free parameters from $Kp^2$ to $Kp$ and $K$, respectively. Specifically, for DW-MPPI, let $\bar{\W}_{\bar{\bm w}}
=
\left\{
\operatorname{diag}(\bm w_1),
\operatorname{diag}(\bm w_2),
\dots,
\operatorname{diag}(\bm w_K)
\right\}^{\top}
\in \mathbb{R}^{(Kp)\times p},
$ indexed by $\bar{\bm w}=(\bm w_1^\top, \dots, \bm w_K^\top)^\top \in \mathbb{R}^{Kp}$  with
$
\bm w_k=(w_{k1},\ldots,w_{kp})^\top\in\mathbb{R}^p
$;
for SW-MPPI, we instead consider
$
\bar{\W}_{\bar{\mathfrak w}}
=
(w_1\bm I_p,\ldots,$ $w_K\bm I_p)^\top
$
indexed by $\bar{\mathfrak w}=(w_1,\ldots,w_K)^\top\in\mathbb{R}^K$.
Accordingly, we define the estimating functions
$\bm\Phi_{\bar{\bm w}}^{(2)}(\bm\beta)$ and
$\bm\Phi_{\bar{\mathfrak w}}^{(3)}(\bm\beta)$ by setting
$\bar{\W}=\bar{\W}_{\bar{\bm w}}$ and
$\bar{\W}=\bar{\W}_{\bar{\mathfrak w}}$ in
\eqref{eq:PPI_K_W}, respectively. The corresponding DW-MPPI and SW-MPPI estimators are then defined as
the solutions to
$
\bm\Phi_{\bar{\bm w}}^{(2)}(\bm\beta)=\mathbf 0$ and
$\bm\Phi_{\bar{\mathfrak w}}^{(3)}(\bm\beta)=\mathbf 0,
$
respectively. It then follows directly from
Theorem \ref{th3} that
$
\sqrt{n}(\hat{\bm{\beta}}_{\bar\wo} - \bm \beta_0) \stackrel{d}{\to} N(\mathbf{0}, \bm \Sigma_{\bar\wo})$
and
$\sqrt{n}\big( \hat{\bm \beta}_{\bar{\mathfrak{w}}}-\bm \beta_0 \big)
\xrightarrow{d}
{N} \big(\mathbf{0}, \bm \Sigma_{\bar{\mathfrak{w}}} \big)
$
under the required assumptions, where
$\bm \Sigma_{\bar{\wo}}={\bm S}^{-1} \V_{\bar{\wo}} {\bm S}^{-1}$ with 
$\V_{\bar{\wo}}=\V_{1}+
(1+\rho )
\bar{\W}_{\bar{\wo}}^\top \bar{\V}_{2}  \bar{\W}_{\bar{\wo}}
-   \bar{\W}_{\bar{\wo}} ^\top \bm{\bar{\V}}_{3} - \bm{\bar{\V}}_{3}^\top \bar{\W}_{\bar{\wo}} $
and  $\bm \Sigma_{\bar{\mathfrak{w}}}={\bm S}^{-1} \V_{\bar{\mathfrak{w}}} {\bm S}^{-1}$ with 
$\V_{\bar{\mathfrak{w}}}=\V_{1}
+  (1+\rho )
\bar{\W}_{\bar{\mathfrak{w}}}^\top \bar{\V}_{2}  \bar{\W}_{\bar{\mathfrak{w}}}
-   \bar{\W}_{\bar{\mathfrak{w}}} ^\top \bm{\bar{\V}}_{3} - \bm{\bar{\V}}_{3}^\top \bar{\W}_{\bar{\mathfrak{w}}}$.

To investigate the optimal value of $\bar{\wo}\in\mathbb{R}^{Kp}$, we introduce a matrix $\bm L\in \mathbb{R}^{(Kp^2)\times (Kp)}$, whose role is to map the $j$-th component $w_{kj}$ of $\bm{w}_k$ to the position within $\operatorname{vec}(\bar{\W}_{\bar{\wo}})\in \mathbb{R}^{ Kp^2}$ that corresponds to the element located at the $j$-th row and $j$-th column of the $k$-th block in $\bar{\W}_{\bar{\wo}}$ for $1 \leq j \leq p$ and $1 \leq k \leq K$. Based on this construction, the following exact equality holds: $\operatorname{vec}(\bar{\W}_{\bar{\wo}}) = \bm L\, \bar{\wo}$, which establishes an explicit connection between $\bar{\wo}$ and $\bar{\W}_{\bar{\wo}}$ via the matrix $\bm L$. The following proposition establishes the optimal choices of $\bar{\wo}$ and $\bar{\mathfrak{w}}$ that minimize the traces of the asymptotic covariance matrices, respectively.

\begin{proposition} \label{pro5}
	If $\bar{\wo}$ and $\bar{\mathfrak{w}}$ are chosen as 
	\begin{align}\notag
		&\bar{\wo}^{*} =
		(1+\rho)^{-1}\big [ \bm L^\top \big(   \bm S^{-2} \otimes  \bar{\V}_{2} \big) \bm L  \big ] ^{-1}
		\big[   \bm L^\top \operatorname{vec}(\bar{\V}_{3} \bm S^{-2}) \big ],\\
		&\bar{\mathfrak{w}}^*=(1+\rho)^{-1} [\operatorname{tr}(\bm S^{-1}\bar{\V}^{(k,l)}_2\bm S^{-1})]_{k,l}^{-1} \cdot[\operatorname{tr}(\bm S^{-1}\bar{\V}^{(k)}_3\bm S^{-1})]_k,\;\;k,l=1,\ldots K.
	\end{align}
	then $\operatorname{tr} \{\bm \Sigma_{\bar\wo}\}$ and $\operatorname{tr}\{\bm \Sigma_ {\bar{\mathfrak{w}}}\}$  attain their {respective minimum}, where $[a]_{k,l}$ denotes a $K \times K$ matrix whose $(k,l)$-th entry is $a$ and $[b]_k$ denotes a $K \times 1$ column vector whose $k$-th entry is $b$.
\end{proposition}

Practically, one can estimate the optimal weights $\bar{\wo}^{*}$ and $\bar{\mathfrak{w}}^*$  by
\begin{align}
	&\hat{\bar{\wo}}^{*} =
	\frac{N}{n+N}\big [ \bm L^\top \big(   \hat{\bm S}^{-2}\otimes  \hat{\bar{\V}}_{2} \big) \bm L  \big ] ^{-1}
	\big[   \bm L^\top \operatorname{vec}(\hat{\bar{\V}}_{3}  \hat{\bm S}^{-2}) \big ], \label{eq:omega_k}\\
	&\hat{\bar{\mathfrak{w}}}^*=\frac{N}{n+N}[\operatorname{tr}(\hat{\bm S}^{-1}\hat{\bar{\V}}^{(k,l)}_2\hat{\bm S}^{-1})]_{k,l}^{-1} \cdot[\operatorname{tr}(\hat{\bm S}^{-1}\hat{\bar{\V}}^{(k)}_3\hat{\bm S}^{-1})]_k,~~k,l=1,\ldots K. \label{eq:lambda_opt}
\end{align}
where $\hat{\bar{\V}}^{(k,l)}_2$ is the $(k,l)$-th block of $\hat{\bar{\V}}_2$ and $\hat{\bar{\V}}^{(k)}_3$ is the $k$-th block of $\hat{\bar{\V}}_3$.
After obtaining the estimated $\hat{\bar{\wo}}^{*}$ and $\hat{\bar{\mathfrak{w}}}^*$, we formulate the optimal DW-MPPI and SW-MPPI estimators as $\hat{\bm{\beta}}_{\hat{\bar{\wo}}^*}$  and $\hat{\bm{\beta}}_{\bar{\mathfrak{w}}^*}$.  The asymptotic theoretical properties are established in the following proposition.

\begin{proposition} \label{pro6} 
	(i) Under the assumptions of Theorem \ref{th3}, as $n \to \infty$ and $N \to \infty$, we have
	$$
	\sqrt{n}(\hat{\bm{\beta}}_{\hat{\bar{\wo}}^{*}} - \bm{\beta}_0)
	\xrightarrow{d} N(\bm{0},  \bm{\Sigma}_{\bar{\wo}^{*}}
	),~\sqrt{n}(\hat{\bm{\beta}}_{\hat{\bar{\mathfrak{w}}}^*} -  {\bm{\beta}}_{0} )
	\xrightarrow{d} N(\bm0,\, \bm{\Sigma}_{\bar{\mathfrak{w}}^*}),
	$$
	where $\bm{\Sigma}_{\bar{\wo}^{*}}={\bm S}^{-1} \V_{{\bar{\wo}^{*}}} {\bm S}^{-1}$ with ${\V_{\bar{\wo}^{*}}} =\V_{1}
	+  (1+\rho )\bar{\W}_{\bar{\wo}^{*}}^\top  \bar{\V}_{2}  \bar{\W}_{\bar{\wo}^{*}}
	-   \bar{\W}_{\bar{\wo}^{*}}^\top \bar{\V}_{3} - \bar{\V}_{3}^\top \bar{\W}_{\bar{\wo}^{*}} $
	and
	$\bm{\Sigma}_{\bar{\mathfrak{w}}^*}={\bm S}^{-1} \V_{\bar{\mathfrak{w}}^*} {\bm S}^{-1}$ with  $\V_{\bar{\mathfrak{w}}^*}  =  \V_{1}
	+  (1+\rho )
	\bar{\W}_{\bar{\mathfrak{w}}^*}^\top \bar{\V}_{2}  \bar{\W}_{\bar{\mathfrak{w}}^*}
	-   \bar{\W}_{\bar{\mathfrak{w}}^*} ^\top \bm{\bar{\V}}_{3} - \bm{\bar{\V}}_{3}^\top \bar{\W}_{\bar{\mathfrak{w}}^*} $. (ii) $\operatorname{tr}\{\bm{\Sigma}_{\bar{\W}^{*}}\} \leq\operatorname{tr}\{\bm{\Sigma}_{\bar{\wo}^{*}}\} \leq\operatorname{tr}\{\bm{\Sigma}_{\bar{\mathfrak{w}}^{*}}\} \leq \operatorname{tr}\{\bm{\Sigma}_{\bar{\mathfrak{w}}}\}$.
\end{proposition}

Similar to Proposition \ref{pro2}, Proposition \ref{pro6}(i) establishes that plugging in the estimated optimal weights does not influence the asymptotic normality of $\hat{\bm{\beta}}_{\hat{\bar{\wo}}^{*}}$ and  $\hat{\bm{\beta}}_{\hat{\bar{\mathfrak{w}}}^*}$, and Proposition \ref{pro6}(ii) establishes a clear efficiency ordering under the trace criterion: the optimal general-weighting scheme asymptotically achieves the smallest trace of the asymptotic covariance matrix, while the optimal diagonal and scalar restrictions may incur additional efficiency loss, although each remains asymptotically optimal within its respective class.

Now we summarize the three MPPI methods in Algorithm \ref{alg2}. For ease of presentation, denote by $\hat{\bar{\W}}^{opt}$ the generic optimal weighting matrix obtained from GW-MPPI, DW-MPPI or SW-MPPI, and let $\hat{\bm{\beta}}_{\hat{\bar{\W}}^{opt}}$ be the solution to the estimating equation \eqref{eq:PPI_K_W} with $\bar{\W}=\hat{\bar{\W}}^{opt}$.
An overview of the proposed optimal SPPI and MPPI frameworks is provided in Figure 1.

\begin{algorithm}[h]
	\caption{Optimal MPPI for CQR}
	\label{alg2}
	\textbf{Input:} Data $\mathcal{L} \cup \mathcal{U}$, $K$ distinct ML prediction models $\{ \tilde{f}_k\}_{k=1}^{K}$, quantile level $\tau$, bandwidth $h$,
    confidence level $1-\alpha$.
	\begin{algorithmic}
		\State \textbf{step 1}: Obtain the classical estimator $\hat{\bm{\beta}}$ by solving $\frac{1}{n}\sum_{i=1}^{n}\nabla\hat{Q}_{h}(y_{i},{\bm x}_{i};\bm{\beta})=\bm{0}$.
		\State \textbf{step 2}: Obtain the optimal weighting matrix $\hat{\bar{\W}}^{opt}$ in \eqref{eq:W_opt_K}, \eqref{eq:omega_k} or \eqref{eq:lambda_opt}.
		\State \textbf{step 3}: Obtain the optimal MPPI estimator $\hat{\bm{\beta}}_{\hat{\bar{\W}}^{opt}}$ by solving \eqref{eq:PPI_K_W} with $\bar{\W}=\hat{\bar{\W}}^{opt}$.
		\State \textbf{step 4}: Obtain the estimated asymptotic variance of $\hat{\bm{\beta}}_{\hat{\bar{\W}}^{opt}}$: $\hat{\bm \Sigma}_{\hat{\bar{\W}}^{opt}} =  \hat{\bm S}^{-1} \hat{\V}_{\hat{\bar{\W}}^{opt}}\hat{\bm S}^{-1}$, where {$\hat{\V}_{\hat{\bar{\W}}^{opt}} = 
			\hat{\V}_{1}+  \frac{n+N}{N}(\hat{\bar{\W}}^{opt})^\top \hat{\bar{\V}}_{2}  \hat{\bar{\W}}^{opt} - (\hat{\bar{\W}}^{opt})^\top \hat{\bar{\V}}_{3} - \hat{\bar{\V}}_{3}^\top \hat{\bar{\W}}^{opt}$}, with $\hat{\V}_1$ defined in Algorithm \ref{alg1}, $\hat{\bar{\V}}_2$ and $\hat{\bar{\V}}_3$ presented in \eqref{eq:W_opt_K}.
	\end{algorithmic}
	\textbf{Output:} Optimal MPPI  estimator $\hat{\bm{\beta}}_{\hat{\bar{\W}}^{opt}}$; standard error $\sqrt{(\hat{\bm \Sigma}_{\hat{\bar{\W}}^{opt}})_{jj}/n}$; $(1-\alpha)$-level confidence interval $\mathcal{C}_{\alpha,j}^{\hat{\bar{\W}}^{opt}} =  ( \hat{\bm{\beta}}_{\hat{\bar{\W}}^{opt},j} \pm z_{1-\alpha/2}\sqrt{(\hat{\bm \Sigma}_{\hat{\bar{\W}}^{opt}})_{jj}/n}   )$.
\end{algorithm}

\begin{figure}[h]
    \hspace*{-2em}\includegraphics[width=1.1\textwidth]{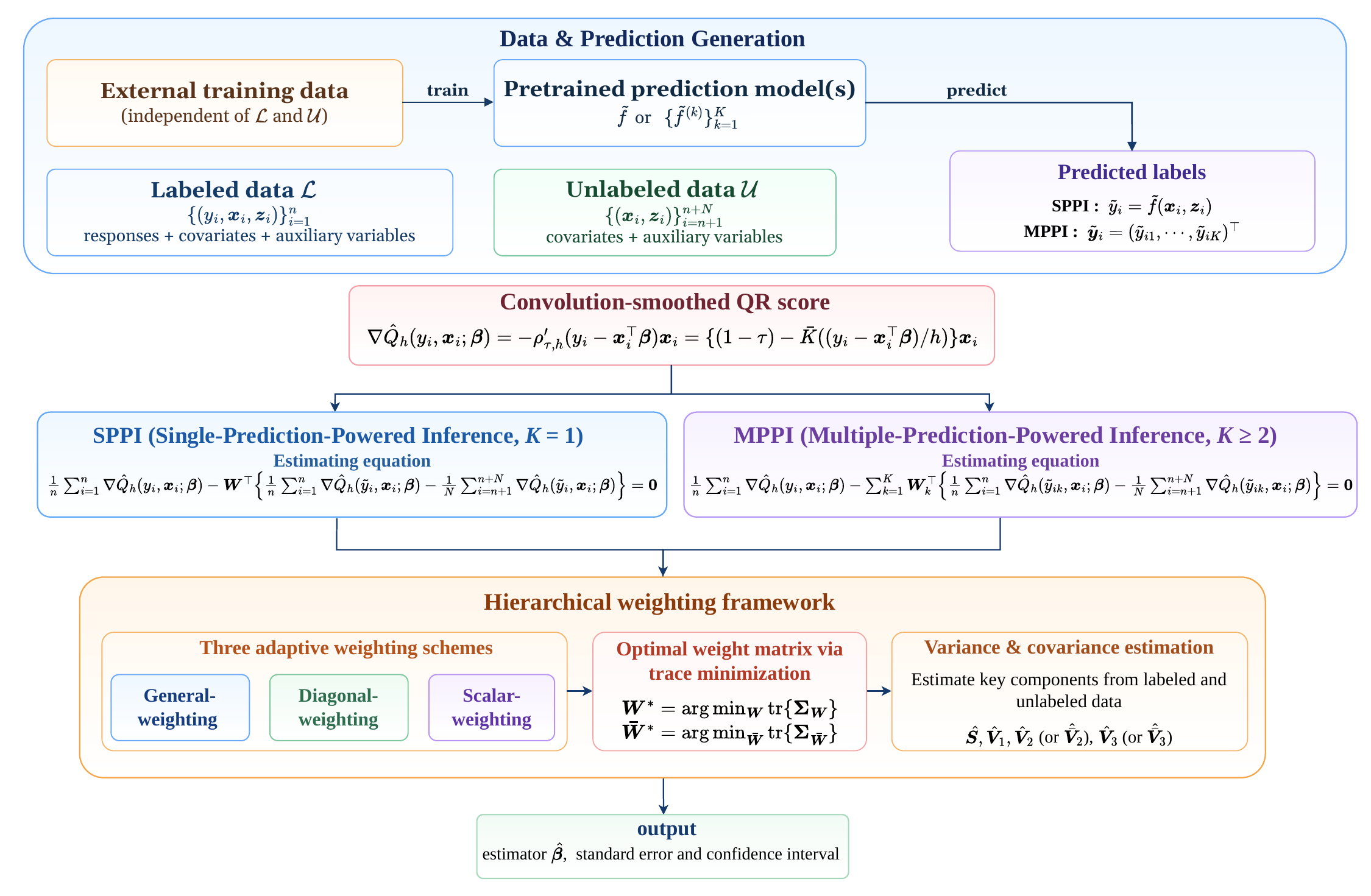}
    \caption{Overview of the proposed optimal SPPI and MPPI frameworks.}
    \label{fig:framework}
\end{figure}

 \section{Simulation results}\label{sec4}
 This section presents simulation studies to evaluate the finite-sample performance of the proposed optimal SPPI and MPPI estimators. For both SPPI and MPPI, we first consider synthetic predictions under controlled settings, which allow us to systematically examine the effects of prediction quality and unlabeled sample size, and then generate predictions by trained ML models to evaluate the proposed methods under more realistic settings.
 All simulation results are based on 500 replications.
 
 \subsection{Simulation for SPPI}\label{sec4.1}

 \subsubsection{SPPI with synthetic predictions}

{Unless otherwise specified,} the data are generated from:
\begin{equation}
\label{sppi1}
y_i = \bm{x}_i^\top\bm{\beta}_0+\varepsilon_i-F_{\varepsilon}^{-1}(\tau), \ i=1,~\ldots,n+N,
\end{equation}
where 
$\bm{\beta}_0 = (3, -1, 2, -0.5)^\top$, 
$\varepsilon_i=\sqrt{r}z_i+\sqrt{2-r}u_i$ with $r=1.2$, $z_i$, $u_i$ are i.i.d. from $N(0,1)$, and
$
F_{\varepsilon}$ is the cumulative distribution function of $\varepsilon_i$.    The covariates $\bm{x}_i$ are generated from multivariate normal distribution $N(\bm{0},\bm{\Sigma})$ and $\bm{\Sigma}$ is a diagonal matrix whose diagonal entries are $(4, 3, 2, 1)$. The generated data are partitioned into two i.i.d. datasets: $\{(y_i, \bm x_i, z_i) \}_{i=1}^{n}$ and $\{(\bm x_i, z_i)\}_{i=n+1}^{n+N}$. For the single prediction model, as in \cite{angelopoulos2024ppi} and \cite{shan2025sada}, we contaminate the true responses $y_i$ to form the synthetic predictions $\tilde{y}_i$ for $i=1,\ldots,n+N$ by adding extra noise as follows:
\[
\tilde{y}_i=(1-\gamma) y_{i} + \gamma  \epsilon_{i}, \ i=1,\ldots,n+N,
\]
where $\epsilon_{i}$ is i.i.d. from $N(0, 0.5^2)$ and the parameter $\gamma\in [0,1]$ regulates the quality of the predicted values, i.e.,  
a smaller $\gamma$ indicates that the predicted value is closer to the true response value. 
The following two scenarios are considered: (i) fix  $\gamma=0.1$ and $n=500$, vary $N \in \{500, 1000, 1500, 2000, 3000, 5000\}$; 
(ii) fix $n=500$ and $N=5000$,  vary $\gamma \in \{0.05, 0.1, 0.15, 0.2, 0.25, 0.3\}$. 
We compare the following methods:
\begin{enumerate}
    \item[(i)] Our proposed GW-SPPI, DW-SPPI and SW-SPPI estimators using the estimated optimal weights {in the form of}
    general matrix, diagonal matrix and scalar, respectively;
    \item[(ii)] The {ordinary} PPI and EIF estimators based on the CQR by setting $\W=\bm{I}_p$ \citep{angelopoulos2023prediction} and $\W=\operatorname{diag}\{ N/(N+n),\ldots,N/(N+n)\}$ \citep{miao2025assumption} {in \eqref{eq:PPI_W}}, respectively.
\end{enumerate}
To implement the CQR, we apply Gaussian kernel $K(u) = \phi(u)$ and the resulting smoothed loss is $\rho_{\tau,h}(u) = hG(u/h)/2 + (\tau - 1/2)u$, where $G(u) = (2/\pi)^{1/2}e^{-u^{2}/2} + u\{1 - 2\Phi(-u)\}$. Following \cite{he2023smoothed}, we set $h=\{(p+\log n)/n\}^{2/5}$, which satisfies the bandwidth conditions in Assumption (A4).
 {To obtain the numerical solutions, all 
augmented smoothed estimating equations are solved by R using the \texttt{nleqslv} package with the classical CQR estimator \citep{he2023smoothed} used as the initial value.}

\begin{figure}[!t]
\hspace*{-2em}
\includegraphics[width=1.02\linewidth]{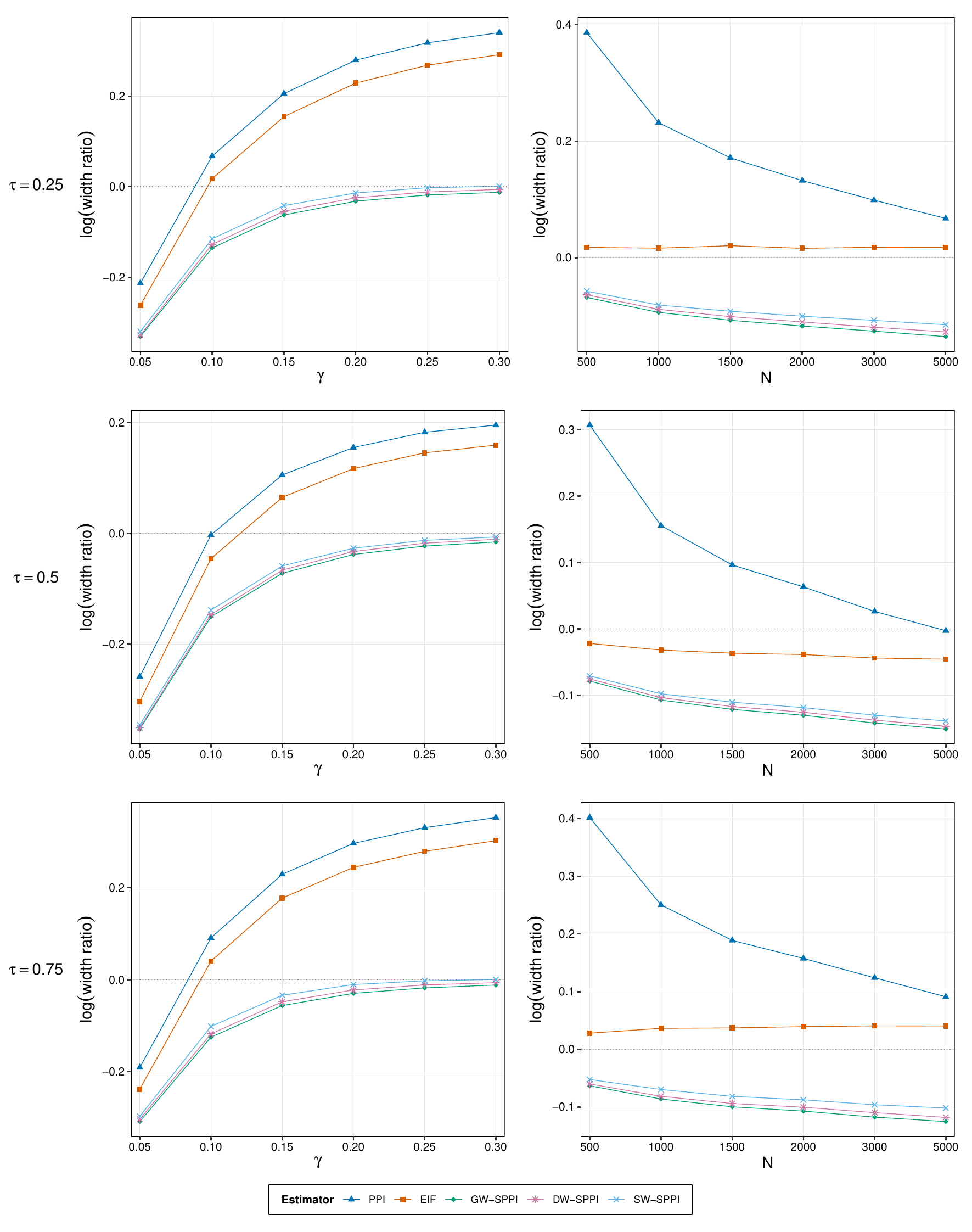}
    \caption{Logarithm of the WRs for SPPI with synthetic predictions.}
    \label{fig:CI_S1}
\end{figure}

\begin{table}[!t]
\centering
\renewcommand{\arraystretch}{0.98}
\caption{{ABs ($\times 10$) and   SEs} ($\times 10$ in parentheses), CPs and WRs with MCSEs (in parentheses) for SPPI with synthetic predictions ($\tau=0.5$).}
\label{tab:sppi_synthetic}
\setlength{\tabcolsep}{2.8pt}
\begin{tabular}{ccccccc}
\toprule
\multirow{2}{*}{Parameter}
& \multirow{2}{*}{Metric}
& \multirow{2}{*}{PPI}
& \multirow{2}{*}{EIF}
& \multicolumn{3}{c}{SPPI}\\
\cmidrule(lr){5-7}
& & & & GW & DW & SW\\
\midrule
& & \multicolumn{5}{c}{Results for varying $\gamma$}\\
0.05 &  AB & 0.004(0.313) & 0.007(0.300) & 0.008(0.285) & 0.011(0.286) & 0.011(0.287)\\
     & CP   & 0.968(0.008) & 0.966(0.008) & 0.962(0.009) & 0.964(0.008) & 0.966(0.008)\\
     & WR   & 0.780(0.005) & 0.746(0.004) & 0.708(0.004) & 0.710(0.004) & 0.714(0.004)\\

0.10 &  AB & 0.016(0.405) & 0.018(0.388) & 0.008(0.349) & 0.016(0.351) & 0.022(0.353)\\
     & CP   & 0.966(0.008) & 0.964(0.008) & 0.954(0.009) & 0.960(0.009) & 0.960(0.009)\\
     & WR   & 1.003(0.005) & 0.961(0.005) & 0.863(0.003) & 0.867(0.003) & 0.874(0.003)\\

0.15 &  AB & 0.009(0.451) & 0.011(0.433) & 0.003(0.378) & 0.014(0.380) & 0.019(0.383)\\
     & CP   & 0.962(0.009) & 0.964(0.008) & 0.956(0.009) & 0.958(0.009) & 0.958(0.009)\\
     & WR   & 1.116(0.005) & 1.071(0.005) & 0.932(0.002) & 0.938(0.002) & 0.945(0.002)\\

0.20 &  AB & 0.009(0.474) & 0.011(0.456) & 0.005(0.391) & 0.016(0.393) & 0.020(0.395)\\
     & CP   & 0.958(0.009) & 0.958(0.009) & 0.954(0.009) & 0.954(0.009) & 0.954(0.009)\\
     & WR   & 1.172(0.005) & 1.128(0.005) & 0.964(0.002) & 0.969(0.002) & 0.975(0.002)\\

0.25 &  AB & 0.000(0.487) & 0.003(0.470) & 0.008(0.397) & 0.017(0.399) & 0.020(0.401)\\
     & CP   & 0.968(0.008) & 0.966(0.008) & 0.954(0.009) & 0.954(0.009) & 0.956(0.009)\\
     & WR   & 1.205(0.005) & 1.160(0.005) & 0.978(0.002) & 0.983(0.001) & 0.988(0.002)\\

0.30 &  AB & 0.004(0.494) & 0.001(0.476) & 0.012(0.400) & 0.019(0.402) & 0.021(0.403)\\
     & CP   & 0.960(0.009) & 0.960(0.009) & 0.954(0.009) & 0.954(0.009) & 0.952(0.010)\\
     & WR   & 1.221(0.005) & 1.177(0.005) & 0.985(0.001) & 0.990(0.001) & 0.994(0.001)\\

& & \multicolumn{5}{c}{Results for varying $N$}\\

500 &  AB & 0.012(0.552) & 0.014(0.397) & 0.012(0.375) & 0.018(0.377) & 0.020(0.378)\\
    & CP   & 0.966(0.008) & 0.956(0.009) & 0.954(0.009) & 0.954(0.009) & 0.956(0.009)\\
    & WR   & 1.369(0.008) & 0.982(0.004) & 0.927(0.002) & 0.930(0.002) & 0.934(0.002)\\

1000 &  AB & 0.003(0.474) & 0.016(0.393) & 0.010(0.365) & 0.017(0.366) & 0.021(0.368)\\
     & CP   & 0.954(0.009) & 0.958(0.009) & 0.958(0.009) & 0.958(0.009) & 0.956(0.009)\\
     & WR   & 1.177(0.006) & 0.974(0.004) & 0.901(0.003) & 0.905(0.002) & 0.910(0.003)\\

1500 &  AB & 0.019(0.447) & 0.026(0.391) & 0.014(0.360) & 0.022(0.361) & 0.028(0.364)\\
     & CP   & 0.968(0.008) & 0.962(0.009) & 0.962(0.009) & 0.964(0.008) & 0.962(0.009)\\
     & WR   & 1.108(0.006) & 0.969(0.004) & 0.889(0.003) & 0.892(0.003) & 0.899(0.003)\\

2000 &  AB & 0.023(0.433) & 0.027(0.391) & 0.015(0.356) & 0.023(0.358) & 0.029(0.361)\\
     & CP   & 0.972(0.007) & 0.966(0.008) & 0.960(0.009) & 0.962(0.009) & 0.962(0.009)\\
     & WR   & 1.072(0.006) & 0.967(0.004) & 0.881(0.003) & 0.885(0.003) & 0.891(0.003)\\

3000 &  AB & 0.020(0.417) & 0.023(0.389) & 0.011(0.352) & 0.019(0.354) & 0.025(0.356)\\
     & CP   & 0.964(0.008) & 0.966(0.008) & 0.956(0.009) & 0.956(0.009) & 0.958(0.009)\\
     & WR   & 1.033(0.005) & 0.963(0.004) & 0.871(0.003) & 0.875(0.003) & 0.881(0.003)\\

5000 &  AB & 0.016(0.405) & 0.018(0.388) & 0.008(0.349) & 0.016(0.351) & 0.022(0.353)\\
     & CP   & 0.966(0.008) & 0.964(0.008) & 0.954(0.009) & 0.960(0.009) & 0.960(0.009)\\
     & WR   & 1.003(0.005) & 0.961(0.005) & 0.863(0.003) & 0.867(0.003) & 0.874(0.003)\\
\bottomrule
\end{tabular}
\end{table}

Focusing on the first element of $\bm{\beta}_0$, Figure \ref{fig:CI_S1} shows the logarithm of the confidence interval (CI) width ratio {(WR)} relative to the classical 
labeled-only
estimator {$\hat{\bm\beta}$} under $\tau=0.25$, $0.5$ and $0.75$. In addition, Table \ref{tab:sppi_synthetic} evaluates the absolute value of the bias (AB), standard error (SE), coverage probability (CP) of 95\% CI {and WR relative to the classical estimator} under $\tau=0.5$. {We also report the Monte Carlo standard error (MCSE) for CP and WR to quantify the simulation uncertainty.}
In terms of CI widths, we have the following conclusions.
(i) When $N$ is fixed, the left panel of Figure \ref{fig:CI_S1} shows that the CI widths of all estimators increase as $\gamma$ increases, since the prediction becomes worse. However, it can be seen that, overall, our proposed GW-SPPI, DW-SPPI and SW-SPPI estimators exhibit behavior consistent with the safety property across different levels of prediction accuracy, with their CI widths generally remaining no larger than those of the classical estimator across the values of $\gamma$, while the PPI and EIF estimators are not safe when $\gamma \geq 0.15$ and their CI widths increase noticeably as $\gamma$ increases, indicating a relatively high sensitivity to the prediction accuracy. These findings can be seen as the main motivation of our proposal to improve the PPI and EIF estimators.
(ii) When $\gamma=0.1$ is fixed, the right panel of Figure 2 shows that the CI widths of the PPI, {EIF} and our three proposed estimators decrease as $N$ increases, since the sample size of the unlabeled data and predictions increases, {while the CI widths of the PPI estimator remain larger than those of the classical estimator.} In addition, it can be seen that the performance of the EIF estimator gradually approximates the PPI estimator since $N/(N+n)\to 1$ as $N\to\infty$. These findings emphasize the necessity of our data-adaptive weighting schemes, i.e., {increasing the sample sizes of the unlabeled data and predictions does not necessarily guarantee efficiency improvements when the weighting scheme is not appropriately chosen.}
(iii)
Under both scenarios with different $N$ and $\gamma$, Figure \ref{fig:CI_S1} shows that the GW-SPPI and DW-SPPI estimators exhibit comparable performance in terms of CI widths, and they are significantly superior to the SW-SPPI estimator. Since the GW-SPPI estimator requires estimation of a $p\times p$ weighting matrix whereas the DW-SPPI estimator only involves $p$ diagonal elements, the DW-SPPI has lower computation complexity. Therefore, the GW-SPPI estimator may be preferred when the efficiency is desired and computational resources are sufficient, whereas the DW-SPPI estimator is a more practical choice when computational cost and numerical stability are also important considerations.
(iv)
The biases of all estimators are very close to zero across the different values of $N$ and $\gamma$. In addition, the CPs of all methods remain close to the nominal level $0.95$. These results  are consistent with the asymptotic normality and the validity of our
	covariance matrix estimators.

Furthermore, the sensitivity analysis of the proposed estimators with respect to bandwidths $h$ is also investigated. Here, some different values of $h$ are considered in a plausible range and the simulation results are reported in Table~\ref{sens_SPPI} in Appendix~\ref{app_B1}. It can be seen that the SEs of the proposed estimators vary little over a wide range of $h$ values. These empirical sensitivity studies suggest that the proposed estimators are not sensitive to the choice of the bandwidths. Thus, {$h=\{(p+\log n)/n\}^{2/5}$} is recommended in practice.

{
\subsubsection{SPPI with true ML predictions}
To further validate the performance of the proposed estimators in realistic prediction settings, we obtain the true ML predictions with heteroskedastic prediction errors and from the misspecified prediction model, respectively.

{\bf (a)  Heteroskedastic prediction errors}:
We consider the same simulation settings 
as in Section 4.1.1, except that 
heteroskedasticity is induced in 
\eqref{sppi1}
by defining the error term $\varepsilon_i=\sqrt{r}z_i+\sqrt{2-r}\sigma(\bm{x}_i)u_i$, where $\sigma(\bm{x}_i)=({1+0.5|x_{i1}|})/{\sqrt{\mathbb{E}(1+0.5|x_{i1}|)^2}}$ is a normalization term to ensure that $\mathbb{E}\{\sigma^2(\bm x_i)\}=1$ such that
the variance of 
$\varepsilon_i$
remains constant
$\operatorname{Var}(\varepsilon_i)=2$ as $r$ varies. 
We fix $n=500$ and consider the following two scenarios:
(i)  $N=3000$ and vary $r\in\{0.2,0.4,0.6,0.8,1.0,1.2\}$;
(ii) $r=1.2$ and vary $N\in\{500,1000,1500,2000,3000,5000\}$.
The parameter $r$ controls the informativeness of the true prediction model, with larger $r$ values corresponding to more informative predictions. 
To obtain the predictions $\tilde{y}_i$, 
we generate another 
independent auxiliary sample $\{(y_i^*, \bm{x}_i^*, z_i^*)\}_{i=1}^{1000}$    from the above data generating process and then fit $\tilde{f}$ by 
an XGBoost model using 1000  training samples to estimate the 
conditional mean function $\mathbb E(y_i|\bm{x}_i,{z}_i)$ via the R package \texttt{xgboost},
thereby obtaining $\tilde{y}_i=\tilde{f}(\bm{x}_i,z_i)$ for $i=1,\ldots, n+N$. Table \ref{tab:sppi_heter} in Appendix \ref{app_B2} shows the ABs, SEs, CPs, WRs, MCSEs of CP and WR. Figure~\ref{fig:SPPI_XGB} shows logarithm of the WRs under the two scenarios  with $\tau=0.75$.

\begin{figure}[h]
 \hspace*{-1em}
    \includegraphics[width=\linewidth]{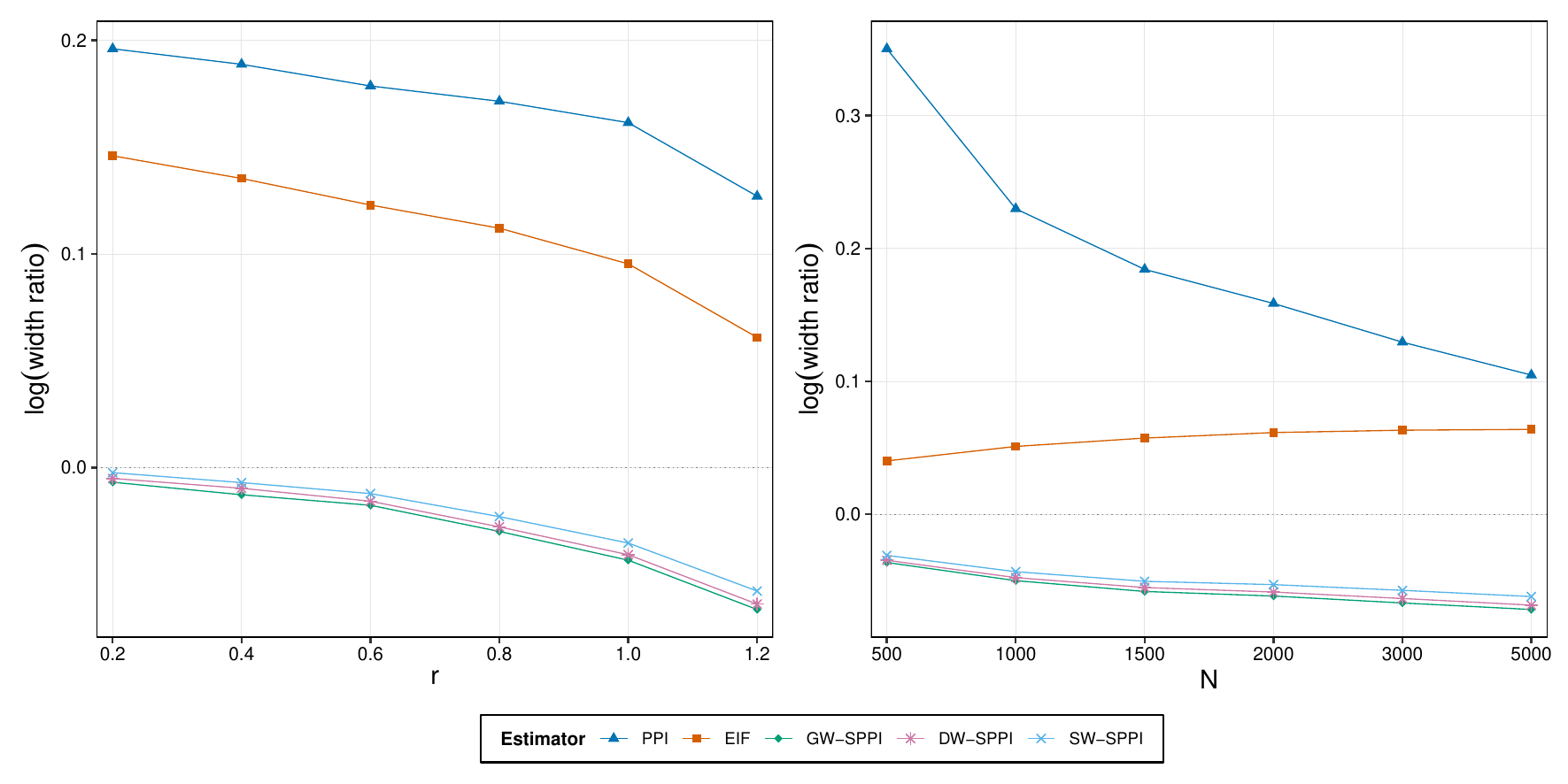}
    \caption{Logarithm of the WRs for SPPI under heteroskedastic prediction errors.}
    \label{fig:SPPI_XGB}
\end{figure}

It can be seen from Figure~\ref{fig:SPPI_XGB} that the proposed SPPI estimators continue to provide stable efficiency gains when the predictions are generated by a nonlinear realistic ML model under heteroskedasticity. (i) As $r$ increases, the XGBoost predictions become more informative, leading to steadily decreasing CI widths for GW-SPPI, DW-SPPI and SW-SPPI. In contrast, the PPI and EIF estimators have wider CIs than the classical estimator. (ii) When $r=1.2$ is fixed, increasing the unlabeled sample size $N$ further reduces the CI widths of the proposed SPPI estimators, showing that they can effectively exploit the
additional prediction information from the unlabeled data. Overall, these results suggest that the proposed adaptive weighting schemes 
maintain safety and efficacy
under some 
highly realistic prediction models.

{\bf (b)  Misspecified prediction model}:
{Under the same simulation settings as in Section 4.1.1 and the above two scenarios (i)–(ii), we generate another 1000 training samples and fit two Lasso prediction models using the R package \texttt{glmnet}: one correctly specified and the other misspecified. The correctly specified model estimates the conditional mean function $\mathbb E(y_i|\bm{x}_i,z_i)$, yielding predictions $\tilde{y}_i=\tilde{f}_c(\bm{x}_i,z_i)$, while the misspecified model estimates $\mathbb E(y_i|\bm{x}_i^2,z_i)$ and yields $\tilde{y}_i=\tilde{f}_m(\bm{x}_i^2,z_i)$, for $i=1,\ldots,n+N$. We then compute the logarithm of the WRs for GW-SPPI, DW-SPPI, and SW-SPPI under the two prediction models, denoted as  ``Correct'' and ``Misspecified'', respectively, and present the results in Figure~\ref{fig:SPPI_misspecified}. The corresponding 
ABs, SEs, CPs, WRs, MCSEs of CP and WR  are reported in Table~\ref{tab:sppi_misspecified} in Appendix~\ref{app_B2}.}

\begin{figure}[h]
\hspace*{-1em}
\includegraphics[width=\linewidth]{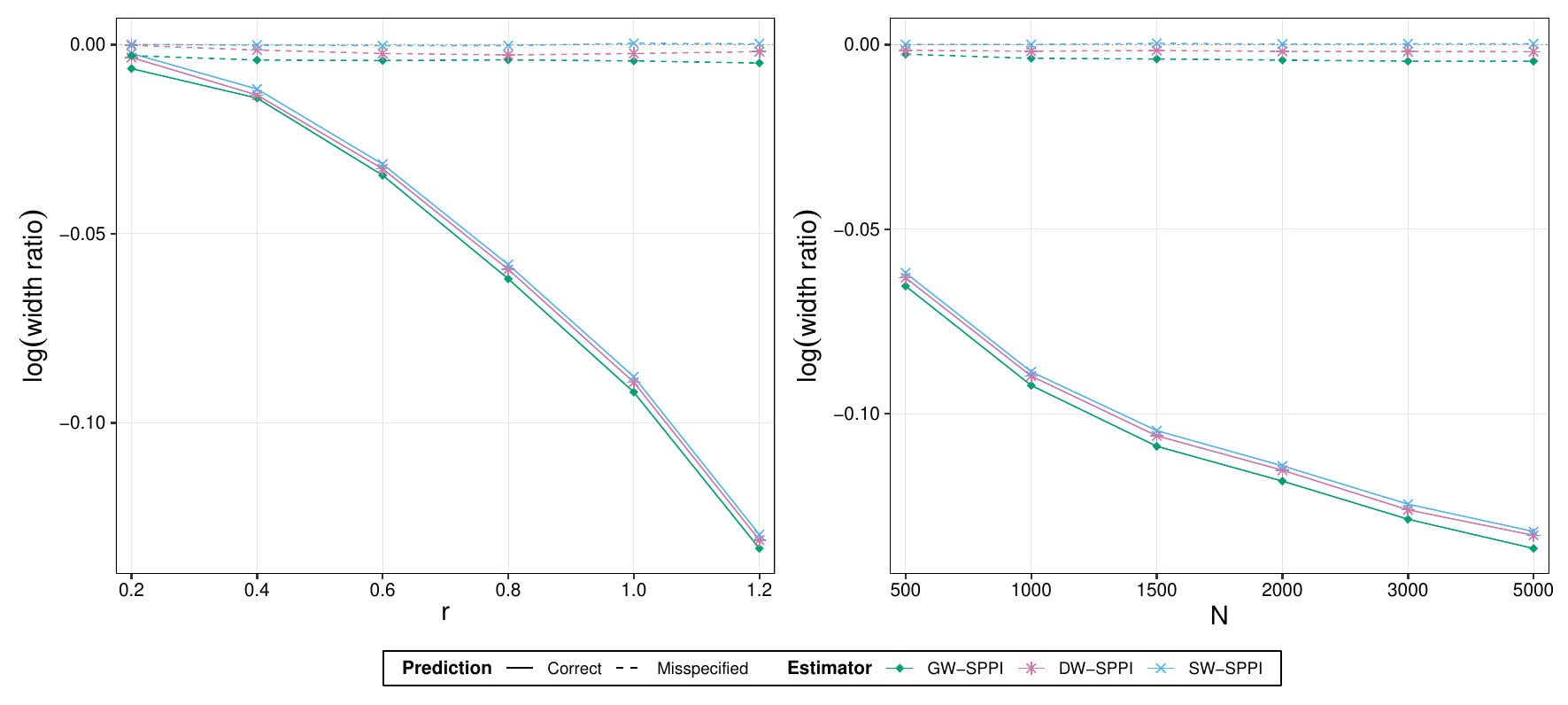}
    \caption{Logarithm of the WRs for the SPPI under correctly specified prediction model (solid lines) and misspecified prediction model (dashed lines). }
    \label{fig:SPPI_misspecified}
\end{figure}

Figure~\ref{fig:SPPI_misspecified} clearly illustrates the adaptive behavior of the proposed SPPI estimators  under both correctly specified and misspecified prediction models. (i) When the prediction model is correctly specified, the CI widths of GW-SPPI, DW-SPPI and SW-SPPI decrease substantially as either the predictive signal $r$ or the unlabeled sample size $N$ increases, indicating that the proposed methods can effectively exploit increasingly informative predictions. In contrast, under the misspecified prediction model, the CI widths remain close to those of the classical estimator as either $r$ or $N$ varies. This indicates that when the prediction model contains limited information relevant to the target parameter, the adaptive weighting mechanism substantially attenuates its contribution, resulting in little efficiency gain but avoiding noticeable efficiency loss. Overall, the proposed weighting schemes can effectively exploit informative predictions while automatically mitigating the adverse impact of poor-quality predictions, without requiring prior knowledge of the accuracy of the external prediction model. These findings provide further empirical support for the safety and adaptivity of the proposed methods.

In conclusion,
when using both synthetic predictions and complex real-world ML
predictions,
the above simulation results suggest that the three proposed optimal SPPI estimators not only have efficient point estimates, but also have substantially accurate CPs. Moreover, the proposed estimators are safe under these 
highly realistic scenarios
and robust  with respect to the bandwidth. 
}

\subsection{Simulation for MPPI}\label{sec4.2}
{
\subsubsection{MPPI with synthetic predictions}
}

To further evaluate the finite-sample performance of our proposed MPPI estimators, we consider the same simulation settings as in Section 4.1, except that $K=2$ predictions are generated as follows:
\begin{equation}\notag
\begin{split}
\tilde{y}_{i1}=(1-\gamma) y_{i} + \gamma  \epsilon_{i1},~
\tilde{y}_{i2}=\gamma y_{i} + (1-\gamma)  \epsilon_{i2},~ i=1,\ldots,n+N,
\end{split}    
\end{equation}
where $\epsilon_{i1}$ and $\epsilon_{i2}$ are i.i.d. from $N(0, 0.5^2)$. 
Since the optimal GW-SPPI estimator performs the best in Section 4.1, we only compare the following methods:
\begin{enumerate}
    \item[(i)] Our proposed GW-MPPI, DW-MPPI and SW-MPPI estimators in Section \ref{sec3} using 
the estimated
optimal weights in the form of
     multiple general matrices, diagonal matrices and scalars, respectively;

    \item[(ii)] Our proposed optimal GW-SPPI estimator based on the predictions $\tilde{y}_{i1}$, denoted as GW-SPPI(1), and the optimal GW-SPPI estimator based on the predictions $\tilde{y}_{i2}$, denoted as GW-SPPI(2).

\end{enumerate}

\begin{figure}[h]
 \hspace*{-1em}
\includegraphics[width=\linewidth]{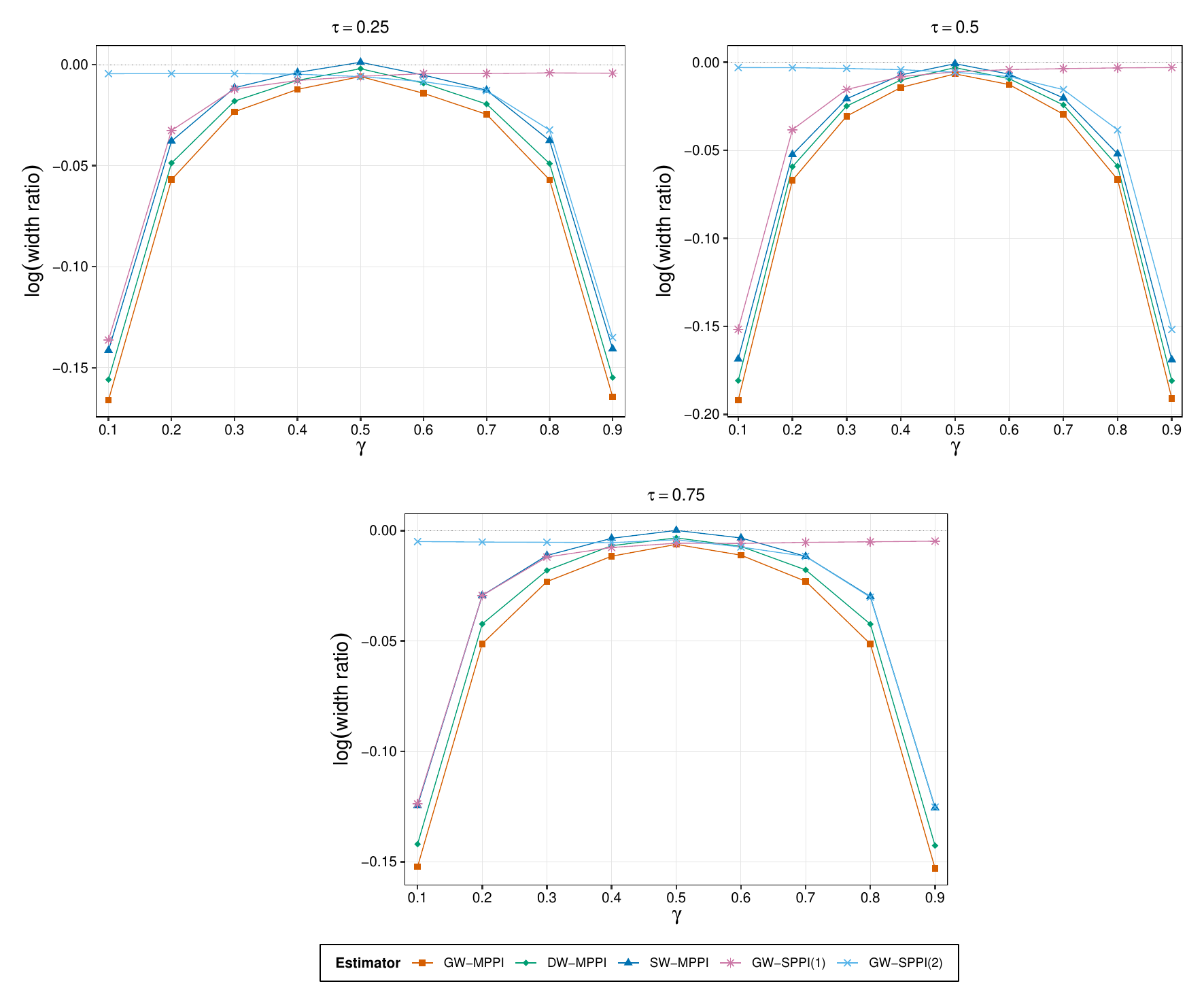} 
    \caption{Logarithm of the WRs for MPPI with synthetic predictions.}
    \label{fig:CI_S2}
\end{figure}

\begin{table}[h]
\centering
\renewcommand{\arraystretch}{1}
\caption{ABs ($\times 10$) and SEs ($\times 10$ in parentheses), CPs and WRs with MCSEs (in parentheses) for MPPI with synthetic predictions ($\tau=0.5$).}
\label{tab:mppi_synthetic}
\setlength{\tabcolsep}{2.8pt}
\begin{tabular}{ccccccc}
\toprule
\multirow{2}{*}{$\gamma$} & \multirow{2}{*}{Metric}
& \multicolumn{3}{c}{MPPI}
& \multicolumn{2}{c}{GW-SPPI}\\
\cmidrule(lr){3-5}\cmidrule(lr){6-7}
& & GW & DW & SW & SPPI(1) & SPPI(2)\\
\midrule
0.1 &  AB & 0.012(0.335) & 0.020(0.339) & 0.025(0.343) & 0.008(0.349) & 0.033(0.405)\\
 & CP & 0.970(0.008) & 0.970(0.008) & 0.972(0.008) & 0.966(0.008) & 0.954(0.009)\\
 & WR & 0.829(0.003) & 0.838(0.003) & 0.849(0.003) & 0.863(0.003) & 0.997(0.001)\\
0.2 &  AB & 0.015(0.380) & 0.026(0.383) & 0.029(0.385) & 0.006(0.391) & 0.031(0.405)\\
 & CP & 0.962(0.009) & 0.964(0.008) & 0.962(0.009) & 0.950(0.010) & 0.950(0.010)\\
 & WR & 0.937(0.002) & 0.944(0.002) & 0.950(0.002) & 0.964(0.002) & 0.997(0.001)\\
0.3 &  AB & 0.013(0.394) & 0.027(0.396) & 0.028(0.398) & 0.013(0.400) & 0.029(0.405)\\
 & CP & 0.958(0.009) & 0.964(0.008) & 0.960(0.009) & 0.954(0.009) & 0.948(0.010)\\
 & WR & 0.971(0.002) & 0.976(0.001) & 0.980(0.001) & 0.985(0.001) & 0.997(0.001)\\
0.4 &  AB & 0.008(0.400) & 0.025(0.402) & 0.025(0.403) & 0.018(0.403) & 0.027(0.404)\\
 & CP & 0.954(0.009) & 0.954(0.009) & 0.956(0.009) & 0.952(0.010) & 0.952(0.010)\\
 & WR & 0.986(0.001) & 0.990(0.001) & 0.993(0.001) & 0.992(0.001) & 0.996(0.001)\\
0.5 &  AB & 0.027(0.403) & 0.023(0.405) & 0.025(0.406) & 0.023(0.404) & 0.023(0.404)\\
 & CP & 0.954(0.009) & 0.954(0.009) & 0.954(0.009) & 0.952(0.010) & 0.954(0.009)\\
 & WR & 0.994(0.001) & 0.997(0.001) & 0.999(0.001) & 0.995(0.001) & 0.995(0.001)\\
0.6 &  AB & 0.006(0.401) & 0.024(0.402) & 0.025(0.403) & 0.027(0.404) & 0.019(0.403)\\
 & CP & 0.960(0.009) & 0.956(0.009) & 0.954(0.009) & 0.952(0.010) & 0.954(0.009)\\
 & WR & 0.988(0.001) & 0.991(0.001) & 0.994(0.001) & 0.996(0.001) & 0.992(0.001)\\
0.7 &  AB & 0.013(0.394) & 0.027(0.396) & 0.028(0.398) & 0.029(0.404) & 0.013(0.400)\\
 & CP & 0.958(0.009) & 0.958(0.009) & 0.958(0.009) & 0.950(0.010) & 0.954(0.009)\\
 & WR & 0.972(0.002) & 0.977(0.001) & 0.981(0.001) & 0.996(0.001) & 0.985(0.001)\\
0.8 &  AB & 0.014(0.380) & 0.026(0.383) & 0.028(0.385) & 0.031(0.405) & 0.005(0.391)\\
 & CP & 0.964(0.008) & 0.964(0.008) & 0.966(0.008) & 0.952(0.010) & 0.956(0.009)\\
 & WR & 0.937(0.002) & 0.944(0.002) & 0.951(0.002) & 0.997(0.000) & 0.963(0.002)\\
0.9 &  AB & 0.013(0.335) & 0.022(0.339) & 0.026(0.343) & 0.032(0.405) & 0.008(0.349)\\
 & CP & 0.970(0.008) & 0.972(0.008) & 0.970(0.008) & 0.952(0.010) & 0.970(0.008)\\
 & WR & 0.830(0.003) & 0.838(0.003) & 0.848(0.003) & 0.997(0.000) & 0.862(0.003)\\
\bottomrule
\end{tabular}
\end{table}

We fix $n=500$, $N=1000$ and vary $\gamma \in \{ 0.1,0.2, \dots, 0.9\}$. Table \ref{tab:mppi_synthetic} and Figure \ref{fig:CI_S2} summarize the detailed results with respect to the first element of $\bm{\beta}_0$.
(1)
For any given $\gamma$, the CI widths of the five proposed estimators are no larger than those of the classical labeled-only  estimator, which is consistent with the asymptotic safety property. Figure \ref{fig:CI_S2} further shows that all compared methods produce narrower CI widths than those of the classical estimator, while the proposed MPPI estimators exhibit more stable performance across the different values of $\gamma$. 
(2)
However, the CI {widths} of the MPPI and SPPI have different patterns as $\gamma$ increases from 0.1 to 0.9. It should be pointed out that as $\gamma$ increases, the quality of the prediction $\tilde{y}_{i1}$ becomes less accurate relative to the ground truth, while the prediction $\tilde{y}_{i2}$ improves in approximating the ground truth. Therefore, the CI widths of the GW-SPPI(1) increase as $\gamma$ increases, whereas the widths of the GW-SPPI(2) decrease as $\gamma$ increases. For our proposed three MPPI estimators, their CI widths increase as $\gamma$ increases from 0.1 to 0.5 and then decrease as $\gamma$ increases from 0.5 to 0.9. This pattern occurs because our proposed MPPI estimators can adaptively prioritize and utilize information from the two kinds of predictions $\tilde{y}_{i1}$ and  $\tilde{y}_{i2}$ that yield better estimation performance. For example, when $\gamma$ is {large}, i.e., the prediction $\tilde{y}_{i2}$ is more accurate than the other prediction $\tilde{y}_{i1}$, the GW-MPPI estimator not only adaptively puts more weights on $\tilde{y}_{i2}$, but also combines the strengths and information of both $\tilde{y}_{i1}$ and $\tilde{y}_{i2}$ together, resulting in more stable and better performance than the GW-SPPI estimator only using the prediction $\tilde{y}_{i2}$. When $\gamma$ is {small}, i.e., the prediction $\tilde{y}_{i1}$ is more accurate than the other prediction $\tilde{y}_{i2}$, the GW-MPPI estimator also performs better than the GW-SPPI estimator only using the prediction $\tilde{y}_{i1}$. However, when $\gamma=0.5$, neither prediction $\tilde{y}_{i1}$ nor $\tilde{y}_{i2}$ is accurate, and the resulting GW-MPPI estimator has the largest CI width.
(3)
Compared with the GW-SPPI(1) and  GW-SPPI(2) estimators, it can be seen that the DW-MPPI and SW-MPPI estimators based on the diagonal-weighting and scalar-weighting schemes still have shorter CI widths when $\gamma$ is far from  0.5 by using two prediction models, while they have slightly larger CI widths when $\gamma=0.5$ since the two kinds of predictions are not accurate and their weighting schemes are sub-optimal. Among the three MPPI estimators, the GW-MPPI and DW-MPPI estimators achieve comparable performance, and both outperform the SW-MPPI estimator. However, the GW-MPPI requires constructing a large $Kp\times p$ full matrix, whereas the DW-MPPI only involves computing $Kp$ diagonal entries. Therefore, the DW-MPPI is generally more attractive in practice when computational cost and numerical stability are important, while the GW-MPPI may still be preferred when the highest possible efficiency is desired.
(4) The biases of all methods are close to zero. In addition, the CPs of all methods remain close to the nominal 95\% level, which supports the validity of the corresponding inference procedures. In addition, the sensitivity analysis of the MPPI estimators with respect to bandwidths $h$ is also reported in Table \ref{sens_MPPI} in Appendix \ref{app_B1}, which also indicates that the SEs are insensitive to $h$.
This simulation indicates that our proposed MPPI estimators can adaptively combine information from different prediction models and maintain superior overall efficiency under heterogeneous prediction quality.

{
\subsubsection{MPPI with true ML predictions}
Similar to Section 4.1.2,
we further investigate the performance of the proposed MPPI estimators with multiple true ML predictions with  heteroskedastic prediction errors
and highly correlated relationship.

{\bf (a)  Heteroskedastic prediction errors}:
Similar to Section 4.1.2,
heteroskedasticity is induced by 
$\varepsilon_i=\sqrt{r_1}z_{i1}+\sqrt{r_2}z_{i2}+\sqrt{2-r_1-r_2}\,\sigma(\bm{x}_i)u_i$, where $z_{i1}$, $z_{i2}$ and $u_i$ are i.i.d. from
$N(0,1)$.
Fix $r_1=0.2$ and the following 
two scenarios are considered:
(i) fix $n=500$ and $N=3000$, and vary $r_2\in\{0.2,0.4,0.6,0.8,1.0,1.2\}$;
(ii) fix $n=500$ and $r_2=1.2$, and vary $N\in\{500,1000,1500,2000,3000,5000\}$.
We generate another 1000 training samples
$\{(y_i^*, \bm{x}_i^*, z_{i1}^*, z_{i2}^*)\}_{i=1}^{1000}$ 
and
then fit two different prediction models $\tilde{f}_1$ and $\tilde{f}_2$ by XGBoost to estimate the 
conditional mean functions $\mathbb E(y_i|\bm{x}_i,{z}_{i1})$
and $\mathbb E(y_i|\bm{x}_i,{z}_{i1},{z}_{i2})$ via the R package \texttt{xgboost}, respectively;
 thereby, we obtain two different predictions $\tilde{y}_i^{(1)}=\tilde{f}_1(\bm{x}_i, z_{1i})$ and $\tilde{y}_i^{(2)}=\tilde{f}_2(\bm{x}_i,z_{i1}, z_{i2})$
for $i=1,\ldots,n+N$. 
The former provides a relatively weak prediction source, whereas the latter
becomes more informative as $r_2$ increases by 
additionally incorporating $z_2$.
Figure~\ref{fig:MPPI_heter_weak} 
 compares the following five methods:
GW-MPPI, DW-MPPI and SW-MPPI estimators using two kinds of predictions, 
GW-SPPI using $\tilde{y}_i^{(1)}$, denoted as GW-SPPI(Weak), and 
GW-SPPI using $\tilde{y}_i^{(2)}$,
denoted as GW-SPPI(Strong), respectively. Table \ref{tab:mppi_heter_results} in Appendix \ref{app_B2} reports the detailed results.

\begin{figure}[h]
 \hspace*{-1em}    \includegraphics[width=\linewidth]{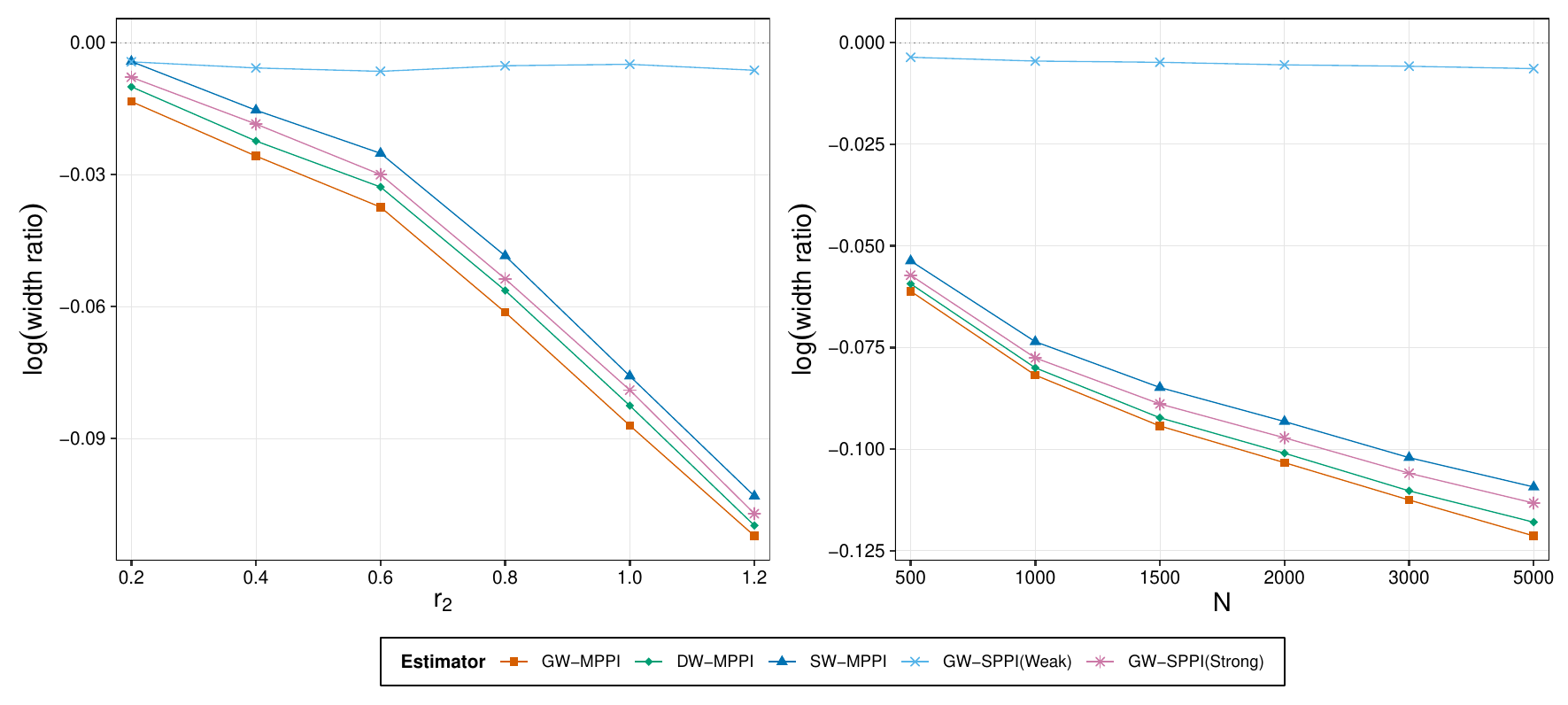}
    \caption{Logarithm of the WRs for MPPI under heteroskedastic prediction errors with weak and strong prediction sources.}
    \label{fig:MPPI_heter_weak}
\end{figure}

Figure~\ref{fig:MPPI_heter_weak} 
shows that the proposed MPPI estimators adapt well to prediction sources with heteroskedasticity. 
(i) 
Since $r_1=0.2$ is fixed, the ML predictions $\tilde{y}_i^{(1)}$ remain relatively weak as $r_2$ varies. Consequently, the CI width of GW-SPPI(Weak) stays close to that of the classical estimator and changes only slightly with $r_2$. In contrast, as $r_2$ increases, the ML predictions $\tilde{y}_i^{(2)}$ become increasingly informative, and the CI width of GW-SPPI(Strong) decreases accordingly. The proposed GW-MPPI, DW-MPPI and SW-MPPI estimators exhibit the same decreasing trends.
(ii)
More importantly, the MPPI estimators are generally slightly more efficient than GW-SPPI(Strong), showing that they can adaptively exploit the informative prediction source while still extracting useful complementary information from the weaker one. This pattern is also evident when the prediction quality is fixed and the unlabeled sample size $N$ increases.  (iii) The CI widths of all three MPPI estimators decrease steadily with $N$, but GW-SPPI(Weak) remains close to the classical estimator even for large $N$. This provides empirical evidence for the adaptivity of the proposed multiple-prediction aggregation scheme.

{\bf (b)  Highly correlated predictions}:
Under the same simulation settings in Section
4.1.1, we generate another 1000 training samples and then fit two different prediction models $\tilde{f}_1$ and $\tilde{f}_2$ by two different ML methods, i.e., using  XGBoost model to estimate the 
conditional mean functions $\mathbb E(y_i|\bm{x}_i, z_{i})$ via the R package \texttt{xgboost} and RF model to estimate $\mathbb E(y_i|\bm{x}_i^2, z_{i})$ via the R package \texttt{randomForest}, respectively; thereby, we obtain two different predictions $\tilde{y}_i^{(1)}=\tilde{f}_1(\bm{x}_i, z_{i})$ and $\tilde{y}_i^{(2)}=\tilde{f}_2( \bm{x}_i^2, z_{i})$
for $i=1,\ldots,n+N$.  Since both prediction models share the common covariate $z$, the resulting predictions are strongly correlated. Meanwhile, the RF model uses the misspecified predictors $\bm{x}^2$. Figure~\ref{fig:MPPI_misspecified} also compares the following five methods: GW-MPPI, DW-MPPI and SW-MPPI estimators using two kinds of predictions, GW-SPPI using $\tilde{y}_i^{(1)}$, denoted as GW-SPPI(XGB), and GW-SPPI using $\tilde{y}_i^{(2)}$, denoted as GW-SPPI(RF), respectively,
under two simulation scenarios (varying $r$ with $N=3000$ and varying $N$ with $r=1.2$).
Table \ref{tab:mppi_highly_correlated} in Appendix \ref{app_B2} presents the detailed results.

\begin{figure}[h]
\hspace*{-1em}\includegraphics[width=\linewidth]{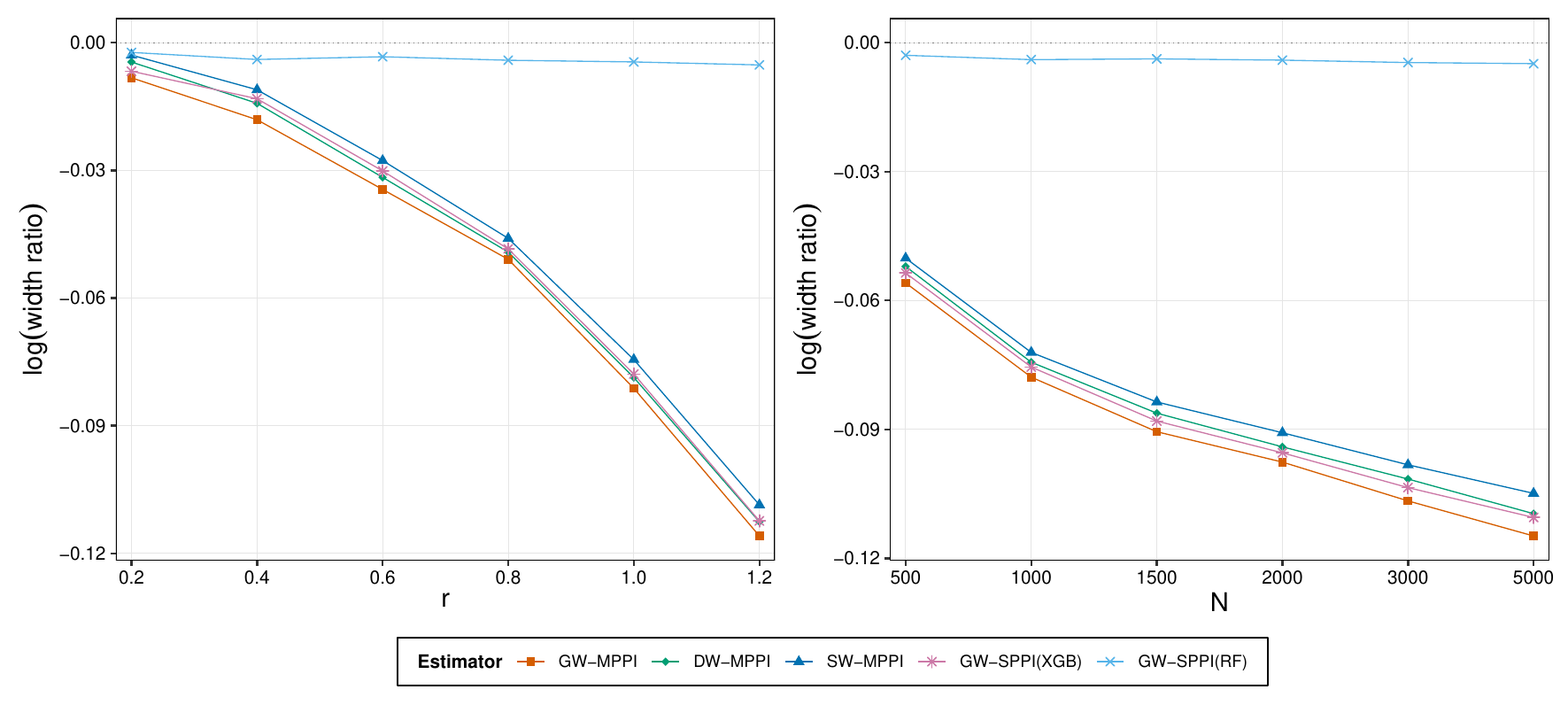}
    \caption{Logarithm of the WRs for MPPI under highly correlated predictions.}
    \label{fig:MPPI_misspecified}
\end{figure}

Figure~\ref{fig:MPPI_misspecified} shows that: (i) the proposed MPPI estimators remain effective in the presence of correlated and misspecified prediction sources;
GW-SPPI(RF) stays close to the classical estimator, reflecting the limited information provided by the misspecified prediction, whereas GW-SPPI(XGB) becomes increasingly efficient as $r$ or $N$ increases. 
(ii) 
The GW-MPPI estimator performs better than GW-SPPI(XGB), suggesting that the adaptive weighting schemes can retain the useful information from the more informative prediction without being substantially affected by the misspecified source.

\subsection{Finite-sample stability of the weighting matrix}\label{sec4.3}

In this subsection, 
we further investigate the finite-sample stability of the proposed MPPI estimators 
under two challenging settings, where the estimation of the general weighting matrix may become unstable. 
To characterize the finite-sample behavior beyond the asymptotic safety guarantee, we consider several evaluation criteria, including AB, SE, CP, WR and underperformance frequency (UF), defined as the proportion of Monte Carlo repetitions in which the proposed estimator produces a wider CI than the classical estimator. In addition, to assess the stability of the estimated general weighting matrix, we report the median of the Frobenius norm
{$\operatorname{Med}\|\hat{\bar\W}\|_F$} across 500 Monte Carlo repetitions along with the corresponding standard deviation (SD) in parentheses.

{\bf (a)  Strong dependence among predictions}:
Under the model \eqref{sppi1}, to investigate the effect of strong dependence among different predictions,
we generate 
$\varepsilon_i=\sqrt{r}z_{i0}+\sqrt{s}z_{i1}+\sqrt{s}z_{i2}+\sqrt{2-r-2s}u_i$, where $z_{i0},z_{i1},z_{i2},u_i$ are i.i.d. from $N(0,1)$, 
$r=0.8c$ and  $s=0.8(1-c)$, 
set 
$p=5$,  $\bm{\beta}_0=(1,\ldots,1)^\top$,  $n=200$, $N=2000$ and $\tau=0.75$.
For each $c$,
we generate an independent auxiliary sample of size 1000  and fit $K = 2$ prediction models 
$\tilde{f}_1$ and 
$\tilde{f}_2$
using XGBoost to 
estimate 
$\mathbb E(y_i|\bm{x}_i, z_{0i}, z_{1i})$ and 
$\mathbb E(y_i|\bm{x}_i, z_{0i}, z_{2i})$,
respectively;
thereby, we obtain two different kinds of predictions $\tilde{y}_i^{(1)}=\tilde{f}_1(\bm{x}_i, z_{0i}, z_{1i})$ and $\tilde{y}_i^{(2)}=\tilde{f}_2(\bm{x}_i, z_{0i}, z_{2i})$
for $i=1,\ldots,n+N$. 
It can be seen that
the correlation 
of $\tilde{y}_i^{(1)}$
and $\tilde{y}_i^{(2)}$
is controlled by $c$. 
 By varying $c\in\{0.5,0.7,0.9\}$,  the dependence between the two prediction sources increases, while their predictive strength remains unchanged.
To quantify the degree of ill-conditioning caused by highly correlated prediction sources, the median condition numbers of $\hat{\bar{\bm V}}_2$ are reported as 
52.469, 82.311 and 135.211 for $c=0.5$, $0.7$ and $0.9$, respectively, indicating that the estimators of covariance matrices become increasingly ill-conditioned as the dependence among prediction sources strengthens and the RGW-MPPI estimator is needed.

\begin{table}[ht]
\centering
\caption{
Finite-sample stability 
results of
$\operatorname{Med}\|\hat{\bar\W}\|_F$ with
SDs (in parentheses), ABs,  SEs,  CPs, WRs and UFs for MPPI estimators under strong dependence among prediction sources.}
\label{tab:strong_dependence}
\begin{tabular}{cccccccc}
\toprule
$c$ & Method 
& $\operatorname{Med}\|\hat{\bar\W}\|_F$ (SD) &  AB & SE & CP & WR & UF\\
\midrule
\multirow{4}{*}{0.5}
& GW-MPPI  & 2.833 (0.237) & 0.012 & 0.149 & 0.962 & 0.992 & 0.434\\
& DW-MPPI  & 0.965 (0.199) & 0.009 & 0.148 & 0.970 & 0.985 & 0.346\\
& SW-MPPI  & 0.728 (0.251) & 0.007 & 0.148 & 0.978 & 0.981 & 0.348\\
& RGW-MPPI & 2.320 (0.172) & 0.011 & 0.145 & 0.966 & 0.967 & 0.338\\
\midrule
\multirow{4}{*}{0.7}
& GW-MPPI  & 3.033 (0.272) & 0.012 & 0.147 & 0.962 & 0.982 & 0.408\\
& DW-MPPI  & 1.006 (0.222) & 0.010 & 0.148 & 0.976 & 0.983 & 0.332\\
& SW-MPPI  & 0.724 (0.273) & 0.009 & 0.148 & 0.974 & 0.983 & 0.330\\
& RGW-MPPI & 2.356 (0.184) & 0.011 & 0.144 & 0.966 & 0.956 & 0.302\\
\midrule
\multirow{4}{*}{0.9}
& GW-MPPI  & 3.254 (0.317) & 0.013 & 0.149 & 0.948 & 0.990 & 0.436\\
& DW-MPPI  & 1.074 (0.250) & 0.012 & 0.149 & 0.974 & 0.986 & 0.374\\
& SW-MPPI  & 0.782 (0.308) & 0.011 & 0.149 & 0.972 & 0.984 & 0.362\\
& RGW-MPPI & 2.388 (0.209) & 0.013 & 0.145 & 0.948 & 0.961 & 0.300\\
\bottomrule
\end{tabular}
\end{table}

Table \ref{tab:strong_dependence} shows the results of GW-MPPI, DW-MPPI, SW-MPPI and RGW-MPPI estimators. According to Remark 2, to stabilize ill-conditioned covariance matrix estimation by shrinking the sample
covariance matrix toward a well-conditioned target matrix,
we adopt the scale-adaptive specification $\lambda=0.05{\operatorname{tr}(\hat{\bar\V}_{2})}/{Kp}$, providing a scale normalization based on the average diagonal magnitude of $\hat{\bar\V}_{2}$ \citep{ledoit2004well,warton2008penalized}.
The results in Table \ref{tab:strong_dependence} demonstrate the impact of highly correlated prediction sources on the finite-sample behavior of MPPI estimators. As the dependence parameter $c$ increases, the estimated optimal  general-weighting matrix exhibits larger magnitude and variability. These results suggest that the GW-MPPI estimator becomes more sensitive to the estimation of the covariance structure when prediction sources are highly correlated. Despite the increasing numerical instability, the impact on the inference performance is relatively mild in this setting. For GW-MPPI, the WRs remain below one across all dependence levels, indicating that it still maintains efficiency gains over the classical estimator. However, as the dependence among prediction sources increases, the efficiency gains become limited and the finite-sample performance becomes more sensitive to the estimation of the weighting matrix. This phenomenon is more pronounced for GW-MPPI, since estimating a fully general-weighting matrix involves a larger number of unknown parameters. In contrast, DW-MPPI and SW-MPPI impose additional structural restrictions on the weighting matrix and therefore require fewer parameters to estimate, leading to more stable finite-sample behavior under highly correlated prediction sources. In addition, it can be observed that RGW-MPPI consistently achieves smaller WRs and lower UFs across all dependence levels. These results suggest that regularization provides an effective way to retain the flexibility of general-weighting while improving finite-sample stability.

{{\bf (b) Increasing dimension of $\bar{\W}^{*}$}}:
Under the model \eqref{sppi1},
we generate $\bm{x}_i\sim N(\bm{0},\bm{I}_p)$, 
$\varepsilon_i=z_i+u_i$, where $z_i$ and $u_i$ are i.i.d. from
$N(0,1)$,
$\bm{\beta}_0=(1,\ldots,1)^\top$, 
set $n=200$, $N=2000$, $\tau=0.75$ and consider $p\in\{5,10,15,20,40,50\}$.
For each $p$, to obtain the predictions $\tilde{y}_i$, we generate an independent auxiliary sample of size 1000 from the same data-generating process and fit $K=5$ prediction models $\tilde{f}_k$ to estimate the conditional mean function $\mathbb E(y_i|\bm{x}_i,z_i)$ using 
XGBoost, RF, GBM, LightGBM and NN models  for $k=1,\ldots, 5$,
respectively;
thereby obtaining five different prediction sources $\tilde{y}_i^{(k)}=\tilde{f}_k(\bm{x}_i,z_i)$ for $i=1,\ldots,n+N$ and
$k=1,\ldots,5$,
and then compute 
GW-MPPI, DW-MPPI and SW-MPPI, RGW-MPPI and  SGW-MPPI estimators, where 
$\hat{\bar\W}_s^{*}$ of the SGW-MPPI estimator is obtained by R package \texttt{glmnet}.

\begin{table}[!t]
\centering
\caption{ Finite-sample stability  results of $\operatorname{Med}\|\hat{\bar\W}\|_F$ with SDs (in parentheses), ABs,  SEs,  CPs, WRs and UFs for MPPI estimators with increasing dimensions of the general weighting matrix.}
\label{tab:dimension_stability}
\begin{tabular}{crcrcccc}
\toprule
$p$ & Method & $\operatorname{Med}\|\hat{\bar\W}\|_F$ (SD)
&  AB & SE & CP & WR & UF\\\midrule

\multirow{5}{*}{5}& GW-MPPI & 2.364 (0.321) & 0.002 & 0.126 & 0.956 & 0.918 & 0.204 \\
& DW-MPPI& 1.465 (0.274) & 0.002 & 0.125 & 0.966 & 0.908 & 0.142 \\
& SW-MPPI & 1.144 (0.357) & 0.002 & 0.125 & 0.960 & 0.911 & 0.158 \\
& RGW-MPPI & 1.484 (0.170) & 0.001 & 0.123 & 0.950 & 0.888 & 0.136 \\
& SGW-MPPI & 0.819 (0.341) & 0.001 & 0.124 & 0.952 & 0.902 & 0.124 \\ \midrule

\multirow{5}{*}{10}& GW-MPPI & 3.393 (0.289) & 0.002 & 0.136 & 0.960 & 0.939 & 0.264 \\
& DW-MPPI & 1.662 (0.270) & 0.001 & 0.133 & 0.972 & 0.911 & 0.160 \\
& SW-MPPI & 1.405 (0.315) & 0.002 & 0.133 & 0.980 & 0.911 & 0.178 \\
& RGW-MPPI & 2.344 (0.175) & 0.001 & 0.130 & 0.958 & 0.894 & 0.154 \\
& SGW-MPPI & 0.983 (0.243) & 0.001 & 0.132 & 0.974 & 0.910 & 0.152 \\ \midrule

\multirow{5}{*}{15} & GW-MPPI & 4.104 (0.349) & 0.009 & 0.143 & 0.962 & 0.964 & 0.366 \\
& DW-MPPI & 1.958 (0.259) & 0.008 & 0.137 & 0.984 & 0.918 & 0.162 \\
& SW-MPPI & 1.725 (0.309) & 0.009 & 0.137 & 0.980 & 0.918 & 0.162 \\
& RGW-MPPI & 2.884 (0.194) & 0.009 & 0.133 & 0.964 & 0.899 & 0.196 \\
& SGW-MPPI & 1.134 (0.260) & 0.010 & 0.137 & 0.974 & 0.916 & 0.138 \\ \midrule

\multirow{5}{*}{20} & GW-MPPI & 4.678 (0.397) & 0.004 & 0.150 & 0.976 & 1.005 & 0.478 \\
& DW-MPPI & 2.152 (0.274) & 0.000 & 0.139 & 0.984 & 0.929 & 0.214 \\
& SW-MPPI & 1.963 (0.320) & 0.001 & 0.138 & 0.992 & 0.924 & 0.188 \\
& RGW-MPPI & 3.290 (0.212) & 0.003 & 0.137 & 0.958 & 0.920 & 0.240 \\
& SGW-MPPI & 1.191 (0.296) & 0.001 & 0.139 & 0.986 & 0.929 & 0.184
\\

\midrule \multirow{5}{*}{40} & GW-MPPI & 6.392 (0.415) & 0.022 & 0.202 & 0.974 & 1.283 & 0.844 \\
& DW-MPPI & 2.981 (0.404) & 0.003 & 0.154 & 0.996 & 0.973 & 0.340 \\
& SW-MPPI & 2.647 (0.417) & 0.001 & 0.150 & 0.998 & 0.950 & 0.284 \\
& RGW-MPPI & 4.292 (0.246) & 0.012 & 0.173 & 0.966 & 1.100 & 0.636 \\
& SGW-MPPI & 1.268 (0.372) & 0.003 & 0.153 & 0.992 & 0.963 & 0.296 \\ \midrule

\multirow{5}{*}{50} & GW-MPPI & 8.054 (0.494) & 0.005 & 0.292 & 0.980 & 1.813 & 0.980 \\
& DW-MPPI & 3.277 (0.500) & 0.003 & 0.162 & 0.990 & 0.989 & 0.438 \\
& SW-MPPI & 2.823 (0.481) & 0.001 & 0.158 & 0.992 & 0.964 & 0.340 \\
& RGW-MPPI & 4.723 (0.235) & 0.003 & 0.220 & 0.960 & 1.365 & 0.836 \\
& SGW-MPPI & 1.238 (0.392) & 0.002 & 0.160 & 0.976 & 0.977 & 0.376 \\
\bottomrule
\end{tabular}
\end{table}

The results in Table \ref{tab:dimension_stability} reveal that the finite-sample behavior of the GW-MPPI estimator deteriorates as the dimension of the weighting matrix increases. When $p$ is small, GW-MPPI achieves substantial efficiency gains over the classical estimator, with the WR remaining below one.  However, as $p$ increases, the estimation uncertainty of the general-weighting matrix becomes more pronounced. For example, when $p$ increases from 20 to 40, the WR of GW-MPPI increases from 1.005 to 1.283, and the UF increases from 0.478 to 0.844. This deterioration becomes more severe as the dimension $p$ further increases. Compared with GW-MPPI, DW-MPPI and SW-MPPI are more stable because they impose structural restrictions on the weighting matrix and therefore require estimating fewer parameters. Nevertheless, the finite-sample advantages of DW-MPPI and SW-MPPI can also deteriorate as the dimension increases. Interestingly, although DW-MPPI is expected to be more efficient than SW-MPPI due to its greater flexibility, this advantage becomes less apparent in moderate dimensions. This is because the additional parameters estimated by DW-MPPI introduce extra uncertainty in finite samples. More generally, since the number of parameters estimated by the GW-MPPI, DW-MPPI and SW-MPPI decreases sequentially, the impact of finite-sample estimation error becomes progressively smaller under stronger structural constraints.
On the other hand,
these results further demonstrate the importance of regularization in finite samples. Compared with the unregularized GW-MPPI estimator, RGW-MPPI mitigates the deterioration caused by estimating a high-dimensional weighting matrix and provides more stable finite-sample performance. However, when the dimension of the weighting matrix becomes large, ridge regularization alone cannot fully recover the efficiency gains of the GW-MPPI estimator. For example, when $p=50$, RGW-MPPI still yields WR and UF results of 1.365 and 0.836, while SGW-MPPI can provide a more effective solution in high-dimensional settings by imposing additional sparsity on the weighting matrix estimation. 
The  
sparsity-regularization reduces the complexity of the weighting matrix and substantially improves finite-sample stability. Even when $p=50$ ($Kp=250>n$), SGW-MPPI achieves WR and UF results of 0.977 and 0.376, indicating that it maintains efficiency gains over the classical estimator in most finite-sample settings. These results suggest that appropriate regularization is crucial for applying the GW-MPPI estimator when the dimension of the weighting matrix is large relative to the labeled sample size.

}

\section{Real data}\label{sec5}
Air pollution has significant adverse effects on the environment, contributes to climate change, poses serious risks to human health, and imposes substantial economic costs. 
 We apply our proposed methods to the Beijing Multi-Site Air Quality dataset \citep{beijing}} from \url{https://archive.ics.uci.edu/dataset/501/beijing+multi+site+air+quality+data}.
{In particular, high-pollution and haze episodes have received considerable attention because exposure to elevated PM2.5 concentrations is associated with adverse health outcomes, including respiratory and cardiovascular morbidity and premature mortality \citep{atkinson2014,gao2017}. Moreover, previous studies have shown that the effects of meteorological and environmental factors on PM2.5 may vary substantially across different parts of its conditional distribution, suggesting that analyses focused only on the mean or median of PM2.5 may overlook important features of high-pollution conditions \citep{porter2015,russell2017}. Motivated by these considerations, 
we consider the QR model with $y=\log(\mathrm{PM2.5})$, $\bm{x}=(\mathrm{NO}_2,\mathrm{DEWP})^\top$ and 
focus on the conditional quantiles $\tau=0.5$, 0.7 and 0.9, representing typical, elevated and upper-tail pollution levels, respectively,}
 where DEWP denotes dew point temperature.

We illustrate the proposed SPPI and MPPI methods using 2130 observations collected from the monitoring stations. {Specifically, an auxiliary training sample consisting of 874 observations collected from March 2013 to May 2014 is used exclusively to fit $K=2$ prediction models, i.e., support vector regression (SVR) and RF.} The $n=250$ observations {collected from June 2014 to September 2014} with their responses obtained are treated as the labeled dataset and $N=1006$  observations {collected from October 2014 to January 2016} are retained as the unlabeled set with their responses unvisited.
{To assess the predictive performance of the two prediction models, we calculate the prediction root mean squared errors of the SVR and RF methods based on the labeled dataset, respectively, resulting in the values 0.554 and 0.764.
Therefore, the SVR yields a smaller prediction error than RF on the labeled sample. In addition, the Pearson correlation between the prediction errors is 0.576, indicating a moderate dependence between the two prediction sources.}

\begin{table}[h]
\centering
\caption{EST and SE ($\times 10$) for Beijing air quality dataset.}
\label{tab:app}
\renewcommand{\arraystretch}{1.05}
\begin{tabular}{cclcclcclcc}
\toprule
\multirow{2}{*}{Method} &  &  & 
\multicolumn{2}{c}{$\tau=0.5$} &  & 
\multicolumn{2}{c}{$\tau=0.7$} &  & 
\multicolumn{2}{c}{$\tau=0.9$} \\ 
\cline{4-5} \cline{7-8} \cline{10-11} 
 &  &  & $\text{NO}_2$ & $\text{DEWP}$ 
 &  & $\text{NO}_2$ & $\text{DEWP}$ 
 &  & $\text{NO}_2$ & $\text{DEWP}$ \\ 
\hline

\multirow{2}{*}{{Classical}}
& EST &  & 0.690 & 0.293 &  & 0.664 & 0.316 &  & 0.613 & 0.274 \\
& SE  &  & 0.418 & 0.435 &  & 0.476 & 0.439 &  & 0.640 & 0.677 \\

\multirow{2}{*}{PPI(1)} 
& EST &  & 0.667 & 0.279 &  & 0.639 & 0.309 &  & 0.606 & 0.280 \\
& SE  &  & 0.478 & 0.517 &  & 0.496 & 0.557 &  & 0.636 & 0.698 \\

\multirow{2}{*}{PPI(2)} 
& EST &  & 0.687 & 0.262 &  & 0.657 & 0.309 &  & 0.659 & 0.327 \\
& SE  &  & 0.493 & 0.599 &  & 0.670 & 0.681 &  & 1.337 & 1.373 \\

\multirow{2}{*}{EIF(1)} 
& EST &  & 0.661 & 0.276 &  & 0.633 & 0.308 &  & 0.605 & 0.281 \\
& SE  &  & 0.530 & 0.585 &  & 0.530 & 0.623 &  & 0.647 & 0.706 \\

\multirow{2}{*}{EIF(2)} 
& EST &  & 0.686 & 0.253 &  & 0.655 & 0.308 &  & 0.669 & 0.337 \\
& SE  &  & 0.535 & 0.675 &  & 0.758 & 0.774 &  & 1.542 & 1.567 \\

\multirow{2}{*}{GW-SPPI(1)} 
& EST &  & 0.684 & 0.290 &  & 0.656 & 0.317 &  & 0.610 & 0.277 \\
& SE  &  & 0.406 & 0.429 &  & 0.450 & 0.433 &  & 0.625 & 0.674 \\

\multirow{2}{*}{GW-SPPI(2)} 
& EST &  & 0.690 & 0.296 &  & 0.667 & 0.317 &  & 0.611 & 0.270 \\
& SE  &  & 0.412 & 0.433 &  & 0.470 & 0.424 &  & 0.632 & 0.676 \\

\multirow{2}{*}{SW-MPPI} 
& EST &  & 0.686 & 0.289 &  & 0.661 & 0.315 &  & 0.607 & 0.271 \\
& SE  &  & 0.409 & 0.430 &  & 0.463 & 0.429 &  & 0.627 & 0.675 \\

\multirow{2}{*}{DW-MPPI} 
& EST &  & 0.685 & 0.290 &  & 0.657 & 0.316 &  & 0.607 & 0.270 \\
& SE  &  & 0.407 & 0.428 &  & 0.455 & 0.426 &  & 0.626 & 0.675 \\

\multirow{2}{*}{GW-MPPI} 
& EST &  & 0.684 & 0.294 &  & 0.665 & 0.327 &  & 0.607 & 0.271 \\
& SE  &  & 0.402 & 0.427 &  & 0.450 & 0.419 &  & 0.625 & 0.674 \\

\bottomrule
\end{tabular}
\end{table}

We compare: (a) the classical labeled-only estimator; (b) the PPI, {EIF} and GW‑SPPI estimators using the SVR model, respectively,
denoted as PPI(1), EIF(1) and GW‑SPPI(1); (c) the PPI, {EIF} and GW‑SPPI estimators using the RF model, respectively, denoted as PPI(2), EIF(2) and GW‑SPPI(2); (d) the three variants of MPPI estimators using SVR and RF models together.
Table \ref{tab:app} reports the resulting coefficient estimates (EST) with standard errors (SE) and we have the following findings.
(1) All point estimates are close to each other. However, the estimated coefficients of  $\text{NO}_2$ are significantly positive ({with the lower bounds of their 95\% CIs exceeding zero}) and tend to decrease as $\tau$ increases, {suggesting a positive association between $\text{NO}_2$ and PM2.5, with the estimated association becoming somewhat weaker toward the
upper tail of the PM2.5 distribution. The estimated coefficients of $\text{DEWP}$ are also significantly positive ({as their 95\% CIs lie entirely above zero}) and remain relatively stable across $\tau=0.5$, $0.7$ and $0.9$, without showing a clear monotonic pattern across the three quantile levels.} 
(2) For the SEs, under $\tau=0.5$, the SEs of both PPI and EIF estimators are generally larger than those of the classical estimator. A similar pattern is observed under $\tau=0.7$, with the efficiency loss being more pronounced for PPI(2) and EIF(2). Under $\tau=0.9$, PPI(2) and EIF(2) exhibit substantially larger SEs than the classical estimator, whereas PPI(1) and EIF(1) remain much closer to the classical estimator. These findings also indicate that the EIF and PPI estimators are not safe and may lose efficiency when the prediction model is not accurate. Compared with the classical estimator, the two SPPI estimators have smaller SEs by using the optimal weighting matrices. However, the SEs of the two SPPI estimators can be further improved by the SW-MPPI, DW-MPPI and GW-MPPI estimators using two prediction models together, and the GW-MPPI has the smallest SE for all $\tau$, which supports our theory and demonstrates reliable efficiency gains. {In addition, the prediction diagnostics based on the labeled sample show that SVR has better predictive accuracy than RF, which is also consistent with the relative performance of the two prediction sources observed in Table \ref{tab:app}.}
Importantly, our proposed MPPI estimators do not require prediction model selection. In general, MPPI methods deliver stable point estimates that align well across different quantiles, illustrating stable numerical behavior in this air-quality application even when the prediction quality differs between prediction sources {and the prediction errors are moderately correlated}.
{Although these results provide a descriptive view of how the covariate associations vary across the conditional distribution of PM2.5 in the present data, a limitation is the exclusion of temporal and spatial effects.}

 \section{Conclusion}
In this paper, we develop a prediction-powered inference framework for CQR that enables valid statistical inference by effectively integrating labeled data, unlabeled covariates and one or multiple sets of black-box predictions. Within this framework, we propose the SPPI and MPPI estimators together with general-weighting, diagonal-weighting and scalar-weighting schemes that balance statistical efficiency and computational simplicity. Our optimally weighted estimators possess two desirable properties: safety, in the sense that the traces of their asymptotic covariance matrices are no larger than that of the classical estimator based only on labeled data, and adaptivity, in the sense that they automatically exploit informative predictions to achieve improved efficiency. Numerical studies and the real-data application demonstrate the practical value of the proposed methods.

Several directions merit further investigation. First, {this paper considers the fixed-$p$ and fixed-$K$ setting}; thereby it would be of interest to extend the proposed framework to high-dimensional settings, where regularization and debiasing techniques may be needed to accommodate a large number of covariates while retaining valid inference. {Second, the proposed optimal PPI estimators are efficient only within the class of estimators considered in this paper and generally do not attain the semiparametric efficiency bound for SSL \citep{xu2025unified}. 
Exploring strategies to enhance these estimators to reach this bound represents promising future work.
Third, the assumptions made in this paper may be violated 
when covariates are heavy-tailed or poorly conditioned, when the response density is irregular or nearly vanishes near the target quantile, or when the smoothing bandwidth falls outside the required range. Extending the proposed framework to accommodate these scenarios constitutes an important direction for future research.}

\section*{Acknowledgements}
We would like to extend our sincere gratitude to the action editor and the anonymous
referees for their insightful comments and constructive suggestions, which have significantly
enhanced the quality of this paper. Lei Wang was supported by the National Natural Science
Foundation of China (Grant No. 12271272). The corresponding author is Lei Wang.

		\appendix

		 \section*{Appendix A: Proofs of Theorems }
		\renewcommand{\theequation}{A.\arabic{equation}}
		\setcounter{equation}{0}

		\renewcommand{\thesubsection}{A.\arabic{subsection}}
		
{All limits are taken as $n \to \infty$, $N \to \infty$ and $h \to 0$, subject to the relative rate conditions stated below.}

\subsection{Two Lemmas}
To establish the asymptotic properties of the proposed estimators, we first analyze the limiting behavior of key quantities related to the gradient and Hessian for the smoothed objective function as $h \to 0$. The next two Lemmas give the basic population matrices under the SPPI and MPPI frameworks, respectively, and form the foundation for all later theoretical results.

\begin{lemma}\label{lemma1}
Under Assumptions (A1)-(A5), the following pointwise convergence {holds at $\bm\beta_0$:}
$
\bm S_h = \mathbb{E}[\nabla^2 \hat{Q}_h(y, \bm x; \bm{\beta}_0) ] \to \bm S , 
$
$
\V_{1h} = \operatorname{Var}[ \nabla \hat{Q}_h(y, \bm x; \bm{\beta}_0) ] \to \V_1 ,$
$
\V_{2h} = \operatorname{Var}[ \nabla \hat{Q}_h(\tilde{y}, \bm x; \bm{\beta}_0) ] \to \V_2
$
and
$
\V_{3h} = \mathrm{Cov}[ \nabla \hat{Q}_h(\tilde{y}, \bm x; \bm{\beta}_0),\nabla \hat{Q}_h(y, \bm x; \bm{\beta}_0) ] \to \V_3 .
$

\end{lemma}

\noindent
	{\bf Proof of Lemma~\ref{lemma1}}.
Recall that $\varepsilon=y-\bm x^\top \bm\beta_0$, $\tilde{\varepsilon}=\tilde{y}-\bm x^\top \bm\beta_0$, $\nabla \hat{Q}_h(y,\bm x;\bm\beta_0)=\{(1-\tau)-\bar{K}(\varepsilon/h)\}\bm x$ and $\nabla \hat{Q}_h(\tilde{y},\bm x;\bm\beta_0)=\{(1-\tau)-\bar{K}(\tilde{\varepsilon}/h)\}\bm x$. Moreover, $\nabla^2 \hat{Q}_h( y,\bm x;\bm \beta_0)=K(\varepsilon/h)\bm x\bm x^\top/h$. {For notational convenience, define $\delta=I(\varepsilon<0)=I(y<\bm x^\top\bm\beta_0)$ and $\tilde\delta=I(\tilde\varepsilon<0)=I(\tilde y<\bm x^\top\bm\beta_0)$.} We prove the following four pointwise  convergence separately.

\noindent \textbf{(a) Proof of $\bm S_h\to \bm S$.}
By the definition of $\bm S_h$ and the law of iterated expectation, $\bm S_h=\mathbb{E}[\nabla^2 \hat{Q}_h( y,\bm x;\bm \beta_0)]=\mathbb{E}[K(\varepsilon/h)\bm x\bm x^\top/h]=\mathbb{E}[\bm x\bm x^\top\int K(u/h)f_{\varepsilon|\bm x}( u| \bm x)/h\,du]$. Let $u=hv$, and hence $\int K(u/h)f_{\varepsilon|\bm x}(u|\bm  x)/h\,du=
\int K(v)f_{\varepsilon|\bm x}(h v| \bm x)\,d v$. {Moreover, by the Lipschitz condition in Assumption (A2),
\[
\begin{aligned}
\|\bm S_h-\bm S\|&\le\mathbb E\big[\|\bm x\|^2\int K(v)
|f_{\varepsilon|\bm x}(hv|\bm x)-f_{\varepsilon|\bm x}(0|\bm x)|\,dv\big] \\
&\le L_f h\,\mathbb E(\|\bm x\|^2)\int |v|K(v)\,dv\to0,
\end{aligned}
\]
where $\mathbb E(\|\bm x\|^2)<\infty$ follows from Assumption (A1) and
$\int |v|K(v)\,dv<\infty$ follows from Assumption (A3).} Therefore,
\[
\bm S_h
\to
\mathbb{E}[\bm x\bm x^\top f_{\varepsilon|\bm x}(0| \bm x)]
=\bm S.
\]

\noindent \textbf{(b) Proof of $\V_{1h}\to \V_1$.}
Let $G_h(\varepsilon, \bm x)=\{(1-\tau)-
\bar{K}(\varepsilon/h)\}\bm x$, and then
\[
\V_{1h}=\mathrm{Var}(G_h(\varepsilon, \bm x))=\mathrm{Var}(\mathbb{E}[G_h(\varepsilon, \bm x)| \bm x])+\mathbb{E}(\mathrm{Var}[G_h(\varepsilon, \bm x)| \bm x]).
\]
Since \(\bar K(z)=\int_{-\infty}^z K(v)\,dv\), Assumption (A3) implies that $\bar K(t)\to 1$ as $t\to +\infty$ and $\bar K(t)\to 0$ as $t\to -\infty$. Moreover, by Assumptions (A2)--(A4), {since $P(\varepsilon=0)=0$ and} 
\[
\bar K(\varepsilon/h)
\to
\begin{cases}
1, & \varepsilon>0,\\
0, & \varepsilon<0,
\end{cases}
\]
$\bar K(\varepsilon/h)\xrightarrow{\mathrm{a.s.}} I(\varepsilon> 0)=1-\delta$. Hence, $G_h(\varepsilon, \bm x)\xrightarrow{\mathrm{a.s.}} (\delta-\tau)\bm x$. By Assumption (A3), since $K(u)\ge 0$ and $\int_{\mathbb R}K(u)du=1$, $\bar K(t)=\int_{-\infty}^t K(v)\,dv$ satisfies $0\le \bar K(\cdot)\le 1$. {Moreover, Assumption (A1) implies $\mathbb E(\|\bm x\|^2)<\infty$ and then the dominated convergence theorem yields}
\[
\mathbb{E}[G_h(\varepsilon, \bm x)| \bm x]
\to
\bm x\{P(\varepsilon<  0| \bm x)-\tau\}
=\bm 0.
\]
Similarly,
\[
\mathbb{E}[G_h(\varepsilon, \bm x)G_h(\varepsilon, \bm x)^\top| \bm x]
\to
\bm x\bm x^\top
\mathbb{E}[(\delta-\tau)^2| \bm x].
\]
Therefore, 
\[
\V_{1h}
\to
\tau(1-\tau)\mathbb{E}(\bm x\bm x^\top)
=\V_1.
\]

\noindent \textbf{(c) Proof of $\V_{2h}\to \V_2$.}
Let $\tilde G_h(\tilde{\varepsilon},\bm x)=
\{(1-\tau)-\bar K(\tilde{\varepsilon}/h)\}\bm x$, so that $\V_{2h}
=\operatorname{Var}\{\tilde G_h(\tilde{\varepsilon},\bm x)\}$. By Assumption (A5), similar to the proof of $\V_{1h}\to\V_1$,
\[
\bar K(\tilde{\varepsilon}/h)
\xrightarrow{\mathrm{a.s.}}
I(\tilde{\varepsilon}>0)
=
1-\tilde\delta.
\]
Hence,
\[
\tilde G_h(\tilde{\varepsilon},\bm x)
\xrightarrow{\mathrm{a.s.}}
(\tilde\delta-\tau)\bm x.
\]
Moreover, since $\|\tilde G_h(\tilde{\varepsilon},\bm x)\|
\leq \|\bm x\|$ and $\mathbb E\|\bm x\|^2<\infty$, the dominated convergence theorem yields
\[
\mathbb E[\tilde G_h(\tilde{\varepsilon},\bm x)]
\to
\mathbb E[(\tilde\delta-\tau)\bm x],\;\mathbb E[
\tilde G_h(\tilde{\varepsilon},\bm x)
\tilde G_h(\tilde{\varepsilon},\bm x)^\top]
\to
\mathbb E[
(\tilde\delta-\tau)^2\bm x\bm x^\top]
\]
Therefore,
\[
\V_{2h}
\to
\operatorname{Var}\{(\tilde\delta-\tau)\bm x\}
=
\V_2.
\]
The explicit expression of $\V_2$ is given by
\begin{align*}
\V_2&=
\operatorname{Var}\{(\tilde\delta-\tau)\bm x\} \\
&=\mathbb E[\operatorname{Var}\{(\tilde\delta-\tau)\bm x|\bm x\}]
+\operatorname{Var}\{\mathbb E[(\tilde\delta-\tau)\bm x|\bm x]\} \\
&=\mathbb E[\bm x\bm x^\top\operatorname{Var}(\tilde\delta|\bm x)]
+\operatorname{Var}[\bm x\{p_{\tilde y}(\bm x)-\tau\}
] \\
&=\mathbb E[\bm x\bm x^\top p_{\tilde y}(\bm x)\{1-p_{\tilde y}(\bm x)\}]
+\operatorname{Var}[\bm x\{\tau-p_{\tilde y}(\bm x)\}].
\end{align*}

\noindent
\textbf{(d) Proof of $\V_{3h}\to \V_3$.}
It can be observed that $$p_{\tilde{y},y}(\bm{x})=P(\tilde{y}< \bm x^\top\bm \beta_0,y< \bm x^\top\bm \beta_0| \bm x)=\mathbb{E}(\tilde \delta\delta| \bm x), ~~\V_{3h}=\mathrm{Cov}(\tilde G_h(\tilde{\varepsilon}, \bm x),G_h(\varepsilon, \bm x)).$$ From the above arguments,
\[
\tilde G_h(\tilde{\varepsilon}, \bm x)\xrightarrow{\mathrm{a.s.}} (\tilde{\delta}-\tau)\bm x, ~~ G_h(\varepsilon, \bm x)\xrightarrow{\mathrm{a.s.}} (\delta-\tau)\bm x.
\]
Moreover, since $\|\tilde G_h(\tilde\varepsilon,\bm x)\|\leq \|\bm x\|$ and $\mathbb E\|\bm x\|^2<\infty$, the dominated convergence theorem
implies
\[
\V_{3h}\to\operatorname{Cov}\{(\tilde\delta-\tau)\bm x,(\delta-\tau)\bm x\}=\V_3.
\]
The explicit expression of $\V_3$ is given by
\begin{align*}
\V_3&=\operatorname{Cov}\{(\tilde\delta-\tau)\bm x,
(\delta-\tau)\bm x\}\\
&=\mathbb E[
\operatorname{Cov}\{(\tilde\delta-\tau)\bm x,
(\delta-\tau)\bm x|\bm x\}] +\mathrm{Cov}\{\mathbb{E}((\tau-\tilde{\delta})\bm x| \bm x),\mathbb{E}((\tau-\delta)\bm x| \bm x)\}\\
&=\mathbb E[
\bm x\bm x^\top
\operatorname{Cov}(\tilde\delta-\tau,\delta-\tau|\bm x)] =
\mathbb E[\bm x\bm x^\top\{\mathbb E(\tilde\delta\delta|\bm x)-\mathbb E(\tilde\delta|\bm x)\mathbb E(\delta|\bm x)\}] \\
&=\mathbb E[\bm x\bm x^\top\{p_{\tilde y,y}(\bm x)-\tau p_{\tilde y}(\bm x)\}].
\end{align*}
This completes the proof.

\begin{lemma}\label{lemma2}
Under Assumptions  (A1)-(A4) and  (A5$'$), the following pointwise convergence holds at $\bm\beta_0$: $\bar{\V}_{2h} = \operatorname{Var}\{\nabla\hat{Q}_{h}(\bar{\tilde{\bm{y}}}, \bm{x};\bm\beta_0)
 \} \to \bar{\V}_2$ and $\bar{\V}_{3h} = \mathrm{Cov}[  \nabla \hat{Q}_h(\bar{\tilde{\bm{y}}}, \bm{x};\bm\beta_0),\nabla \hat{Q}_h(y, \bm x; \bm{\beta}_0) ] \to \bar{\V}_3$, where $\nabla\hat{Q}_{h}(\bar{\tilde{\bm{y}}}, \bm{x};\bm\beta_0)= ( \nabla\hat{Q}_{h}(\tilde{y}^{(1)}, \bm{x};\bm\beta_0)^\top,$ $\ldots, \nabla\hat{Q}_{h}(\tilde{y}^{(K)}, \bm{x};\bm\beta_0)^\top  )^\top \in \mathbb{R}^{ Kp }$.
\end{lemma}

\noindent {\bf Proof of Lemma~\ref{lemma2}}.
Recall that $$\tilde{\varepsilon}^{(k)}=\tilde {y}^{(k)}-\bm x^\top\bm \beta_0~\text{and}~G_h^{(k)}= \nabla \hat Q_h(\tilde {y}^{(k)},\bm x;\bm \beta_0)
=\{(1-\tau)-\bar K(\tilde{\varepsilon}^{(k)}/h)\}\bm x,$$ 
for $k=1,\dots,K$. Let $\bar G_h=((G_h^{(1)})^\top,\dots,(G_h^{(K)})^\top)^\top$, then $$\bar{\V}_{2h}=\mathrm{Var}(\bar G_h),~\text{and}~\bar{\V}_{3h}=\mathrm{Cov}(\bar G_h,
\nabla \hat Q_h( y,\bm x;\bm \beta_0)).$$ For $k=1,\dots,K$, define $\tilde\delta_k=I(\tilde{y}^{(k)}< \bm x^\top\bm \beta_0)$, $p_{\tilde{y}}^{(k)}(\bm{x})=P(\tilde\delta_k=1| \bm x)=P(\tilde{y}^{(k)}< \bm x^\top\bm \beta_0| \bm x)$ and $p_{\tilde{y},y}^{(k)}(x)=P(y< \bm x^\top\bm \beta_0,\tilde{y}^{(k)}< \bm x^\top\bm \beta_0| \bm x)$. For $k,l=1,\dots,K$, define $p_{\tilde{y}}^{(k,l)}(x)= P(\tilde{y}^{(k)}< \bm x^\top\bm \beta_0,\tilde{y}^{(l)}< \bm x^\top\bm \beta_0| \bm x)$. By Assumption (A5$'$), for each $k$, $\bar K(\tilde{\varepsilon}^{(k)}/h)\xrightarrow{\mathrm{a.s.}} I(\tilde{\varepsilon}^{(k)}>0)$. Therefore, $G_h^{(k)}\xrightarrow{\mathrm{a.s.}}\bm x(\tilde\delta_k-\tau)$.

\smallskip
\noindent
\textbf{(a) Proof of $\bar{\V}_{2h}\to \bar {\V}_2$.}
It suffices to prove the convergence of each $(k,l)$-th block, $\bar{\V}_{2h}^{(k,l)}=\mathrm{Cov}(G_h^{(k)},G_h^{(l)})$. Since $G_h^{(k)}\xrightarrow{\mathrm{a.s.}} \bm x(\tilde\delta_k-\tau)$ and $G_h^{(l)}\xrightarrow{\mathrm{a.s.}} \bm x(\tilde\delta_l-\tau)$. {Moreover, by Assumptions (A1) and (A3), $\|G_h^{(k)}\|\leq \|\bm x\|$, $\|G_h^{(l)}\|\leq \|\bm x\|$ and $\mathbb E\|\bm x\|^2<\infty$. Hence, the dominated convergence theorem implies}
\[
\bar{\V}_{2h}^{(k,l)}\to\mathrm{Cov}\{\bm x(\tilde\delta_k-\tau),\bm x(\tilde\delta_l-\tau)\}=\bar{\V}_2^{(k,l)}.
\]
The explicit expression of $\bar{\V}_2^{(k,l)}$ is given by
\begin{align*}
\bar{\V}_2^{(k,l)}
&=
\mathrm{Cov}\{\bm x(\tilde\delta_k-\tau),
\bm x(\tilde\delta_l-\tau)\} \\
&=\mathbb E[\mathrm{Cov}\{\bm x(\tilde\delta_k-\tau),\bm x(\tilde\delta_l-\tau)|\bm x\}]+\mathrm{Cov}\{\mathbb E[\bm x(\tilde\delta_k-\tau)|\bm x],
\mathbb E[\bm x(\tilde\delta_l-\tau)|\bm x]\} \\
&=\mathbb E[\bm x\bm x^\top\mathrm{Cov}(\tilde\delta_k-\tau,\tilde\delta_l-\tau|\bm x)] +\mathrm{Cov}[
\bm x\{p_{\tilde y}^{(k)}(\bm x)-\tau\},
\bm x\{p_{\tilde y}^{(l)}(\bm x)-\tau\}] \\
&=\mathbb E[\bm x\bm x^\top\{p_{\tilde y}^{(k,l)}(\bm x)-
p_{\tilde y}^{(k)}(\bm x)p_{\tilde y}^{(l)}(\bm x)\}] +\mathrm{Cov}[\bm x\{\tau-p_{\tilde y}^{(k)}(\bm x)\},\bm x\{\tau-p_{\tilde y}^{(l)}(\bm x)\}],
\end{align*}
which is exactly the $(k,l)$-th block of $\bar {\V}_2$. Hence $\bar{\V}_{2h}\to \bar {\V}_2$.

\noindent \textbf{(b) Proof of $\bar{\V}_{3h}\to \bar {\V}_3$.}
For the $k$-th block, $\bar{\V}_{3h}^{(k)}=\mathrm{Cov}(G_h^{(k)},\nabla \hat Q_h( y,\bm x;\bm \beta_0))$. As in the proof of Lemma 1,
$$G_h^{(k)}\xrightarrow{\mathrm{a.s.}} \bm x(\tilde\delta_k-\tau),~~ \nabla \hat Q_h(y,\bm x;\bm \beta_0)\xrightarrow{\mathrm{a.s.}} \bm x(\delta-\tau).$$ Moreover, since $\|G_h^{(k)}\|\leq\|\bm x\|$, $\|\nabla \hat Q_h(y,\bm x;\bm\beta_0)\|\leq\|\bm x\|$ and $\mathbb E\|\bm x\|^2<\infty$, the dominated convergence theorem
implies
\[
\bar{\V}_{3h}^{(k)}\to\mathrm{Cov}\{\bm x(\tilde\delta_k-\tau),\bm x(\delta-\tau)\}=\bar{\V}_3^{(k)}.
\]
The explicit expression of $\bar{\V}_3^{(k)}$ is given by
\begin{align*}
\bar{\V}_3^{(k)}
&=
\mathrm{Cov}\{\bm x(\tilde\delta_k-\tau),
\bm x(\delta-\tau)\} \\
&=
\mathbb E[\mathrm{Cov}\{\bm x(\tilde\delta_k-\tau),\bm x(\delta-\tau)|\bm x\}]+\mathrm{Cov}\{\mathbb E[\bm x(\tilde\delta_k-\tau)|\bm x],\mathbb E[\bm x(\delta-\tau)|\bm x]\} \\
&=\mathbb E[\bm x\bm x^\top
\mathrm{Cov}(\tilde\delta_k-\tau,\delta-\tau|\bm x)] =
\mathbb E[
\bm x\bm x^\top\{
\mathbb E(\tilde\delta_k\delta|\bm x)-\mathbb E(\tilde\delta_k|\bm x)\mathbb E(\delta|\bm x)\}] \\
&=\mathbb E[\bm x\bm x^\top\{p_{\tilde y,y}^{(k)}(\bm x)-\tau p_{\tilde y}^{(k)}(\bm x)\}],
\end{align*}
which is exactly the $k$-th block of $\bar {\V}_3$. Hence $\bar{\V}_{3h}\to \bar {\V}_3$, which completes the proof.

\subsection{Proof of Theorem  1}
For the smoothed loss function $Q_h(\bm \beta)=\mathbb{E}\{\hat Q_h(y,\bm x;\bm \beta)\}$, 
define the pseudo parameter $\bm\beta_h \in \arg\min_{\bm \beta\in\mathbb{R}^p} Q_h(y,x;\bm\beta)$ as its population minimizer, so $\mathbb E\{\nabla\hat Q_h(y,\bm x;\bm\beta_h)\}=\bm 0$. {Under Assumptions (A1)-(A4), by Proposition~4.1 of \cite{he2023smoothed}, the pseudo parameter $\bm\beta_h$ is uniquely defined for sufficiently small $h$ and satisfies $\|\bm\beta_h-\bm\beta_0\| = O(h^2)$ as $h\to0$.} Therefore, we first derive the asymptotic distribution of \(\hat{\bm\beta}_{\W}\) around \(\bm\beta_h\) and then use the asymptotically negligible smoothing bias to obtain the corresponding result centered at $\bm\beta_0$.

We perform a Taylor expansion of $\bm \Psi_{\W}^{(1)}(\hat{\bm{\beta}}_{\W})$  around $\bm{\beta}_h$:
\[
\bm{0} = \bm \Psi_{\W}^{(1)}(\hat{\bm{\beta}}_{\W}) = \bm \Psi_{\W}^{(1)}(\bm{\beta}_h) + \frac{\partial \bm \Psi_{\W}^{(1)}(\tilde{\bm{\beta}})}{\partial \bm{\beta}^\top} ( \hat{\bm{\beta}}_{\W} - \bm{\beta}_h ),
\]
where \( \tilde{\bm{\beta}} \) lies between \( \hat{\bm{\beta}}_{\W} \) and \( \bm{\beta}_h \), and then we can get
\begin{equation}\label{eq:WSPPI_hessian}
 \sqrt{n} ( \hat{\bm{\beta}}_{\W} - \bm{\beta}_h ) = - [ \frac{\partial \bm \Psi_{\W}^{(1)}(\tilde{\bm{\beta}})}{\partial \bm{\beta}^\top} ]^{-1} \sqrt{n} \bm \Psi_{\W}^{(1)}(\bm{\beta}_h).   
\end{equation}
	
\noindent Decompose \( \sqrt{n}\bm \Psi_{\W}^{(1)}(\bm{\beta}_h) \) into three parts:
$
\sqrt{n} \bm \Psi_{\W}^{(1)}(\bm{\beta}_h) = A_n + B_n + C_n ,
$
where
\begin{equation}\notag
\begin{split}
A_n&=\frac{1}{\sqrt{n}}\sum_{i=1}^n\nabla \hat{Q}_h(y_i,\bm{x}_i;\bm{\beta}_h),\\
B_n&=-\W^\top\frac{1}{\sqrt{n}}\sum_{i=1}^n[\nabla \hat{Q}_h(\tilde y_i,\bm{x}_i;\bm{\beta}_h)-\mathbb E\{\nabla \hat{Q}_h(\tilde y,\bm{x};\bm{\beta}_h)\}],\\
C_n&=\W^\top\frac{\sqrt{n}}{N}\sum_{i=n+1}^{n+N}
[\nabla \hat{Q}_h(\tilde y_i,\bm{x}_i;\bm{\beta}_h)-\mathbb E\{\nabla \hat{Q}_h(\tilde y,\bm{x};\bm{\beta}_h)\}].
\end{split}
\end{equation}
It can be noticed that $\mathbb E(B_n)=\mathbb E(C_n)=\bm 0$, $\operatorname{Var}(A_n)=\V_{1h}^{\dagger}$ and $\operatorname{Var}(B_n)=\W^\top\bm V_{2h}^{\dagger}\W$, where \( \V_{1h}^{\dagger} = \operatorname{Var}[ \nabla \hat{Q}_h(y, \bm{x}; \bm{\beta}_h) ] \) and $\V_{2h}^{\dagger} = \operatorname{Var}[ \nabla \hat{Q}_h(\tilde{y}, \bm{x}; \bm{\beta}_h)]$. By the multivariate central limit theorem, $(A_n,B_n)$ is jointly asymptotically normal. Rewrite \( C_n \) as:
\[
\begin{aligned}
C_n
&=
\W^\top\sqrt{\frac{n}{N}}\,\frac{1}{\sqrt N}\sum_{i=n+1}^{n+N}
[\nabla\hat Q_h(\tilde y_i,\bm x_i;\bm\beta_h)-\mathbb E\{\nabla\hat Q_h(\tilde y,\bm x;\bm\beta_h)\}].
\end{aligned}
\]
Hence, by $n/N\to\rho$, $C_n$ is asymptotically normal with asymptotic covariance matrix
$\rho\W^\top\V_{2h}^{\dagger}\W$. Since the unlabeled dataset is independent of the labeled dataset, we calculate the covariance as follows:
$$\operatorname{Cov}(A_n, B_n) = -(\V_{3h}^{\dagger})^\top\W,\; \operatorname{Cov}(A_n, C_n) = \bm{0},\; \operatorname{Cov}(B_n, C_n) = \bm{0},$$
where \( \V_{3h}^{\dagger} = \operatorname{Cov}[ \nabla \hat{Q}_h(\tilde{y}, \bm{x}; \bm{\beta}_h) ,\nabla \hat{Q}_h(y, \bm{x}; \bm{\beta}_h)]  \). Therefore,
\[
(\V_{\W,h}^{\dagger} )^{-1/2}\sqrt{n}\bm{\Psi}_{\W}^{(1)}(\bm{\beta}_h) \xrightarrow{d} N( \bm{0}, \bm I_p),
\]
where
\[
\V_{\W,h}^{\dagger} = \V_{1h}^{\dagger} + (1 + \rho)\W^\top \V_{2h}^{\dagger} \W - \W^\top \V_{3h}^{\dagger} - (\V_{3h}^{\dagger})^\top \W.
\]
For the gradient matrix, 
\[
\frac{\partial \bm \Psi_{\W}^{(1)}(\bm{\beta})}{\partial \bm{\beta}^\top} = \frac{1}{n} \sum_{i=1}^n \nabla^2 \hat{Q}_h(y_i, \bm{x}_i; \bm{\beta}) + \W^\top \{ -\frac{1}{n} \sum_{i=1}^n \nabla^2\hat{Q}_h(\tilde{y}_i, \bm{x}_i; \bm{\beta})  + \frac{1}{N} \sum_{i=n+1}^{n+N} \nabla^2\hat{Q}_h(\tilde{y}_i, \bm{x}_i; \bm{\beta}) \}.
\]
Define $\bm{S}_{1h} = \mathbb{E}[ \nabla^2\hat{Q}_h(y, \bm{x}; \bm{\beta}_h)]$ and $\bm{S}_{2h} = \mathbb{E}[ \nabla^2\hat{Q}_h(\tilde{y}, \bm{x}; \bm{\beta}_h) ]$. 
Under Assumptions (A1)--(A4), the consistency result for Z-estimators together with a locally uniform law of large numbers for the smoothed estimating
equation, yields $\|\hat{\bm\beta}_{\W}-\bm\beta_h\|=o_p(1)$,
and hence $\|\tilde{\bm\beta}-\bm\beta_h\|=o_p(1)$. Together with the uniform convergence of the smoothed Hessian in a neighborhood of $\bm\beta_h$, we have
\begin{equation}\notag
\begin{aligned}
&\frac{1}{n}\sum_{i=1}^{n}
\nabla^2\hat Q_h(y_i,\bm x_i;\tilde{\bm\beta})=
\bm S_{1h}+o_p(1)  ,\;
\frac{1}{n}\sum_{i=1}^{n}
\nabla^2\hat Q_h(\tilde y_i,\bm x_i;\tilde{\bm\beta})
=
\bm S_{2h}+o_p(1),\;\\
&\frac{1}{N}\sum_{i=n+1}^{n+N}
\nabla^2\hat Q_h(\tilde y_i,\bm x_i;\tilde{\bm\beta})
=
\bm S_{2h}+o_p(1).
\end{aligned}
\end{equation}
Thus, 
\[
\frac{\partial\bm\Psi_{\bm W}^{(1)}(\tilde{\bm\beta})}
{\partial\bm\beta^\top}
=\bm{S}_{1h} + \W^\top (-\bm{S}_{2h} + \bm{S}_{2h})+o_p(1)=
\bm S_{1h}+o_p(1).
\]
From \eqref{eq:WSPPI_hessian},
\begin{equation}\label{eq:WSPPI_decompose}
\sqrt{n}(\hat{\bm{\beta}}_{\W} - \bm{\beta}_h)
=-\bm S_{1h}^{-1}
\sqrt n\,\bm\Psi_W^{(1)}(\bm\beta_h)
+o_p(1).
\end{equation}
By Slutsky's theorem,
$\sqrt n(\hat{\bm\beta}_{\bm W}-\bm\beta_h)$ is asymptotically normal with covariance $\bm{S}_{1h}^{-1}\V_{\W,h}^{\dagger}\bm{S}_{1h}^{-1}$.
{Since $\|\bm\beta_h-\bm\beta_0\|=O(h^2)$ and $h\to0$, 
$\bm\beta_h$ lies in a neighborhood of $\bm\beta_0$ for sufficiently small $h$. By the boundedness of $K$ in Assumption (A3), $\bar K$ is Lipschitz continuous with Lipschitz constant $\|K\|_\infty$, we can obtain
\[
\mathbb{E}\|
\nabla \hat Q_h(y,\bm x;\bm\beta_h)-
\nabla \hat Q_h(y,\bm x;\bm\beta_0)
\|^2 \leq
\frac{\|K\|_\infty^2}{h^2}
\mathbb{E}(\|\bm x\|^4)
\|\bm\beta_h-\bm\beta_0\|^2
=O(h^2)=o(1),
\]
where Assumption (A1) ensures that
$\mathbb{E}(\|\bm x\|^4)<\infty$.}
The same argument applies to the prediction-based score, yielding
\[
\mathbb{E}\|
\nabla \hat Q_h(\tilde y,\bm x;\bm\beta_h)
-
\nabla \hat Q_h(\tilde y,\bm x;\bm\beta_0)
\|^2
=O(h^2)=o(1).
\]
Therefore, $\|\V_{1h}^{\dagger}-\V_{1h}\|=o(1)$, $\|\V_{2h}^{\dagger}-\V_{2h}\|=o(1)$ and $\|\V_{3h}^{\dagger}-\V_{3h}\|=o(1)$. {Moreover, by Assumption (A2),
\[
\begin{aligned}
\|\bm S_{1h}-\bm S_h\|
&\leq
\mathbb{E}\big[
\|\bm x\|^2
\int_{\mathbb R} K(v)
\big|
f_{\varepsilon|\bm x}
\big(\bm x^\top(\bm\beta_h-\bm\beta_0)+hv|\bm x\big)
-
f_{\varepsilon|\bm x}(hv|\bm x)
\big|\,dv
\big] \\
&\leq
L_f\,
\mathbb{E}(\|\bm x\|^3)\,
\|\bm\beta_h-\bm\beta_0\|
=O(h^2)
=o(1),
\end{aligned}
\]
where $\mathbb{E}(\|\bm x\|^3)<\infty$ follows from Assumption (A1).} By Lemma \ref{lemma1} and the properties of the smoothing kernel, we have \( \V_{1h}^{\dagger} \to \V_1 \), \( \V_{2h}^{\dagger} \to \V_2 \), \( \V_{3h}^{\dagger} \to \V_3 \) and  \( \V_{\W,h}^{\dagger} \to \V_{\W} \). Thus,
\[
\sqrt{n}(\hat{\bm{\beta}}_{\W} - \bm{\beta}_h) \xrightarrow{d} N( \bm{0}, \bm{\Sigma}_{\W}),
\]
where $\V_{\W} = \V_{1} + (1+\rho)\W^\top\V_{2}\W - \W^\top\V_{3} - \V_{3}^\top\W$. By \( \|\bm\beta_h-\bm\beta_0\|_2 = O(h^2) \) and {Assumption~(A4)}, 
\[
\sqrt{n}(\bm{\beta}_h - \bm{\beta}_0) = \sqrt{n} \cdot O(h^2) = o(1).
\]
Therefore, 
\begin{equation}\label{eq:WSPPI_beta0h}
\sqrt{n}(\hat{\bm{\beta}}_{\W} - \bm{\beta}_0) = \sqrt{n}(\hat{\bm{\beta}}_{\W} - \bm{\beta}_h) + \sqrt{n}(\bm{\beta}_h - \bm{\beta}_0) = \sqrt{n}(\hat{\bm{\beta}}_{\W} - \bm{\beta}_h) + o_p(1).
\end{equation}
By Slutsky's Theorem:
\[
\sqrt{n}(\hat{\bm{\beta}}_{\W} - \bm{\beta}_0) \xrightarrow{d} N( \bm{0}, \bm{\Sigma}_{\W} ).
\]
Thus, the asymptotic normality of $\hat{\bm{\beta}}_{\W}$ is established.
We next characterize the choice of $\W$ that minimizes its asymptotic variance. 

Since $\V_1$ does not depend on $\W$, minimizing $\operatorname{tr}(\bm{\Sigma}_{\W})$ is equivalent to minimizing
\[
\operatorname{tr}\big(\bm{S}^{-1}[(1+\rho)\W^\top\V_{2}\W - \W^\top\V_{3} - \V_{3}^\top\W]\bm{S}^{-1}\big).
\]
Therefore,
\[
\frac{\partial\operatorname{tr}(\bm{\Sigma}_{\W})}{\partial \W}
=
2(1+\rho)\V_{2}\W\bm{S}^{-2}-2\V_3\bm{S}^{-2}.
\]
Setting the derivative to zero gives
\[
\W^* = (1+\rho)^{-1}\V_{2}^{-1}\V_{3}.
\]
This completes the proof of Theorem 1.

\subsection{Proof of Theorem 2}
(i) By  Theorem  1, as $n,N \to \infty$, we  have
\begin{align}
\sqrt{n}(\hat{\bm{\beta}}_{\W^*} -  {\bm{\beta}}_{0} )
\xrightarrow{d} N(\bm{0},\,  \bm\Sigma_{\W^*} ).
\end{align}
{By the consistency of $\hat{\V}_2$ and $\hat{\V}_3$ and Assumption (A6), the continuous mapping theorem gives $\hat{\W}^{*}-  {\W}^{*}=o_p(1)$.} {Since the labeled and unlabeled prediction samples follow the same distribution, and by \eqref{eq:WSPPI_decompose} and \eqref{eq:WSPPI_beta0h},}
\begin{align}
&\sqrt{n}(\hat{\bm{\beta}}_{\hat{\W}^{*}} -  {\bm{\beta}}_{0} )
-\sqrt{n} (\hat{\bm{\beta}}_{\W^{*}} -  {\bm{\beta}}_{0} )=\sqrt{n}(\hat{\bm{\beta}}_{\hat{\W}^{*}} -  {\bm{\beta}}_{h} )
-\sqrt{n} (\hat{\bm{\beta}}_{\W^{*}} -  {\bm{\beta}}_{h} )
\nonumber\\ 
&=-\sqrt{n} {\bm S}^{-1}  \bm \Psi_{\hat{\W}^{*}}^{(1)}(\bm{\beta}_h)
+\sqrt{n} {\bm S}^{-1}  \bm \Psi_{\W^*}^{(1)}(\bm{\beta}_h)+o_p(1)
\nonumber\\ 
&={\bm S}^{-1}(\hat{\W}^{*} -  {\W}^{*} )^\top \sqrt{n} \{ \frac{1}{n} \sum_{i=1}^n \nabla \hat{Q}_h(\tilde{y}_i, \bm{x}_i; \bm{\beta}_h)- \frac{1}{N} \sum_{i=n+1}^{n+N} \nabla \hat{Q}_h(\tilde{y}_i, \bm{x}_i; \bm{\beta}_h)\} +o_p(1)
\nonumber\\ 
&=O_p(1)o_p(1)   \sqrt{n} \{ {O_p(n^{-1/2}+N^{-1/2})} \}=o_p(1).
\end{align}
Therefore, 
\[
\sqrt{n}(\hat{\bm{\beta}}_{\hat{\W}^*} -  {\bm{\beta}}_{0} )
\xrightarrow{d} N(\bm0,\, \bm{\Sigma}_{\W^*}).
\]
Since the classical supervised estimator corresponds to $\W\equiv \bm 0$, its asymptotic covariance matrix is $\bm{S}^{-1}\V_1\bm{S}^{-1}$ by Theorem 1. By Assumption (A6), $\V_2$ is positive definite, and hence
\[
\V_3^\top \V_2^{-1}\V_3 \succeq \bm 0,\;
\V_{\W^\ast}=\V_1-(1+\rho)^{-1}\V_3^\top \V_2^{-1}\V_3 \preceq \V_1.
\]
Pre- and post-multiplying both sides by $\bm{S}^{-1}$ preserves the Loewner order, i.e.,
\[
\bm{\Sigma}_{\W^*}=\bm{S}^{-1}\V_{\W^*}\bm{S}^{-1}\ \preceq\ \bm{S}^{-1}\V_1\bm{S}^{-1}.
\] 
We complete the proof of Theorem 2(i).

\smallskip
\noindent (ii) Assume $\tilde y_i\equiv y_i$ for all $i$ and then  we have $\V_1=\V_2=\V_3$. Substituting into the expression of $\V_{\W^*}$ gives
\[
\V_{\W^*}=\V_1-(1+\rho)^{-1}\V_1=
\frac{\rho}{1+\rho}\V_1.
\]
Therefore, by Theorem 1,
\[
\sqrt{n}(\hat{\bm{\beta}}_{\hat{\W}^*}-\bm{\beta}_0)\xrightarrow{d}N(\bm 0,\,\frac{\rho}{1+\rho}\bm S^{-1}\V_1\bm S^{-1}).
\]
Since $n/N\to\rho$,
\[
\frac{N+n}{n}
=
1+\frac{N}{n}
\to
\frac{1+\rho}{\rho}.
\]
Hence, by Slutsky's theorem,
\[
\sqrt{N+n}(\hat{\bm{\beta}}_{\hat{\W}^*} -  {\bm{\beta}}_{0} )
\xrightarrow{d} N(\bm{0},\, {\bm S}^{-1} \V_{1} {\bm S}^{-1}).
\]
This completes the proof of Theorem 2.

\subsection{Proof of Theorem 3}
We perform a Taylor expansion of $\bm\Phi_{\bar{\W}}^{(1)}$ around $\bm{\beta}_h$:
\[
\bm 0=\bm\Phi_{\bar{\W}}^{(1)}(\hat{\bm{\beta}}_{\bar{\W}})=\bm\Phi_{\bar{\W}}^{(1)}(\bm{\beta}_h)+\frac{\partial \bm\Phi_{\bar{\W}}^{(1)}(\tilde{\bm{\beta}})}{\partial\bm{\beta}^\top}(\hat{\bm{\beta}}_{\bar{\W}}-\bm{\beta}_h).
\]
where \( \tilde{\bm{\beta}} \) lies between $\hat{\bm{\beta}}_{\bar{\W}}$ and $\bm{\beta}_h$. Therefore,
\begin{equation}\label{eq:WMPPI_hessian}
\sqrt{n}(\hat{\bm{\beta}}_{\bar{\W}}-\bm{\beta}_h)
=-
[\frac{\partial \bm\Phi_{\bar{\W}}^{(1)}(\tilde{\bm{\beta}})}{\partial\bm{\beta}^\top}]^{-1}
\sqrt{n}\,\bm\Phi_{\bar{\W}}^{(1)}(\bm{\beta}_h).
\end{equation}
Decompose $\sqrt{n}\bm\Phi_{\bar{\W}}^{(1)}(\bm{\beta}_h)$ into three parts: $\sqrt{n}\,\bm\Phi_{\bar{\W}}^{(1)}(\bm{\beta}_h)=A_n+B_n+C_n$, where
\begin{equation}\notag
\begin{split}
&A_n=\frac{1}{\sqrt{n}}\sum_{i=1}^{n}\nabla\hat{Q}_h(y_i,x_i;\bm{\beta}_h),\\
&B_n=-\sum_{k=1}^K
\W_k^\top\frac1{\sqrt n}\sum_{i=1}^n
[\nabla\hat Q_h(\tilde y_{ik},\bm x_i;\bm\beta_h)-\mathbb E\{\nabla\hat Q_h(\tilde y^{(k)},\bm x;\bm\beta_h)\}],\\
&C_n= \sum_{k=1}^{K}\W_k^\top\sqrt{\frac{n}{N}}
\{\frac{1}{\sqrt{N}}\sum_{i=n+1}^{n+N}[\nabla\hat Q_h(\tilde y_{ik},\bm x_i;\bm\beta_h)-\mathbb E\{\nabla\hat Q_h(\tilde y^{(k)},\bm x;\bm\beta_h)\}]\}.
\end{split}
\end{equation}
Note that $\mathbb E(B_n)=\mathbb E(C_n)=\bm 0$. Define the covariance objects (evaluated at $\bm{\beta}_h$):
\[
\V_{1h}^{\dagger}=\operatorname{Var}(\nabla\hat{Q}_h(y,\bm{x};\bm{\beta}_h))\in\mathbb{R}^{p\times p},
\quad
\bm{\bar{V}}_{2h}^{\dagger}=\operatorname{Var}\{\nabla\hat{Q}_h(\bar{\tilde{\bm{y}}}, \bm{x};\bm{\beta}_h)
 \}\in\mathbb{R}^{(Kp)\times (Kp) },
\]
\[
\bm{\bar{V}}_{3h}^{\dagger}=\operatorname{Cov}[\nabla\hat{Q}_h(\bar{\tilde{\bm{y}}}, \bm{x};\bm{\beta}_h),\nabla\hat{Q}_h(y,\bm x;\bm \beta_h) ] \in\mathbb{R}^{(Kp)\times  p  }.
\]
It can be noticed that $\operatorname{Var}(A_n)=\V_{1h}^{\dagger}$ and $\operatorname{Var}(B_n)=\bar{\bm W}^{\top}\bar{\bm V}_{2h}^{\dagger}\bar{\bm W}$. By the multivariate central limit theorem, $(A_n,B_n)$ is jointly asymptotically normal. Since $C_n$ depends only on the unlabeled data and $n/N\to\rho$,
$C_n$ is asymptotically normal with asymptotic covariance $\rho\, \bar{\W}^\top \bar{\V}_{2h}^{\dagger} \bar{\W}$. Moreover, we can get
\[
\operatorname{Cov}(A_n,B_n)=-(\bar{\V}_{3h}^{\dagger})^\top \bar{\W},\;\operatorname{Cov}(A_n,C_n)=\bm0, \;\operatorname{Cov}(B_n,C_n)=\bm0.
\]
Therefore,
\[
(\bar{\V}_{\bar{\W},h}^{\dagger})^{-1/2}\sqrt{n}\bm\Phi_{\bar{\W}}^{(1)}(\bm{\beta}_h) \xrightarrow{d} N( \bm{0}, \bm I_p),
\]
where
\begin{equation}\label{eq:V_bar_dagger}
\bar{\V}_{\bar{\W},h}^{\dagger}
=
\V_{1h}^{\dagger}+(1+\rho)\,\bar{\W}^\top \bar{\V}_{2h}^{\dagger}\bar{\W}
-\bar{\W}^\top \bar{\V}_{3h}^{\dagger}
-(\bar{\V}_{3h}^{\dagger})^\top \bar{\W}.
\end{equation}
In addition, 
\begin{equation}\notag
\begin{split}
 \frac{\partial \bm\Phi_{\bar{\W}}^{(1)}(\bm{\beta})}{\partial\bm{\beta}^\top}
&=
\frac{1}{n}\sum_{i=1}^{n}\nabla^2\hat{Q}_h(y_i,x_i;\bm{\beta})   \\
&-
\sum_{k=1}^{K}\W_k^\top\{
\frac{1}{n}\sum_{i=1}^{n}\nabla^2\hat{Q}_h(\tilde{y}_{ik},\bm{x}_{i};\bm{\beta})
-\frac{1}{N}\sum_{i=n+1}^{n+N}\nabla^2\hat{Q}_h(\tilde{y}_{ik},\bm{x}_{i};\bm{\beta})
\}.
\end{split}
\end{equation}
Define the population Hessian
\[
\bm{S}_{1h}=\mathbb{E}[\nabla^2\hat{Q}_h(y, \bm{x};\bm{\beta}_h)]\in\mathbb{R}^{p\times p},\;\;
\bm{S}_{2h}^{(k)}=\mathbb{E}[\nabla^2\hat{Q}_h(\tilde{y}^{(k)}, \bm{x};\bm{\beta}_h)]\in\mathbb{R}^{p\times p}.
\]
As in the proof of Theorem 1, under Assumptions (A1)--(A4), consistency of the corresponding
Z-estimator gives $\|\hat{\bm\beta}_{\bar{\bm W}}-\bm\beta_h\|=o_p(1)$, and hence $\|\tilde{\bm\beta}-\bm\beta_h\|=o_p(1)$. Moreover, under Assumptions (A1)--(A4), the law of large numbers holds uniformly in a neighborhood of $\bm\beta_h$ for the smoothed Hessian. Therefore,
\[
\begin{aligned}
&\frac{1}{n}\sum_{i=1}^{n}
\nabla^2\hat Q_h(y_i,\bm x_i;\tilde{\bm\beta})
=
\bm S_{1h}+o_p(1),\;
\frac{1}{n}\sum_{i=1}^{n}
\nabla^2\hat Q_h(\tilde y_{ik},\bm x_i;\tilde{\bm\beta})
=
\bm S_{2h}^{(k)}+o_p(1),\\
&\frac{1}{N}\sum_{i=n+1}^{n+N}
\nabla^2\hat Q_h(\tilde y_{ik},\bm x_i;\tilde{\bm\beta})
=
\bm S_{2h}^{(k)}+o_p(1).
\end{aligned}
\]
Thus, we have
\[
\frac{\partial \bm\Phi_{\bar{\W}}^{(1)}(\tilde{\bm{\beta}})}{\partial \bm{\beta}^\top} = \bm{S}_{1h} + \sum_{k=1}^{K}\W_k^\top (-\bm{S}_{2h}^{(k)} + \bm{S}_{2h}^{(k)}) +o_p(1)= \bm{S}_{1h}+o_p(1).
\]
From \eqref{eq:WMPPI_hessian}:
\begin{equation}\label{eq:WMPPI_decompose}
\sqrt{n}(\hat{\bm{\beta}}_{\bar{\W}}- \bm{\beta}_h) = -\bm{S}_{1h} ^{-1} \sqrt{n}\bm\Phi_{\bar{\W}}^{(1)}(\bm{\beta}_h)+o_p(1).
\end{equation}

Combining \eqref{eq:WMPPI_hessian}, \eqref{eq:V_bar_dagger} and Slutsky's theorem yields $\sqrt{n}(\hat{\bm{\beta}}_{\bar{\W}}-\bm{\beta}_h)$ is asymptotically normal with covariance $\bm{S}_{1h}^{-1}\bar{\V}_{\bar{\W},h}^{\dagger}\bm{S}_{1h}^{-1}$. Since \(\|\bm \beta_h-\bm \beta_0\|=O(h^2)\to 0\) for  sufficiently small \(h\), \(\bm \beta_h\) lies in a neighborhood of \(\bm\beta_0\).
{
By the same argument as in the proof of Theorem 1,} $$\mathbb E\big\|\nabla\hat Q_h(y,\bm x;\bm\beta_h)-\nabla\hat Q_h(y,\bm x;\bm\beta_0)\big\|^2=O(h^2)=o(1).$$ Similarly, for each $k=1,\ldots,K$,
\[
\mathbb E
\big\|\nabla\hat Q_h(\tilde y^{(k)},\bm x;\bm\beta_h)-\nabla\hat Q_h(\tilde y^{(k)},\bm x;\bm\beta_0)\big\|^2=O(h^2)=o(1).
\]
Therefore, $\|\V_{1h}^{\dagger}-\V_{1h}\|=o(1), \;\|\bar{\V}_{2h}^{\dagger}-\bar{\V}_{2h}\|=o(1),\;\|\bar{\V}_{3h}^{\dagger}-\bar{\V}_{3h}\|=o(1)$ and $\|\bm S_{1h}- \bm S_{h}\|=o(1)$. By Lemmas \ref{lemma1}--\ref{lemma2} and standard smoothing arguments, we have
$\bm{S}_{1h}\to \bm{S}$, $\V_{1h}^{\dagger}\to \V_1$, $\bar{\V}_{2h}^{\dagger}\to \bar{\V}_{2}$ and $\bar{\V}_{3h}^{\dagger}\to \bar{\V}_{3}$, hence $\V_{\bar{\W},h}^{\dagger}\to \V_{\bar{\W}}$. Therefore, as $n,N\to \infty$
\[
\sqrt{n}(\hat{\bm{\beta}}_{\bar{\W}}-\bm{\beta}_h)\xrightarrow{d} N(\bm{0}, \bm{\Sigma}_{\bar{\bm{{W}}}}).
\]
By \( \|\bm\beta_h-\bm\beta_0\|_2 = O(h^2) \) and {Assumption~(A4)}, we have $\sqrt{n}(\bm{\beta}_h-\bm{\beta}_0)=o(1)$. Hence,
\begin{equation}\label{eq:WMPPI_beta0h}
\sqrt{n}(\hat{\bm{\beta}}_{\bar{\W}}-\bm{\beta}_0)
=
\sqrt{n}(\hat{\bm{\beta}}_{\bar{\W}}-\bm{\beta}_h)+\sqrt{n}(\bm{\beta}_h-\bm{\beta}_0)
=
\sqrt{n}(\hat{\bm{\beta}}_{\bar{\W}}-\bm{\beta}_h)+o_p(1),
\end{equation}
and Slutsky's theorem implies
\[
\sqrt{n}(\hat{\bm{\beta}}_{\bar{\W}}-\bm{\beta}_0)\xrightarrow{d} N(\bm{0},\bm{\Sigma}_{\bar{\W}}).
\]
Having established the asymptotic normality, we now turn to the choice of $\bar{\W}$ that minimizes the asymptotic variance.
Since $\V_1$ does not depend on $\bar\W$, minimizing $\operatorname{tr}(\bm{\Sigma}_{\bar\W})$ is equivalent to minimizing
\[
\operatorname{tr}\big(\bm{S}^{-1}[(1+\rho)\bar{\W}^\top\bar{\V}_{2}\bar{\W} - \bar{\W}^\top\bar{\V}_{3} - \bar{\V}_{3}^\top\bar{\W}]\bm{S}^{-1}\big).
\]
Therefore,
\[
\frac{\partial\operatorname{tr}(\bm{\Sigma}_{\bar{\W}})}{\partial \bar{\W}}
=
2(1+\rho)\bar{\V}_{2}\bar{\W}\bm{S}^{-2}-2\bar{\V}_3\bm{S}^{-2}.
\]
Setting the derivative to zero gives
\[
\bar{\W}^* = (1+\rho)^{-1}\bar{\V}_{2}^{-1}\bar{\V}_{3}.
\]
This completes the proof of Theorem 3.

\subsection{Proof of Theorem 4}
(i) By Theorem 3, as $n,N \to \infty$, we have
$$
\sqrt{n}\big( \hat{\bm{\beta}}_{\bar{\W}^*}-\bm \beta_0 \big)
\xrightarrow{d}
{N} \big(\mathbf{0}, \bm \Sigma_{\bar{\W}^*} \big).
$$
{By the consistency of $\hat{\bar\V}_2$ and $\hat{\bar\V}_3$ and Assumption (A6$'$), the continuous mapping theorem gives $\hat{\bar{\bm{{W}}}}^{*}-  \bar{\bm{{W}}}^{*}=o_p(1)$.} {Since the labeled and unlabeled prediction samples follow the same distribution, by \eqref{eq:WMPPI_decompose} and \eqref{eq:WMPPI_beta0h}, we have}
\begin{align}
&\sqrt{n}(\hat{\bm{\beta}}_{\hat{\bar{\bm{{W}}}}^{*}} -  {\bm{\beta}}_{0} )
-\sqrt{n} (\hat{\bm{\beta}}_{\bar{\bm{{W}}}^{*}} -  {\bm{\beta}}_{0} )=\sqrt{n}(\hat{\bm{\beta}}_{\hat{\bar{\bm{{W}}}}^{*}} -  {\bm{\beta}}_{h} )
-\sqrt{n} (\hat{\bm{\beta}}_{\bar{\bm{{W}}}^{*}} -  {\bm{\beta}}_{h} )
\nonumber\\ 
&=-\sqrt{n} {\bm S}^{-1}  \bm\Phi_{\hat{\bar{\bm{{W}}}}^{*}}^{(1)}(\bm{\beta}_h)
+\sqrt{n} {\bm S}^{-1}  \bm\Phi_{\bar{\bm{{W}}}^{*}}^{(1)}(\bm{\beta}_h)+o_p(1)
\nonumber\\ 
&={\bm S}^{-1}(\hat{\bar{\bm{{W}}}}^{*} -  \bar{\bm{{W}}}^{*} )^\top \sqrt{n} \{ \frac{1}{n} \sum_{i=1}^n \nabla\hat{Q}_h(\tilde{\bm{y}}_i, \bm{x}_i; \bm{\beta}_h)- \frac{1}{N} \sum_{i=n+1}^{n+N}\nabla\hat{Q}_h(\tilde{\bm{y}}_i, \bm{x}_i; \bm{\beta}_h)\} +o_p(1)
\nonumber\\ 
&=O_p(1)o_p(1)   \sqrt{n}   \{ {O_p(n^{-1/2}+N^{-1/2})} \}=o_p(1).
\end{align}
Therefore, by Theorem 3 with $\bar{\bm{{W}}}=\bar{\bm{{W}}}^*$,
\[
\sqrt{n}(\hat{\bm{\beta}}_{\hat{\bar{\W}}^{*}} -  {\bm{\beta}}_{0})
\xrightarrow{d} N(\bm 0,\, \bm{\Sigma}_{\bar{\W}^{*}}),
\]
which is exactly the first claim. By Assumption (A6$'$), $\bar{\V}_2$ is positive definite, and hence
\[
\bar\V_3^\top \bar\V_2^{-1}\bar\V_3 \succeq \bm 0,\;
\V_{\bar\W^\ast}=\V_1-(1+\rho)^{-1}\bar\V_3^\top \bar\V_2^{-1}\bar\V_3 \preceq \V_1.
\]
Pre- and post-multiplying both sides by $\bm{S}^{-1}$ preserves the Loewner order, i.e.,
\[
\bm{\Sigma}_{\bar\W^*}=\bm{S}^{-1}\V_{\bar\W^*}\bm{S}^{-1}\ \preceq\ \bm{S}^{-1}\V_1\bm{S}^{-1}.
\] 
We complete the proof of Theorem 4(i).

\smallskip
{\noindent
(ii) Assume that $\tilde y^{(k_0)}\equiv y$ for some $k_0\in\{1,\ldots,K\}$. Recall that $\delta=I(y< \bm x^\top\bm\beta_0)$ and $\tilde\delta_k=I(\tilde y^{(k)}< \bm x^\top\bm\beta_0)$. Then 
{$\tilde\delta_{k_0}=\delta$}. Let $\bm E_{k_0}=(\bm 0_{p \times p},\ldots,\bm 0_{p \times p},\bm I_p,\bm 0_{p \times p},\ldots,\bm 0_{p \times p})^\top\in\mathbb R^{Kp\times p}$ be the block matrix whose $k_0$th block is $\bm I_p$. By the definitions of $\bar{\bm V}_2$ and $\bar{\bm V}_3$, the $k$th block of $\bar{\bm V}_2\bm E_{k_0}$ is $
\bar{\bm V}_2^{(k,k_0)}=\operatorname{Cov}\{\bm x(\tilde\delta_k-\tau),\bm x(\tilde\delta_{k_0}-\tau)\}$. Since {$\tilde\delta_{k_0}=\delta$}, $\bar{\bm V}_2^{(k,k_0)}=\operatorname{Cov}\{\bm x(\tilde\delta_k-\tau),\bm x(\delta-\tau)\}=\bar{\bm V}_3^{(k)}$. Therefore, $\bar{\bm V}_3=\bar{\bm V}_2\bm E_{k_0}$ and $\bar{\bm V}_2^{-1}\bar{\bm V}_3=\bm E_{k_0}$. Consequently,
\[
\bar{\W}^{*}=(1+\rho)^{-1}\bar{\bm V}_2^{-1}\bar{\bm V}_3=(1+\rho)^{-1}\bm E_{k_0}.
\]
Moreover, $\bar{\bm V}_3^\top\bar{\bm V}_2^{-1}\bar{\bm V}_3=\bm E_{k_0}^\top\bar{\bm V}_2\bm E_{k_0}=\bar{\bm V}_2^{(k_0,k_0)}=\V_1$. Consequently,
\[
\bm V_{\bar{\W}^{*}}=\bm V_1-(1+\rho)^{-1}\bar{\bm V}_3^\top\bar{\bm V}_2^{-1}\bar{\bm V}_3=\frac{\rho}{1+\rho}\bm V_1.
\]}Therefore, by Theorem 3,
\[
\sqrt{n}(\hat{\bm{\beta}}_{\hat{\bar{\W}}^{*}}-\bm{\beta}_{0})\xrightarrow{d}
N(\bm{0},\frac{\rho}{1+\rho}\bm S^{-1}\V_{1}\bm S^{-1}).
\]
Since $n/N\to\rho$,
\[
\frac{N+n}{n}
=
1+\frac{N}{n}
\to
\frac{1+\rho}{\rho}.
\]
Hence, by Slutsky's theorem,
\[
\sqrt{N+n}(\hat{\bm{\beta}}_{\hat{\bar{\W}}^{*}} -  {\bm{\beta}}_{0})
\xrightarrow{d} N(\bm{0},\, {\bm S}^{-1} \V_{1} {\bm S}^{-1}).
\]
This completes the proof of Theorem 4.

 \section*{Appendix B: Additional simulation results}

		\renewcommand{\thesubsection}{B.\arabic{subsection}}
        \setcounter{subsection}{0}

\subsection{Sensitivity analysis for bandwidth $h$}\label{app_B1}

Under the same simulation settings in Section 4.1.1, we fix the quantile level at $\tau=0.5$ and set $n=500, N=5000, \gamma=0.1$ for the SPPI and MPPI comparison.
Our baseline bandwidth $h_0$ follows the rule-of-thumb described in the simulation section: {$h_0=\{(p+\log n)/n\}^{2/5}$} and then
we vary the baseline bandwidth by a multiplier $c$:
\[
h = c\,h_0,~~ c\in\{0.5,\ 0.75,\ 1,\ 1.25,\ 1.5,\ 1.75,\ 2\}.
\]
Tables \ref{sens_SPPI} and \ref{sens_MPPI} report  the SEs of the SPPI  and MPPI estimators  under the different $c$ based on $500$ Monte Carlo replications. It shows that the rule‑of‑thumb bandwidth yields near‑minimal average SE. Moreover, moderate under‑smoothing or over‑smoothing has little material impact on inference precision. Accordingly, we conclude that our proposed estimators are not sensitive to the choice of the bandwidth $h$.

\begin{table}[!t]
\centering
\caption{Sensitivity analysis for SPPI} \label{sens_SPPI}
\begin{tabular}{ccccccc}
\toprule
\multirow{2}{*}{$c$} & \multirow{2}{*}{Classical} & \multirow{2}{*}{PPI} & \multirow{2}{*}{EIF} & \multicolumn{3}{c}{SPPI} \\ \cline{5-7} 
 &  &  &  & GW & DW & SW \\ \hline
0.50  & 0.057 & 0.051 & 0.049 & 0.045 & 0.045 & 0.045 \\
0.75 & 0.057 & 0.051 & 0.048 & 0.044 & 0.045 & 0.045 \\
1.00   & 0.057 & 0.051 & 0.048 & 0.044 & 0.045 & 0.045 \\
1.25 & 0.057 & 0.051 & 0.048 & 0.045 & 0.045 & 0.045 \\
1.50  & 0.057 & 0.051 & 0.049 & 0.045 & 0.045 & 0.045 \\
1.75 & 0.057 & 0.051 & 0.049 & 0.045 & 0.045 & 0.045 \\
2.00    & 0.058 & 0.052 & 0.049 & 0.045 & 0.046 & 0.046 \\ \bottomrule
\end{tabular}
\end{table}

\begin{table}[!t]
\centering
\caption{Sensitivity analysis for MPPI} \label{sens_MPPI}
\begin{tabular}{
    >{\centering\arraybackslash}p{0.8cm} 
    >{\centering\arraybackslash}p{1.35cm} 
    *{2}{>{\centering\arraybackslash}p{1.2cm}} 
    >{\centering\arraybackslash}p{0.001cm}       
    *{3}{>{\centering\arraybackslash}p{1cm}}  
}
\toprule
\multirow{2}{*}{$c$} & \multirow{2}{*}{Classical} & \multicolumn{2}{c}{GW} &  & \multicolumn{3}{c}{MPPI} \\ \cline{3-4} \cline{6-8} 
 &  & SPPI(1) & SPPI(2) &  & GW & DW & SW \\ \hline
0.50  & 0.057 & 0.045 & 0.057 &  & 0.043 & 0.043 & 0.043 \\
0.75 & 0.057 & 0.044 & 0.057 &  & 0.043 & 0.043 & 0.043 \\
1.00   & 0.057 & 0.044 & 0.056 &  & 0.043 & 0.043 & 0.043 \\
1.25 & 0.057 & 0.045 & 0.057 &  & 0.043 & 0.043 & 0.043 \\
1.50  & 0.057 & 0.045 & 0.057 &  & 0.043 & 0.043 & 0.043 \\
1.75 & 0.057 & 0.045 & 0.057 &  & 0.043 & 0.043 & 0.044 \\
2.00    & 0.058 & 0.045 & 0.058 &  & 0.044 & 0.044 & 0.044 \\ \bottomrule
\end{tabular}
\end{table}

\subsection{Additional table results}\label{app_B2}

\begin{table}[!t]
\centering
\renewcommand{\arraystretch}{0.98}
\caption{ABs ($\times 10$) and SEs ($\times 10$ in parentheses), CPs and WRs with MCSEs (in parentheses) for SPPI with true ML predictions under heteroskedastic errors.}
\label{tab:sppi_heter}
\setlength{\tabcolsep}{2.5pt}
\begin{tabular}{ccccccc}
\toprule
\multirow{2}{*}{$r/N$} 
& \multirow{2}{*}{Metric}
& \multirow{2}{*}{PPI}
& \multirow{2}{*}{EIF}
& \multicolumn{3}{c}{SPPI}\\
\cmidrule(lr){5-7}
& & & & GW & DW & SW\\
\midrule
&&\multicolumn{5}{c}{Results for varying $r$}\\
0.2 &  AB & 0.035(0.673) & 0.036(0.640) & 0.035(0.550) & 0.034(0.550) & 0.031(0.552)\\
 & CP & 0.946(0.010) & 0.944(0.010) & 0.944(0.010) & 0.946(0.010) & 0.946(0.010)\\
 & WR & 1.224(0.006) & 1.163(0.005) & 0.994(0.001) & 0.995(0.001) & 0.998(0.001)\\
0.4 &  AB & 0.042(0.661) & 0.042(0.626) & 0.041(0.540) & 0.040(0.542) & 0.038(0.543)\\
 & CP & 0.942(0.010) & 0.948(0.010) & 0.950(0.010) & 0.952(0.010) & 0.952(0.010)\\
 & WR & 1.218(0.007) & 1.153(0.006) & 0.988(0.001) & 0.991(0.001) & 0.994(0.001)\\
0.6 &  AB & 0.046(0.642) & 0.046(0.608) & 0.042(0.528) & 0.042(0.529) & 0.041(0.531)\\
 & CP & 0.948(0.010) & 0.954(0.009) & 0.948(0.010) & 0.944(0.010) & 0.944(0.010)\\
 & WR & 1.205(0.007) & 1.138(0.006) & 0.983(0.002) & 0.985(0.002) & 0.989(0.002)\\
0.8 &  AB & 0.041(0.621) & 0.039(0.586) & 0.035(0.508) & 0.036(0.509) & 0.035(0.512)\\
 & CP & 0.954(0.009) & 0.950(0.010) & 0.950(0.010) & 0.944(0.010) & 0.946(0.010)\\
 & WR & 1.197(0.007) & 1.127(0.006) & 0.972(0.002) & 0.974(0.002) & 0.979(0.002)\\
1.0 &  AB & 0.039(0.602) & 0.037(0.564) & 0.035(0.491) & 0.035(0.492) & 0.033(0.495)\\
 & CP & 0.962(0.009) & 0.960(0.009) & 0.952(0.010) & 0.952(0.010) & 0.952(0.010)\\
 & WR & 1.185(0.007) & 1.108(0.006) & 0.959(0.002) & 0.962(0.002) & 0.967(0.002)\\
1.2 &  AB & 0.033(0.569) & 0.033(0.533) & 0.036(0.469) & 0.035(0.470) & 0.032(0.473)\\
 & CP & 0.968(0.008) & 0.972(0.007) & 0.960(0.009) & 0.962(0.009) & 0.960(0.009)\\
 & WR & 1.143(0.007) & 1.069(0.006) & 0.938(0.003) & 0.940(0.003) & 0.946(0.003)\\
\midrule
&&\multicolumn{5}{c}{Results for varying $N$}\\
500 &  AB & 0.024(0.699) & 0.044(0.513) & 0.051(0.475) & 0.052(0.476) & 0.051(0.477)\\
 & CP & 0.954(0.009) & 0.946(0.010) & 0.942(0.010) & 0.942(0.010) & 0.948(0.010)\\
 & WR & 1.435(0.010) & 1.046(0.005) & 0.965(0.002) & 0.967(0.002) & 0.971(0.002)\\
1000 &  AB & 0.035(0.620) & 0.041(0.518) & 0.046(0.468) & 0.049(0.469) & 0.048(0.472)\\
 & CP & 0.950(0.010) & 0.940(0.011) & 0.948(0.010) & 0.952(0.010) & 0.944(0.010)\\
 & WR & 1.271(0.008) & 1.059(0.005) & 0.953(0.002) & 0.955(0.002) & 0.960(0.003)\\
1500 &  AB & 0.026(0.592) & 0.033(0.521) & 0.042(0.465) & 0.045(0.466) & 0.044(0.468)\\
 & CP & 0.946(0.010) & 0.948(0.010) & 0.948(0.010) & 0.950(0.010) & 0.948(0.010)\\
 & WR & 1.213(0.007) & 1.066(0.006) & 0.946(0.003) & 0.948(0.003) & 0.953(0.003)\\
2000 &  AB & 0.027(0.577) & 0.032(0.524) & 0.040(0.463) & 0.044(0.464) & 0.043(0.467)\\
 & CP & 0.954(0.009) & 0.950(0.010) & 0.944(0.010) & 0.948(0.010) & 0.942(0.010)\\
 & WR & 1.182(0.007) & 1.070(0.006) & 0.942(0.003) & 0.945(0.003) & 0.951(0.003)\\
3000 &  AB & 0.025(0.560) & 0.029(0.525) & 0.040(0.461) & 0.043(0.462) & 0.041(0.465)\\
 & CP & 0.948(0.010) & 0.944(0.010) & 0.952(0.010) & 0.946(0.010) & 0.948(0.010)\\
 & WR & 1.148(0.007) & 1.073(0.006) & 0.938(0.003) & 0.941(0.003) & 0.947(0.003)\\
5000 &  AB & 0.028(0.547) & 0.030(0.525) & 0.039(0.458) & 0.042(0.460) & 0.041(0.463)\\
 & CP & 0.952(0.010) & 0.948(0.010) & 0.940(0.011) & 0.946(0.010) & 0.948(0.010)\\
 & WR & 1.120(0.006) & 1.074(0.006) & 0.933(0.003) & 0.936(0.003) & 0.943(0.003)\\
\bottomrule
\end{tabular}
\end{table}

\begin{table}[!t]
\centering
\renewcommand{\arraystretch}{0.97}
\caption {ABs ($\times 10$) and SEs ($\times 10$ in parentheses), CPs and WRs with  MCSEs (in parentheses) for SPPI with true ML predictions under misspecified prediction model.}
\label{tab:sppi_misspecified}
\setlength{\tabcolsep}{2.8pt}
\begin{tabular}{cccccccc}
\toprule
\multirow{2}{*}{$r/N$} 
& \multirow{2}{*}{Metric} & \multicolumn{3}{c}{SPPI(Correct)}
& \multicolumn{3}{c}{SPPI(Misspecified)}\\
\cmidrule(lr){3-5}\cmidrule(lr){6-8}
& & GW & DW & SW & GW & DW & SW\\
\midrule
&&\multicolumn{6}{c}{Results for varying $r$}\\
0.2&AB&0.030(0.438)&0.030(0.439)&0.029(0.440)&0.025(0.439)&0.027(0.441)&0.027(0.441)\\
&CP&0.950(0.010)&0.952(0.010)&0.950(0.010)&0.948(0.010)&0.950(0.010)&0.950(0.010)\\
&WR&0.994(0.001)&0.997(0.001)&0.998(0.001)&0.997(0.001)&1.000(0.000)&1.000(0.000)\\
0.4&AB&0.034(0.433)&0.036(0.433)&0.035(0.434)&0.032(0.438)&0.034(0.439)&0.034(0.430)\\
&CP&0.948(0.010)&0.948(0.010)&0.948(0.010)&0.948(0.010)&0.950(0.010)&0.954(0.009)\\
&WR&0.986(0.001)&0.987(0.001)&0.989(0.001)&0.996(0.001)&0.999(0.000)&1.000(0.000)\\
0.6&AB&0.034(0.420)&0.034(0.421)&0.034(0.421)&0.035(0.433)&0.036(0.434)&0.035(0.435)\\
&CP&0.956(0.009)&0.950(0.010)&0.952(0.010)&0.948(0.010)&0.948(0.010)&0.948(0.010)\\
&WR&0.967(0.002)&0.969(0.002)&0.970(0.002)&0.996(0.001)&0.998(0.001)&1.000(0.000)\\

0.8&AB&0.033(0.409)&0.031(0.410)&0.031(0.410)&0.035(0.433)&0.035(0.434)&0.034(0.435)\\
&CP&0.954(0.009)&0.952(0.010)&0.952(0.010)&0.934(0.011)&0.934(0.011)&0.942(0.010)\\
&WR&0.942(0.002)&0.944(0.002)&0.946(0.002)&0.996(0.001)&0.997(0.001)&1.000(0.000)\\

1.0&AB&0.028(0.397)&0.026(0.398)&0.026(0.398)&0.032(0.433)&0.032(0.434)&0.030(0.435)\\
&CP&0.956(0.009)&0.958(0.009)&0.960(0.009)&0.946(0.010)&0.946(0.010)&0.948(0.010)\\
&WR&0.914(0.003)&0.917(0.003)&0.918(0.003)&0.996(0.001)&0.998(0.001)&1.000(0.000)\\

1.2&AB&0.022(0.383)&0.022(0.384)&0.021(0.384)&0.028(0.435)&0.028(0.436)&0.026(0.437)\\
&CP&0.966(0.008)&0.962(0.009)&0.964(0.008)&0.952(0.010)&0.954(0.009)&0.952(0.010)\\
&WR&0.877(0.003)&0.879(0.003)&0.881(0.003)&0.995(0.001)&0.998(0.001)&1.000(0.000)\\
&&\multicolumn{6}{c}{Results for varying $N$}\\
500&AB&0.036(0.406)&0.036(0.407)&0.037(0.408)&0.039(0.433)&0.040(0.433)&0.038(0.434)\\
&CP&0.956(0.009)&0.956(0.009)&0.956(0.009)&0.952(0.010)&0.954(0.009)&0.954(0.009)\\
&WR&0.938(0.002)&0.940(0.002)&0.941(0.002)&0.998(0.001)&0.998(0.000)&1.000(0.000)\\

1000&AB&0.037(0.395)&0.038(0.396)&0.039(0.397)&0.038(0.432)&0.039(0.433)&0.038(0.434)\\
&CP&0.958(0.009)&0.962(0.009)&0.958(0.009)&0.952(0.010)&0.954(0.009)&0.954(0.009)\\
&WR&0.913(0.003)&0.916(0.003)&0.917(0.003)&0.996(0.001)&0.998(0.000)&1.000(0.000)\\

1500&AB&0.033(0.389)&0.035(0.390)&0.034(0.391)&0.038(0.432)&0.038(0.433)&0.038(0.434)\\
&CP&0.964(0.008)&0.966(0.008)&0.966(0.008)&0.952(0.010)&0.954(0.009)&0.954(0.009)\\
&WR&0.899(0.003)&0.902(0.003)&0.903(0.003)&0.996(0.001)&0.998(0.001)&1.000(0.000)\\

2000&AB&0.032(0.385)&0.034(0.387)&0.033(0.387)&0.038(0.432)&0.038(0.433)&0.037(0.434)\\
&CP&0.960(0.009)&0.966(0.008)&0.960(0.009)&0.952(0.010)&0.954(0.009)&0.954(0.009)\\
&WR&0.891(0.003)&0.894(0.003)&0.895(0.003)&0.996(0.001)&0.998(0.001)&1.000(0.000)\\

3000&AB&0.028(0.381)&0.030(0.382)&0.029(0.383)&0.038(0.432)&0.038(0.433)&0.037(0.434)\\
&CP&0.962(0.009)&0.964(0.008)&0.962(0.009)&0.952(0.010)&0.954(0.009)&0.954(0.009)\\
&WR&0.882(0.003)&0.885(0.003)&0.886(0.003)&0.996(0.001)&0.998(0.001)&1.000(0.000)\\

5000&AB&0.026(0.378)&0.028(0.380)&0.028(0.380)&0.038(0.432)&0.038(0.433)&0.037(0.434)\\
&CP&0.956(0.009)&0.960(0.009)&0.964(0.008)&0.952(0.010)&0.954(0.009)&0.954(0.009)\\
&WR&0.875(0.003)&0.879(0.003)&0.880(0.003)&0.996(0.001)&0.998(0.001)&1.000(0.000)\\

\bottomrule
\end{tabular}
\end{table}

\begin{table}[!t]
\centering
\renewcommand{\arraystretch}{0.97}
\caption{ABs ($\times 10$) and SEs ($\times 10$ in parentheses), CPs and WRs with MCSEs (in parentheses) for MPPI with heteroskedastic prediction errors.}
\label{tab:mppi_heter_results}
\setlength{\tabcolsep}{2.5pt}
\begin{tabular}{ccccccc}
\toprule
\multirow{2}{*}{{$r_2/N$}} & \multirow{2}{*}{Metric}
& \multicolumn{3}{c}{MPPI}
& \multicolumn{2}{c}{GW-SPPI}\\
\cmidrule(lr){3-5}\cmidrule(lr){6-7}
& & GW & DW & SW & Weak & Strong\\
\midrule
&&\multicolumn{5}{c}{Results for varying {$r_2$}}\\
0.2 &  AB & 0.003(0.529) & 0.004(0.530) & 0.004(0.533) & 0.003(0.534) & 0.003(0.532)\\
 & CP & 0.960(0.009) & 0.960(0.009) & 0.956(0.009) & 0.960(0.009) & 0.954(0.009)\\
 & WR & 0.985(0.001) & 0.988(0.001) & 0.993(0.001) & 0.995(0.001) & 0.990(0.001)\\
0.4 &  AB & 0.005(0.514) & 0.007(0.514) & 0.007(0.518) & 0.005(0.523) & 0.006(0.516)\\
 & CP & 0.960(0.009) & 0.958(0.009) & 0.962(0.009) & 0.960(0.009) & 0.956(0.009)\\
 & WR & 0.977(0.002) & 0.978(0.002) & 0.985(0.002) & 0.995(0.001) & 0.981(0.002)\\
0.6 &  AB & 0.008(0.500) & 0.011(0.501) & 0.011(0.505) & 0.007(0.516) & 0.007(0.503)\\
 & CP & 0.962(0.009) & 0.964(0.008) & 0.960(0.009) & 0.960(0.009) & 0.960(0.009)\\
 & WR & 0.965(0.002) & 0.968(0.002) & 0.975(0.002) & 0.995(0.001) & 0.970(0.002)\\
0.8 &  AB & 0.011(0.480) & 0.014(0.481) & 0.013(0.485) & 0.009(0.507) & 0.011(0.483)\\
 & CP & 0.954(0.009) & 0.962(0.009) & 0.968(0.008) & 0.958(0.009) & 0.960(0.009)\\
 & WR & 0.946(0.003) & 0.947(0.002) & 0.955(0.003) & 0.995(0.001) & 0.950(0.003)\\
1.0 &  AB & 0.010(0.457) & 0.013(0.458) & 0.013(0.462) & 0.010(0.494) & 0.010(0.460)\\
 & CP & 0.956(0.009) & 0.954(0.009) & 0.960(0.009) & 0.964(0.008) & 0.958(0.009)\\
 & WR & 0.922(0.003) & 0.925(0.003) & 0.932(0.003) & 0.994(0.001) & 0.928(0.003)\\
1.2 &  AB & 0.008(0.430) & 0.010(0.431) & 0.009(0.434) & 0.005(0.478) & 0.008(0.432)\\
 & CP & 0.954(0.009) & 0.952(0.010) & 0.958(0.009) & 0.948(0.010) & 0.958(0.009)\\
 & WR & 0.897(0.003) & 0.900(0.003) & 0.907(0.003) & 0.995(0.001) & 0.901(0.003)\\
\midrule
&&\multicolumn{5}{c}{Results for varying $N$}\\
500 &  AB & 0.030(0.454) & 0.030(0.455) & 0.031(0.458) & 0.042(0.481) & 0.032(0.456)\\
 & CP & 0.966(0.008) & 0.964(0.008) & 0.970(0.008) & 0.956(0.009) & 0.962(0.009)\\
 & WR & 0.942(0.002) & 0.944(0.002) & 0.949(0.002) & 0.997(0.001) & 0.945(0.002)\\
1000 &  AB & 0.033(0.444) & 0.034(0.445) & 0.036(0.447) & 0.042(0.481) & 0.036(0.445)\\
 & CP & 0.966(0.008) & 0.968(0.008) & 0.966(0.008) & 0.958(0.009) & 0.966(0.008)\\
 & WR & 0.921(0.003) & 0.923(0.003) & 0.929(0.003) & 0.996(0.001) & 0.924(0.003)\\
1500 &  AB & 0.035(0.438) & 0.035(0.439) & 0.038(0.442) & 0.042(0.480) & 0.036(0.440)\\
 & CP & 0.964(0.008) & 0.964(0.008) & 0.966(0.008) & 0.954(0.009) & 0.966(0.008)\\
 & WR & 0.910(0.003) & 0.912(0.003) & 0.918(0.003) & 0.995(0.001) & 0.914(0.003)\\
2000 &  AB & 0.034(0.434) & 0.035(0.436) & 0.037(0.439) & 0.042(0.480) & 0.035(0.436)\\
 & CP & 0.962(0.009) & 0.966(0.008) & 0.966(0.008) & 0.956(0.009) & 0.966(0.008)\\
 & WR & 0.902(0.003) & 0.905(0.003) & 0.911(0.003) & 0.994(0.001) & 0.906(0.003)\\
3000 &  AB & 0.028(0.431) & 0.028(0.432) & 0.030(0.435) & 0.042(0.480) & 0.029(0.433)\\
 & CP & 0.964(0.008) & 0.962(0.009) & 0.968(0.008) & 0.954(0.009) & 0.966(0.008)\\
 & WR & 0.895(0.003) & 0.897(0.003) & 0.904(0.003) & 0.994(0.001) & 0.899(0.003)\\
5000 &  AB & 0.024(0.427) & 0.024(0.428) & 0.025(0.432) & 0.041(0.480) & 0.026(0.429)\\
 & CP & 0.964(0.008) & 0.964(0.008) & 0.972(0.007) & 0.958(0.009) & 0.964(0.008)\\
 & WR & 0.887(0.003) & 0.890(0.003) & 0.897(0.003) & 0.994(0.001) & 0.892(0.003)\\
\bottomrule
\end{tabular}
\end{table}

\begin{table}[!t]
\centering
\renewcommand{\arraystretch}{0.97}
\caption{ABs ($\times 10$) and SEs ($\times 10$ in parentheses), CPs and WRs with MCSEs (in parentheses) for MPPI with highly correlated predictions.}
\label{tab:mppi_highly_correlated}
\setlength{\tabcolsep}{2.5pt}
\begin{tabular}{cccccccc}
\toprule
\multirow{2}{*}{$r/N$} & \multirow{2}{*}{Metric}
& \multicolumn{3}{c}{MPPI}
& \multicolumn{2}{c}{GW-SPPI}\\
\cmidrule(lr){3-5}\cmidrule(lr){6-7}
& & GW & DW & SW & XGB & RF\\
\midrule
&&\multicolumn{5}{c}{Results for varying $r$}\\
0.2 &  AB & 0.026(0.437) & 0.029(0.439) & 0.029(0.439) & 0.029(0.438) & 0.026(0.440)\\ & CP & 0.952(0.010) & 0.954(0.009) & 0.948(0.010) & 0.952(0.010) & 0.950(0.010)\\ & WR & 0.992(0.001) & 0.996(0.001) & 0.997(0.001) & 0.993(0.001) & 0.998(0.001)\\0.4 &  AB & 0.035(0.431) & 0.037(0.433) & 0.037(0.434) & 0.036(0.434) & 0.034(0.438)\\ & CP & 0.954(0.009) & 0.950(0.010) & 0.946(0.010) & 0.952(0.010) & 0.946(0.010)\\ & WR & 0.983(0.002) & 0.986(0.001) & 0.989(0.001) & 0.987(0.002) & 0.996(0.001)\\0.6 &  AB & 0.040(0.420) & 0.041(0.421) & 0.040(0.423) & 0.041(0.422) & 0.035(0.434)\\ & CP & 0.950(0.010) & 0.952(0.010) & 0.950(0.010) & 0.946(0.010) & 0.944(0.010)\\ & WR & 0.967(0.002) & 0.970(0.002) & 0.974(0.002) & 0.971(0.002) & 0.997(0.001)\\0.8 &  AB & 0.042(0.413) & 0.042(0.414) & 0.040(0.415) & 0.044(0.414) & 0.035(0.433)\\ & CP & 0.954(0.009) & 0.952(0.010) & 0.958(0.009) & 0.954(0.009) & 0.936(0.011)\\ & WR & 0.952(0.002) & 0.954(0.002) & 0.957(0.002) & 0.954(0.002) & 0.996(0.001)\\1.0 &  AB & 0.035(0.401) & 0.033(0.402) & 0.031(0.404) & 0.035(0.402) & 0.033(0.433)\\ & CP & 0.946(0.010) & 0.952(0.010) & 0.952(0.010) & 0.946(0.010) & 0.944(0.010)\\ & WR & 0.924(0.003) & 0.926(0.003) & 0.930(0.003) & 0.927(0.003) & 0.996(0.001)\\1.2 &  AB & 0.030(0.389) & 0.030(0.391) & 0.026(0.392) & 0.029(0.391) & 0.029(0.435)\\ & CP & 0.958(0.009) & 0.964(0.008) & 0.964(0.008) & 0.960(0.009) & 0.954(0.009)\\ & WR & 0.893(0.003) & 0.895(0.003) & 0.899(0.003) & 0.896(0.003) & 0.995(0.001)\\\midrule
&&\multicolumn{5}{c}{Results for varying $N$}\\
500 &  AB & 0.036(0.410) & 0.036(0.412) & 0.034(0.413) & 0.037(0.411) & 0.038(0.432)\\ & CP & 0.960(0.009) & 0.962(0.009) & 0.962(0.009) & 0.972(0.007) & 0.952(0.010)\\ & WR & 0.947(0.002) & 0.950(0.002) & 0.952(0.002) & 0.949(0.002) & 0.997(0.001)\\1000 &  AB & 0.036(0.401) & 0.037(0.403) & 0.035(0.404) & 0.038(0.402) & 0.037(0.432)\\ & CP & 0.958(0.009) & 0.962(0.009) & 0.962(0.009) & 0.962(0.009) & 0.952(0.010)\\ & WR & 0.927(0.002) & 0.930(0.002) & 0.932(0.003) & 0.929(0.002) & 0.996(0.001)\\1500 &  AB & 0.031(0.396) & 0.032(0.398) & 0.030(0.399) & 0.033(0.397) & 0.038(0.432)\\ & CP & 0.958(0.009) & 0.964(0.008) & 0.970(0.008) & 0.960(0.009) & 0.952(0.010)\\ & WR & 0.916(0.003) & 0.920(0.003) & 0.922(0.003) & 0.918(0.003) & 0.996(0.001)\\2000 &  AB & 0.030(0.393) & 0.032(0.395) & 0.030(0.396) & 0.033(0.394) & 0.037(0.432)\\ & CP & 0.952(0.010) & 0.958(0.009) & 0.964(0.008) & 0.954(0.009) & 0.952(0.010)\\ & WR & 0.909(0.003) & 0.913(0.003) & 0.915(0.003) & 0.911(0.003) & 0.996(0.001)\\3000 &  AB & 0.027(0.390) & 0.028(0.392) & 0.025(0.393) & 0.029(0.391) & 0.037(0.432)\\ & CP & 0.958(0.009) & 0.956(0.009) & 0.958(0.009) & 0.952(0.010) & 0.952(0.010)\\ & WR & 0.902(0.003) & 0.906(0.003) & 0.909(0.003) & 0.904(0.003) & 0.996(0.001)\\5000 &  AB & 0.027(0.387) & 0.028(0.389) & 0.025(0.391) & 0.029(0.388) & 0.037(0.432)\\ & CP & 0.958(0.009) & 0.956(0.009) & 0.962(0.009) & 0.964(0.008) & 0.952(0.010)\\ & WR & 0.895(0.003) & 0.899(0.003) & 0.903(0.003) & 0.898(0.003) & 0.995(0.001)\\\bottomrule
\end{tabular}
\end{table}

\newpage
\bibliography{reference}

\end{document}